%% file: main.tex
\PassOptionsToPackage{table}{xcolor}
\documentclass{eitnlp}
\usepackage{graphicx} 
\usepackage{wrapfig}
\usepackage{fontawesome5}
\usepackage{hyperref}
\usepackage{subcaption}
\usepackage{placeins}
\usepackage{adjustbox}

\title{Omni2Vec: From Omni-Modal Language Models to Unified Embeddings}
\runningtitle{Omni2Vec}

\author{%
\textbf{Xuan Lu\textsuperscript{1,2*}}\;
\textbf{Haohang Huang\textsuperscript{1*}}\;
\textbf{Qiang Li\textsuperscript{4}}\;
\textbf{Weixiong Lin\textsuperscript{5}},\;
\textbf{Anhao Zhao\textsuperscript{1}}\;\\
\textbf{Junlong Tong\textsuperscript{1,2}},\;
\textbf{Yuxuan Zhang\textsuperscript{6}},\;
\textbf{Rui Meng\textsuperscript{3}},\;
\textbf{Xiaoyu Shen\textsuperscript{1\textdagger}}\;
}
\affiliation{%
\textsuperscript{1}Eastern Institute of Technology, Ningbo
\textsuperscript{2}Shanghai Jiao Tong University
\textsuperscript{3}Google AI Research\\
\textsuperscript{4}Tongji University
\textsuperscript{5}Independent Researcher
\textsuperscript{6}University of British Columbia
}
\authornotes{\textsuperscript{*}Equal contribution.\qquad
             \textsuperscript{\textdagger}Corresponding author.}
\contact{\texttt{lux1997@sjtu.edu.cn}\quad
         \texttt{xyshen@eitech.edu.cn}}

\paperlinks{%
    \href{https://github.com/EIT-NLP/Omni2Vec}{\faGithub\; Omni2Vec}%
}

\begin{document}
\maketitle
\input{sec/0_abstract}

\input{sec/1_intro}
\FloatBarrier
\input{sec/2_related_work}

\input{sec/3_Omni2Vec}
\FloatBarrier
\input{sec/4_Experiments}
\FloatBarrier
\input{sec/5_analysis}
\FloatBarrier
\input{sec/6_conclusion}

\FloatBarrier
{\small
\bibliographystyle{plainnat}
\bibliography{references}
}

\clearpage
\appendix
\input{sec/X_suppl}
\end{document}

%% file: sec/0_abstract.tex
\begin{abstract}
Recent advances in omni-modal large language models (Omni LLMs) offer unprecedented opportunities for learning unified representations across text, images, videos, and audio. However, how to effectively transfer their capabilities into general-purpose embedding models remains underexplored.
We introduce \textsc{Omni2Vec}, the first fully open framework for transforming Omni LLMs into unified embedding models for any-to-any multimodal retrieval.
Our training recipe combines balanced data exposure, source-homogeneous batching, and multi-positive contrastive learning to accommodate heterogeneous retrieval tasks.
Using approximately three million training exposures exclusively from public datasets, \textsc{Omni2Vec} achieves an overall score of 54.7 across 190 tasks on MMEB-V3, outperforming all baselines in our public-data and comparable-scale evaluation.
Through systematic experiments, we characterize the interplay between data and model scaling and identify effective strategies for training omni-modal embeddings, including KL distillation, which yields a 3.27-point improvement on video tasks under a matched training budget.
Comparisons with models trained on substantially larger corpora suggest considerable potential for further scaling.
Beyond semantic alignment, we demonstrate that target-modality preferences can be effectively controlled through lightweight query calibration without modifying the encoder or candidate index.
We release the complete training and evaluation pipeline, including data construction recipes, training data, training logs, intermediate checkpoints, model weights, and comprehensive evaluation results, providing a fully reproducible foundation for future research on omni-modal embeddings.
\end{abstract}

%% file: sec/1_intro.tex
\section{Introduction}
\label{sec:intro}

Embedding models play a fundamental role in information retrieval,
semantic similarity, and retrieval-augmented generation (RAG)
\cite{mteb,bgem3,rag}.
By independently encoding queries and candidates into a shared
vector space, they enable efficient similarity search over large
collections of precomputed representations \cite{dpr}.
While early multimodal embedding models primarily focus on
image--text alignment \cite{clip,blip}, recent advances in
multimodal large language models (MLLMs) have opened up new
opportunities for general-purpose representation learning
\cite{e5v,vlm2vec,gme}.

In particular, VLM2Vec \cite{vlm2vec} demonstrates that pretrained
vision-language models (VLMs) can be effectively transformed into
general-purpose embedding models, leveraging their rich multimodal
understanding capabilities to support diverse retrieval tasks
within a unified framework.
Subsequent efforts further extend this paradigm to videos and
visual documents \cite{vlm2vecv2,qwen3vlembedding}.
However, real-world retrieval increasingly involves content beyond
the visual and textual domains.
Meanwhile, emerging agent applications require retrieving not only
multimedia content but also relevant tools, interaction trajectories,
and memories \cite{toolret,guiret,evoembedding}.
\begin{wrapfigure}[26]{r}{0.5\columnwidth}
    \vspace{-4pt}
    \centering
    \includegraphics[width=\linewidth]{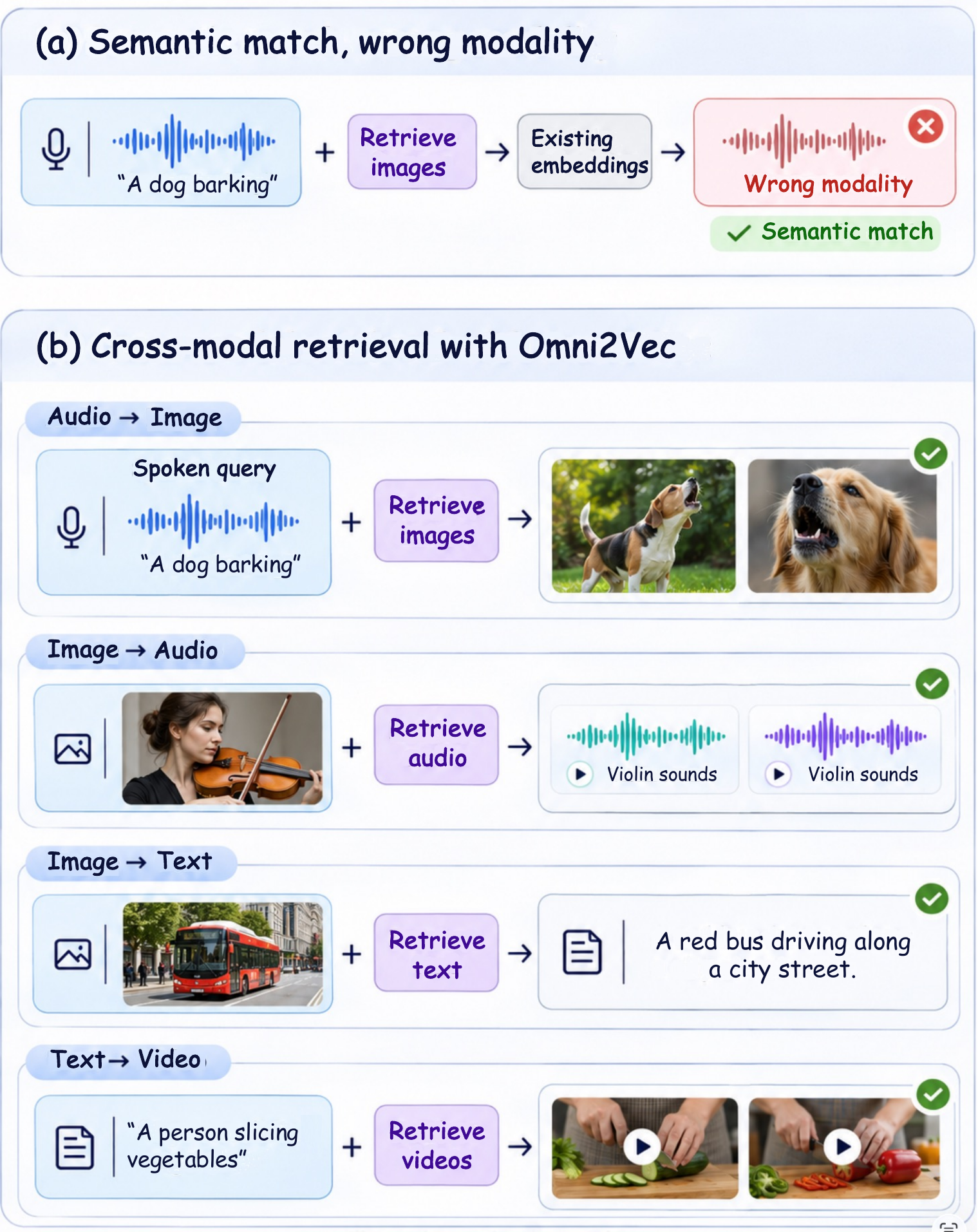}
    \caption{\textbf{Retrieving content in the requested modality.}
    (a) Semantic matching alone can return the wrong modality.
    (b) Omni2Vec calibrates the query to retrieve relevant content
    in the requested modality from a fixed index.}
    \label{fig:introduction}
\end{wrapfigure}
These developments call for a more general embedding model capable
of supporting diverse modalities and retrieval tasks within a
unified representation space.

The emergence of omni-modal large language models (Omni LLMs)
\cite{qwen25omni} provides a natural opportunity to further extend
the VLM2Vec paradigm.
By jointly processing text, images, videos, and audio, Omni LLMs
offer a unified foundation for representation learning across
modalities.
Although recent studies have explored omni-modal embeddings
\cite{wave,e5omni,nemotron,omniret,ovis,wemm,xiao2025scaling},
how to effectively transfer the rich understanding capabilities
of Omni LLMs into general-purpose embedding models remains
insufficiently understood.
Moreover, the limited availability of complete training artifacts
makes it difficult to reproduce existing results, isolate the
factors underlying model performance, and systematically explore
opportunities for further improvement.

In this work, we introduce \textsc{Omni2Vec}, a fully open framework
that extends the VLM-to-embedding paradigm to Omni LLMs for
any-to-any multimodal retrieval.
Starting from pretrained omni-modal backbones, we adapt their
language backbones through parameter-efficient fine-tuning
\cite{lora}, while retaining their pretrained modality-specific
frontends.
A key challenge in unified embedding learning is that heterogeneous
retrieval datasets differ substantially in their relevance
definitions, annotation structures, and data distributions.
For instance, multiple candidates may constitute equally valid
matches when they share a semantic class, media identity, or
document source, yet conventional single-positive contrastive
learning may incorrectly treat them as negatives.
To address these challenges, our training recipe combines
controlled data exposure, source-homogeneous batching, and
multi-positive contrastive learning \cite{supcon}.
The resulting models encode heterogeneous inputs into a shared,
instruction-aware embedding space, supporting both conventional
multimedia retrieval and emerging agent-oriented applications.

We evaluate \textsc{Omni2Vec} on MMEB-V3 \cite{mmebv3}, which
substantially extends the scope of MMEB \cite{vlm2vec} and
MMEB-V2 \cite{vlm2vecv2} to 190 retrieval tasks across eight
task families.
Using approximately three million training exposures constructed
exclusively from publicly available datasets, \textsc{Omni2Vec}
achieves an overall score of 54.7, outperforming all baselines
in our public-data and comparable-scale evaluation.
These results demonstrate that the understanding capabilities
of existing Omni LLMs can be effectively transferred to
general-purpose embedding models without relying on large-scale
proprietary training corpora.

Beyond benchmark performance, we leverage \textsc{Omni2Vec}
as an experimental framework to systematically investigate
effective training strategies and their limitations.
Our analyses reveal that additional training exposure can
substantially compensate for reduced model capacity, with
distinct scaling behavior across modalities.
We further examine backbone transferability, visual input
configurations, and knowledge distillation, finding that
KL distillation improves performance on video tasks by
3.27 points over contrastive learning under a matched
training budget.
Comparisons with models trained on substantially larger corpora
suggest considerable potential for further scaling.

We also investigate an additional property of unified
omni-modal embeddings: whether semantic alignment alone is
sufficient for instruction-conditioned retrieval.
While recent studies have highlighted the importance of
instruction-dependent relevance
\cite{followir,multiconir,zhou2025beyond,lu2026beyond},
omni-modal retrieval introduces an additional requirement:
semantically equivalent content may need to be distinguished
according to its output modality.
As illustrated in Figure~1, an audio recording of a barking
dog may be semantically relevant to a query requesting an
image, yet fails to satisfy the modality constraint.
Interestingly, we find that such modality preferences can be
explicitly controlled through simple transformations of the
learned embedding space.
On OmniSET \cite{mmebv3}, our lightweight instruction-conditioned
query calibration substantially improves joint semantic-and-modality
retrieval accuracy without modifying the encoder or candidate index.

Importantly, \textsc{Omni2Vec} is designed not merely as a
collection of embedding checkpoints, but as a fully open
research framework.
Following recent efforts toward transparent and reproducible
foundation models \cite{pixmo}, we release the entire training
and evaluation pipeline, including training data, data construction
recipes, training configurations, training logs, intermediate
checkpoints, final model weights, and comprehensive evaluation
results.
By making the entire learning process accessible, we enable
future research to reproduce our findings, investigate training
dynamics, explore alternative architectures and objectives,
and further advance general-purpose omni-modal representation
learning.

Our main contributions are summarized as follows:

\begin{itemize}

    \item \textbf{A unified omni-modal embedding framework.}
    We introduce \textsc{Omni2Vec}, extending the paradigm
    established by VLM2Vec from vision-language models to
    Omni LLMs for any-to-any multimodal retrieval.
    Using exclusively public training data, \textsc{Omni2Vec}
    outperforms all baselines in our public-data and
    comparable-scale evaluation across 190 tasks on MMEB-V3.

    \item \textbf{Systematic studies of omni-modal representation
    learning.}
    We identify effective training strategies and their
    limitations, characterize data--model scaling trade-offs,
    and demonstrate further opportunities for improvement
    through knowledge distillation and lightweight
    modality control.

    \item \textbf{Complete openness and reproducibility.}
    We release not only the final model weights but also
    the entire training and evaluation process, including
    data, training recipes, logs, intermediate checkpoints,
    and detailed evaluation results, establishing a transparent
    and extensible foundation for future research on
    omni-modal embeddings.

\end{itemize}

%% file: sec/2_related_work.tex
\section{Related Work}
\label{sec:related work}

\paragraph{Multimodal and omni-modal embeddings.}
CLIP~\cite{clip} and BLIP~\cite{blip} establish strong image--text
representations through multimodal pretraining.
More recent approaches, including E5-V~\cite{e5v},
VLM2Vec~\cite{vlm2vec}, and GME~\cite{gme}, adapt pretrained
vision--language models for general-purpose embedding tasks,
using task instructions to support diverse retrieval settings.
VLM2Vec-V2~\cite{vlm2vecv2} extends evaluation and training
to videos and visual documents.
Omni-Embed-Nemotron~\cite{nemotron}, OmniRet~\cite{omniret},
WAVE~\cite{wave}, e5-omni~\cite{e5omni},
AuroLA~\cite{aurola}, and Ovis-Embedding~\cite{ovis}
further explore omni-modal representation learning,
audio--visual alignment, and retrieval training.
Omni2Vec builds on this progression with a reproducible
public-data training framework and explicit modality control.

\paragraph{Retrieval benchmarks and instruction following.}
Beyond image--text retrieval, recent benchmarks evaluate
visual-document retrieval~\cite{vidore}, audio
representations~\cite{maeb}, and agent-oriented
retrieval~\cite{toolret,guiret,mmebv3}.
FollowIR~\cite{followir}, InfoSearch~\cite{zhou2025beyond},
and MultiConIR~\cite{multiconir} examine instruction-dependent
relevance and retrieval constraints, testing whether rankings
respond to requirements expressed in natural language.
The MMEB series progressively expands evaluation from
image-centric tasks to videos, visual documents, audio,
text, and agent tasks~\cite{vlm2vec,vlm2vecv2,mmebv3}.
Its OmniSET diagnostic groups semantically equivalent content
across four modalities to distinguish semantic matching from
target-modality compliance.

\paragraph{Post-hoc alignment and retrieval calibration.}
Post-hoc methods improve retrieval by adjusting embedding
geometry or similarity scores.
GR-CLIP~\cite{MixedModalitySearch} uses modality-specific
mean centering to reduce modality gaps in mixed-modality search.
Paischer et al.~\cite{paischer2023linearalignment} investigate
closed-form linear alignment, including orthogonal Procrustes
and ordinary least squares, for retrieval-augmented image captioning.
QB-Norm~\cite{bogolin2022qbnorm} uses a query bank to normalize
similarities and mitigate hubness, introducing Dynamic Inverted
Softmax within this framework.
These approaches motivate our calibration baselines.
Omni2Vec focuses on instruction-conditioned modality selection,
using fixed discriminant directions to steer query embeddings
over an unchanged candidate index.

\paragraph{Distillation for Embeddings.}
A line of work improves embedding models by distilling stronger ranking or relevance signals into embedding training, capturing candidate preferences beyond a single positive match. In text and multimodal retrieval, existing methods align dense retrievers with cross-encoders or multimodal judges~\cite{ren-etal-2021-rocketqav2,gu2026unimev2} and distill listwise score distributions over candidates with varying relevance~\cite{song2026core}. Other approaches use stronger embedding teachers to transfer similarity distributions or focus on examples where specialist teachers rank positives above student-preferred candidates~\cite{wemm,ovis,wang2026omnievie}.

%% file: sec/3_Omni2Vec.tex
\section{The Omni2Vec Framework}
\label{sec:method}

\begin{figure}[!htbp]
    \centering
    \includegraphics[width=0.95\linewidth]{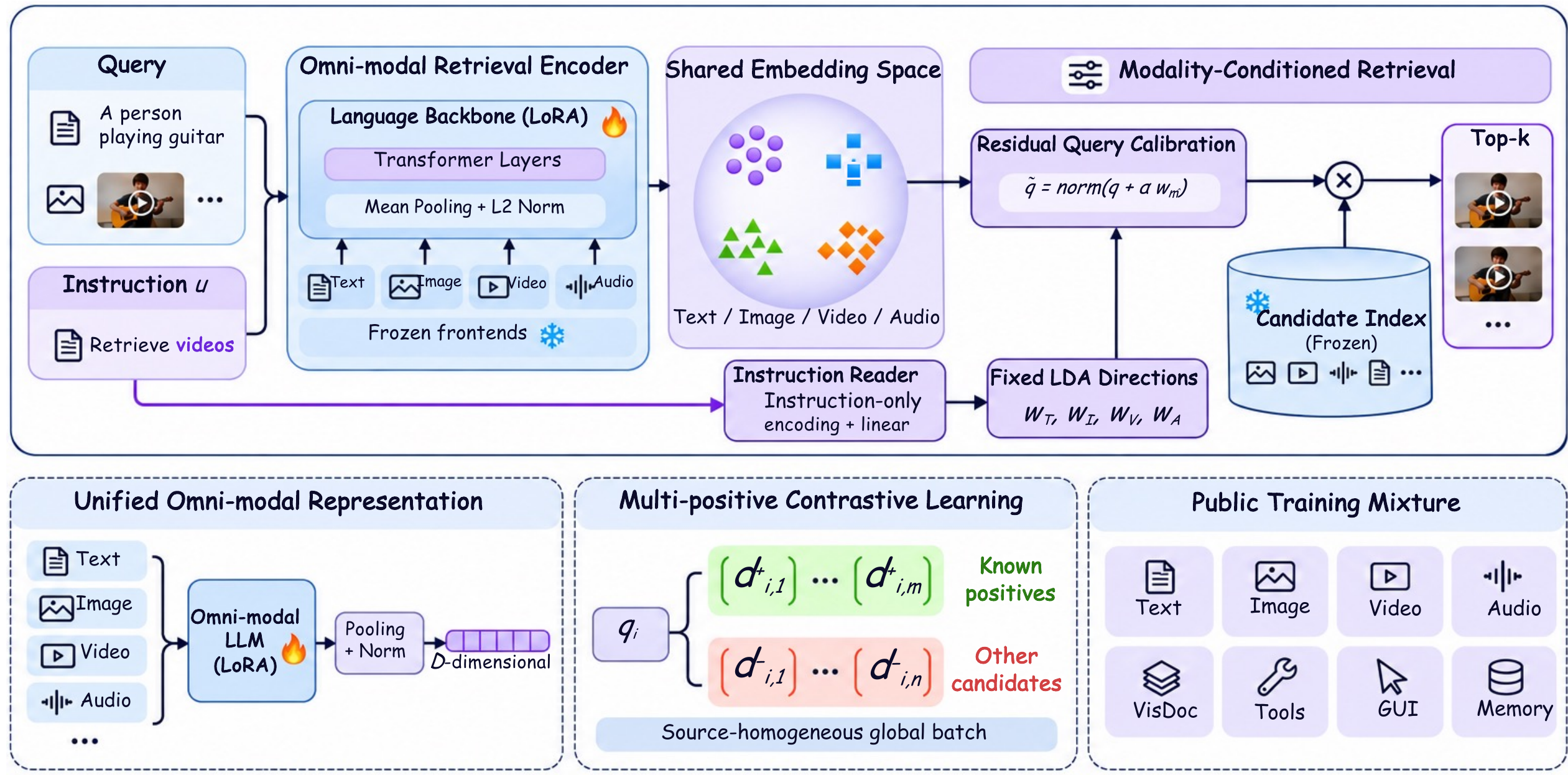}
    \caption{\textbf{Overview of Omni2Vec.}
    Multi-positive contrastive training builds a shared
    omni-modal retrieval space.
    Instruction-conditioned query calibration then controls
    the requested output modality over a fixed candidate index.}
    \label{fig:framework}
\end{figure}

\textsc{Omni2Vec} combines unified semantic representation
learning with instruction-conditioned modality control.
As illustrated in Figure~\ref{fig:framework}, we first adapt
a pretrained omni-modal model into a retrieval encoder through
multi-positive contrastive learning
(Sections~\ref{sec:repr} and~\ref{sec:loss}).
We then calibrate query embeddings to express the requested
output modality while keeping the encoder and candidate
index fixed (Section~\ref{sec:conditioning}).
Training uses publicly available datasets spanning eight
retrieval families (Section~\ref{sec:training_data}).

\subsection{Unified Omni-modal Representation}
\label{sec:repr}

\paragraph{Instruction-conditioned Encoding.}
We adapt pretrained omni-modal language models into unified
embedding encoders that support retrieval across heterogeneous
modalities and tasks. Specifically, \textsc{Omni2Vec} adopts
the Thinker component of Qwen2.5-Omni at the 3B and 7B scales,
using a shared encoder for both queries and candidates.
Let $x$ and $y$ denote the query and candidate content,
respectively, each of which may comprise text, images, video,
audio, or a combination of these modalities. We encode them as
$q=f_\theta(x,u_q)$ and $d=f_\theta(y,u_d)$, where $u_q$ and
$u_d$ denote the task-specific instructions associated with
the corresponding inputs and may be empty.
This formulation accommodates diverse retrieval settings
within a unified encoding interface. For example, in visual
document retrieval, a textual question and a document page
image are encoded by the same model and compared directly
in a shared embedding space, despite their different
modalities and retrieval roles.

\paragraph{Pooling and Similarity-based Retrieval.}
The pretrained vision and audio encoders transform media
inputs into feature sequences that are integrated with
instruction tokens and accompanying text in the language
backbone. The backbone jointly contextualizes these inputs,
allowing information from different modalities to interact
within a common representation space.
Let $H_\theta(x,u)\in\mathbb{R}^{L\times D}$ denote the
final-layer hidden states, where $L$ is the sequence length
and $D$ is the hidden dimension. Given an attention mask
$a\in\{0,1\}^{L}$, we obtain a fixed-dimensional representation
through masked mean pooling followed by $\ell_2$ normalization:
\begin{align}
\bar{h}_\theta(x,u)
&=
\frac{\sum_{\ell=1}^{L} a_\ell H_{\theta,\ell}(x,u)}
     {\sum_{\ell=1}^{L} a_\ell},
\notag\\
f_\theta(x,u)
&=
\frac{\bar{h}_\theta(x,u)}
     {\lVert\bar{h}_\theta(x,u)\rVert_2}.
\label{eq:representation}
\end{align}
Pooling incorporates all non-padding positions, including
instruction tokens and positions corresponding to visual
or audio features, without introducing modality-specific
pooling mechanisms.
Queries and candidates are encoded independently, allowing
candidate representations to be precomputed and reused
across retrieval requests. Candidates are ranked by the
inner product $q^\top d$, which is equivalent to cosine
similarity for unit-normalized embeddings.

\paragraph{Parameter-efficient Adaptation.}
To adapt the pretrained omni-modal representations to
retrieval while limiting the number of trainable parameters,
we freeze the pretrained model weights, including the
vision and audio encoders, and introduce rank-16 LoRA
adapters~\citep{lora} into the language backbone.
The adapters are applied to the query, key, value, and
output projections of self-attention, as well as the gate,
up, and down projections of the feed-forward layers.
The same adapters are shared across query and candidate
encoding and optimized using the multi-positive contrastive
objective introduced in Section~\ref{sec:loss}.
This provides a unified adaptation mechanism across
modalities and retrieval tasks without requiring
task-specific embedding heads.

\subsection{Data Curation and Multi-positive Contrastive Learning}
\label{sec:loss}

Training a unified embedding model requires reconciling
heterogeneous supervision across retrieval sources.
Unlike conventional paired-data settings, these sources
define relevance at different semantic granularities:
an action label may describe multiple videos, a document
page may answer several questions, and distinct user
requests may invoke the same tool.
Directly aggregating such annotations can lead to uneven
training exposure and introduce false negatives when
semantically equivalent targets co-occur within a batch.
We therefore design our data curation and training strategy
around the structure of source annotations, jointly
considering how retrieval pairs are constructed, how
training examples are selected, and how valid matches
are identified during optimization.

\paragraph{Data Construction and Balanced Selection.}
We transform heterogeneous source annotations into a
unified retrieval format consisting of a query, a positive
candidate, and an optional explicit negative.
Rather than imposing a fixed input--target assignment
across modalities, we construct retrieval pairs according
to the semantic requirements of each task.
For caption-to-video retrieval (e.g., MSR-VTT), an annotated
caption serves as the query and its corresponding video
as the target. For action classification (e.g.,
Something-Something V2), the video instead serves as the
query and its action label as the target. Video question
answering combines the video and question into a multimodal
query paired with the annotated answer.
For agent-oriented retrieval, we similarly preserve the
task-specific relevance structure. Tool retrieval pairs
a user request with a relevant tool description, while
conversational memory retrieval pairs the final user
request with a single target formed by concatenating its
annotated evidence turns in their original order, thereby
preserving multi-turn evidence dependencies.

Beyond pair construction, we explicitly control training
exposure through source-specific data budgets and
structure-aware sampling (Appendix~A).
For five image classification sources, we group examples
by class label, shuffle within each group, and sample
one example from each nonempty group per round, subject
to a cap of 20,000 examples per source.
This prevents frequent classes from disproportionately
dominating the selected training data.
For PixMo-Docs, where a document page may be associated
with multiple questions, we select one question per page
using a fixed random seed. This balances exposure at
the document-page level rather than allowing densely
annotated pages to occupy a larger share of the budget.
We further regulate the contribution of explicit negative
supervision: among the 320,000 examples in our text
retrieval mixture, 80,000 include a source-provided
negative passage, while eligible non-matching in-batch
candidates provide additional negatives.
Together, these strategies control training exposure
at the source, class, and target levels while accounting
for differences in annotation structure and negative
supervision across retrieval tasks.

\paragraph{Positive Identities and the Global Multi-positive
Objective.}
The heterogeneous relevance structures also determine
which candidates should be treated as valid matches during
contrastive learning. To mitigate false negatives arising
from shared targets, we associate each query $i$ with a
task identifier $t_i$ and a source-qualified target identity
$p_i$. The identity is determined by the semantic target
of the retrieval task, such as a class label, a media or
page identifier, or a normalized tool description.

Importantly, target identity is task-dependent rather
than modality-dependent. Two questions about the same
video may have different target identities because they
require different answers. Conversely, two distinct
videos annotated with the same action label share a target
identity. When both appear in a classification batch,
either occurrence of the correct label constitutes a
valid match for either query.
This formulation allows us to exploit known relevance
relations without treating repeated valid targets as
negatives.

Let $\mathcal{C}$ index all valid candidate occurrences
gathered across devices, including explicit negatives.
For a candidate $j$ with task identifier $t_j$ and
target identity $p_j$, we define the task-compatible
candidate set $\mathcal{C}_i$ and its positive subset
$\mathcal{P}_i$ as
\begin{equation}
\mathcal{C}_i = \{j \in \mathcal{C} \mid t_j = t_i\},
\qquad
\mathcal{P}_i = \{j \in \mathcal{C}_i \mid p_j = p_i\}.
\end{equation}
Using the $\ell_2$-normalized query and candidate embeddings
$q_i$ and $d_j$ from Section~\ref{sec:repr}, we compute
the similarity logits as $z_{ij}=q_i^\top d_j/\tau$,
where $\tau=0.02$ is the contrastive temperature.
We minimize the negative log-probability assigned to
the positive set, averaged over all valid queries
$\mathcal{V}$:
\begin{equation}
\mathcal{L}_{\mathrm{MP}}
= -\frac{1}{|\mathcal{V}|}
\sum_{i\in\mathcal{V}}
\log
\frac{\sum_{j\in\mathcal{P}_i}\exp(z_{ij})}
     {\sum_{j\in\mathcal{C}_i}\exp(z_{ij})}.
\label{eq:task}
\end{equation}
For queries with a single matching candidate, this
objective reduces to standard InfoNCE~\citep{infonce}.
When multiple occurrences of a valid target are present,
the objective instead maximizes their aggregate
probability mass. This connects the contrastive
supervision directly to the relevance structure
preserved during data construction.

\paragraph{Source-Homogeneous Batch Construction and
Distributed Optimization.}
While training across diverse retrieval sources promotes
broad modality and task coverage, indiscriminately mixing
heterogeneous candidates within a contrastive batch may
introduce comparisons that are incompatible with the
underlying retrieval objectives.
We therefore balance training exposure across sources
while maintaining task-compatible comparisons within
each optimization step.

Specifically, we employ source-homogeneous global batches,
where all devices draw examples from the same scheduled
training source at each step. Within each source, a
bounded-lookahead round-robin sampler interleaves data
shards and distributes repeated assets across batches,
encouraging candidate diversity while retaining known
positive relations. This complements the multi-positive
objective: the sampler reduces the concentration of
repeated targets, while the objective accommodates
valid matches that nevertheless co-occur within a batch.
Both \textsc{Omni2Vec}-3B and \textsc{Omni2Vec}-7B follow
the same data selection and batch schedule, with a
global batch size of 64 and 49,498 optimizer updates.

For distributed optimization, each device independently
encodes its local queries and candidates. Query embeddings
remain local, whereas candidate embeddings are gathered
across devices through a differentiable all-gather
operation. Task identifiers, target identities, and
validity masks are gathered alongside the embeddings
to construct $\mathcal{C}_i$ and $\mathcal{P}_i$.
This enables each local query to access the global pool
of task-compatible candidates and allows gradients to
propagate through candidate representations encoded on
remote devices. Padded entries are excluded from the
objective, and the loss is normalized by the global
number of valid queries.

\subsection{Modality-Conditioned Query Calibration}
\label{sec:conditioning}

\paragraph{Semantic Relevance and Modality Compliance.}
Omni-modal retrieval requires matching semantic content across
modalities, while a request may additionally specify an output
modality, such as \emph{find a video showing the same event}.
A successful result must satisfy both requirements.
A semantically relevant candidate in another modality is therefore
a \emph{wrong-modality distractor}.
When all candidates in a contrastive comparison share the same
modality, adding a common modality-dependent offset to their logits
leaves the softmax probabilities unchanged.
Such comparisons consequently provide no direct supervision for
these shared offsets.
We address this ambiguity through explicit query calibration
when retrieving from a mixed-modality candidate pool.

\paragraph{Estimating Fixed Modality Directions.}
Let $f_{\theta_0}$ denote the trained Omni2Vec encoder, which
produces unit-normalized embeddings.
We precompute candidate representations
$d_j=f_{\theta_0}(y_j,u_{d_j})$ and keep both the encoder and
candidate vectors fixed during calibration.

Using training candidate embeddings and their modality labels,
we estimate linear discriminant analysis (LDA) directions for
$\mathcal{M}=\{\mathrm{text},\mathrm{image},
\mathrm{video},\mathrm{audio}\}$.
Let $\mu_m$ denote the mean embedding of modality $m$,
$\bar{\mu}=|\mathcal{M}|^{-1}\sum_{m\in\mathcal{M}}\mu_m$,
and $\Sigma_{\mathrm{pool}}$ the pooled within-modality
covariance.
For embedding dimension $D$, we apply shrinkage toward a
scaled identity matrix:
\begin{equation}
\Sigma_{\mathrm{reg}}
=
(1-\lambda)\Sigma_{\mathrm{pool}}
+
\lambda\frac{\operatorname{tr}(\Sigma_{\mathrm{pool}})}{D}I_D,
\qquad \lambda=0.1.
\label{eq:lda_covariance}
\end{equation}
The unscaled modality directions are
\begin{equation}
v_m=\Sigma_{\mathrm{reg}}^{-1}(\mu_m-\bar{\mu}).
\label{eq:lda_raw_direction}
\end{equation}

To make their score contributions comparable, we scale each
direction by its target-versus-rest mean separation.
Let $\mathcal{Z}_m$ and $\mathcal{Z}_{\neg m}$ denote training
embeddings belonging to modality $m$ and all remaining modalities,
respectively. We define
\begin{align}
\Delta_m
&=
\frac{1}{|\mathcal{Z}_m|}
\sum_{z\in\mathcal{Z}_m}v_m^\top z
-
\frac{1}{|\mathcal{Z}_{\neg m}|}
\sum_{z\in\mathcal{Z}_{\neg m}}v_m^\top z,
\nonumber\\
w_m &= \frac{v_m}{\Delta_m}.
\label{eq:lda_direction}
\end{align}
For $\Delta_m>0$, this scaling preserves the direction's
orientation and gives $w_m$ a unit target-versus-rest mean
score separation on the training data.
It normalizes score separation rather than vector norm.
All statistics are estimated from training data, and the
resulting direction dictionary remains fixed.

\paragraph{Reading the Requested Modality.}
For instructions specifying a target modality from $\mathcal{M}$,
we use a lightweight instruction reader to identify the requested
output modality.
The frozen encoder separately embeds the instruction text $u_i$
into an instruction-only representation $h_i$.
A nonaffine LayerNorm and a linear classifier predict
the modality:
\begin{equation}
p_\psi(m\mid u_i)
=
\left[
\operatorname{softmax}
\left(W\operatorname{LN}(h_i)+b\right)
\right]_m,
\label{eq:instruction_reader}
\end{equation}
where $\psi=\{W,b\}$.
The reader is trained with cross-entropy on template-generated
instruction--modality pairs and frozen after development-set
checkpoint selection.
Training details are provided in the Appendix \ref{app:implementation_details}.

\paragraph{Query Calibration.}
For the query embedding $q_i=f_{\theta_0}(x_i,u_i)$,
the reader selects the target-modality direction,
which calibrates the query through a residual update:
\begin{align}
\widehat{m}_i
&=\arg\max_{m\in\mathcal{M}}p_\psi(m\mid u_i),
\nonumber\\
\widetilde{q}_i
&=\operatorname{norm}
\left(q_i+\alpha w_{\widehat{m}_i}\right).
\label{eq:residual}
\end{align}
The strength $\alpha$ is shared across queries and modalities
and selected by source-development Joint@1 using predicted
instruction routing.
The final configuration uses $\alpha=0.7$.
The encoder, modality directions, and candidate index
remain fixed throughout calibration.

\paragraph{Ranking Interpretation and Scope.}
Retrieval scores are computed against the existing
unit-normalized candidate embeddings:
\begin{align}
s(i,j\mid u_i)
&=\widetilde{q}_i^\top d_j
\nonumber\\
&=
\frac{
q_i^\top d_j+
\alpha w_{\widehat{m}_i}^\top d_j
}{
Z_i
},
\label{eq:conditional_score}
\end{align}
where $Z_i=\|q_i+\alpha w_{\widehat{m}_i}\|_2$
is constant across candidates for a given query.
The resulting ranking is therefore equivalent to adding
a scaled linear modality-discriminant score to the
original similarity.
Expressing this fusion as a query transformation supports
inner-product retrieval without modifying the candidate index
or filtering candidates by their modality labels at inference.

The term $w_{\widehat{m}_i}^\top d_j$ can vary even among
candidates of the same modality.
Calibration can therefore change both cross-modality preferences
and within-modality semantic ordering.
We analyze this trade-off using Joint@1 and within-target
accuracy (WT@1) in
Section~\ref{sec:analysis_modality_tradeoff}.

Calibration is enabled for mixed-modality retrieval requests
that specify a target modality.
The reader infers this modality from the instruction text.
Ordinary retrieval uses the original query embedding $q_i$.

\subsection{Public Training Data Construction}
\label{sec:training_data}

We train \textsc{Omni2Vec} on publicly available datasets spanning
eight retrieval families, with approximately three million
query--positive training exposures.
The mixture combines multimodal semantic matching,
instruction-following, and agent-oriented retrieval supervision.

\textbf{(1) Image.}
We use the MMEB training collection, covering classification,
VQA, image--text matching, and composed retrieval~\citep{vlm2vec}.
\textbf{(2) Video.}
We combine MSR-VTT, MSVD, DiDeMo, LLaVA-Hound,
and Something-Something V2~\citep{msrvtt,msvd,didemo,llavahound,something}.
\textbf{(3) Audio.}
We use AudioCaps, AVE, Clotho, Speech-COCO, FSD50K,
NSynth, Speech Commands, and
UrbanSound8K~\citep{audiocaps,ave,clotho,speechcoco,fsd50k,nsynth,speechcommands,urbansound8k}.
\textbf{(4) Visual Documents.}
We use PixMo-Docs and the public training splits of
ColPali and VisRAG~\citep{pixmo,cosyn,colpali,visrag}.
\textbf{(5) Text.}
We combine BGE-M3 passage retrieval data with
instruction-following pairs from Promptriever
and InF-IR~\citep{bgem3,promptriever,infir}.
\textbf{(6) Tool Documents.}
We combine the ToolRet and Tool-REX training
sets~\citep{shi2025toolret,toolret}.
\textbf{(7) GUI Trajectories.}
We use interaction data from AutoWebGLM, WebArena,
and WebLINX~\citep{autowebglm,webarena,weblinx}.
\textbf{(8) Agent Memory.}
We use EvoTrain-180K, pairing user queries with
annotated historical evidence~\citep{evoembedding}.
Data construction and sampling details are provided in
Appendix \ref{app:training_details}.

%% file: sec/4_Experiments.tex
\section{Experiments}
\label{sec:experiments}

\subsection{Experimental Setup}
\label{sec:experimental_setup}

\paragraph{Implementation Details.}
We initialize \textsc{Omni2Vec} from Qwen2.5-Omni and perform parameter-efficient fine-tuning using Low-Rank Adaptation (LoRA). Training is conducted on eight NVIDIA H100 GPUs with a learning rate of $1 \times 10^{-5}$. Additional implementation details, including the training data mixture and hyperparameter configurations, are provided in Appendix \ref{app:implementation_details}.

\paragraph{Evaluation Benchmarks and Metrics.}
We primarily evaluate \textsc{Omni2Vec} on MMEB-V3~\citep{mmebv3}, which covers text, image, video, audio, visual-document, and agent-centric retrieval tasks. Following the benchmark protocol, we report Hit@1 for image, video, audio, and agent tasks, where evaluation emphasizes identifying a relevant target at the top rank. For text and visual-document retrieval, we report nDCG@5 to account for graded relevance and ranking quality among the top retrieved candidates. We additionally evaluate on OmniSET, which contains semantically equivalent instances across modalities, to assess instruction-conditioned retrieval under different modality requirements.

\paragraph{Baselines.}
We compare \textsc{Omni2Vec} against twelve embedding model configurations, including five vision-language baselines (Qwen3-VL-Embedding, VLM2Vec, VLM2Vec-V2, and GME) and seven omni-modal baselines (WAVE, Omni-Embed-Nemotron, LCO-Embeddings-Omni, E5-Omni, and AuroLA-Omni), with different model sizes where applicable. Our main comparison prioritizes models trained on publicly available data or at broadly comparable data scales to ensure a balanced evaluation. Additional comparisons with WeMM-Embedding and Ovis-Embedding, which leverage substantially larger training corpora and proprietary or synthetic data, are provided in the Appendix \ref{app:large_scale_comparison}.

\begin{table}[!htbp]
\centering
\small
\setlength{\tabcolsep}{4pt}
\renewcommand{\arraystretch}{1.2}
\resizebox{0.99\textwidth}{!}{%
\begin{tabular}{lcccccccc}
\toprule
\textbf{Model} & \textbf{Image} & \textbf{Video} & \textbf{VisDoc} & \textbf{Audio} & \textbf{Text} & \textbf{Agent} & \textbf{Common$^{*}$} & \textbf{All} \\
\midrule

\textbf{\# of Datasets $\rightarrow$}
& 37 & 18 & 24 & 11 & 53 & 47 & 179 & 190 \\
\midrule

Qwen3-VL-Embedding (2B)
& 69.5 & \underline{55.9} & 70.6 & {-} & 39.2 & 39.3 & 51.4 & 48.4 \\

\rowcolor{gray!16}
Qwen3-VL-Embedding (8B)
& \textbf{72.1} & \textbf{58.6} & 70.9 & {-} & \underline{42.4} & 38.4 & \underline{53.0} & 49.9 \\

VLM2Vec-Qwen2VL (7B)
& 63.6 & 33.8 & 32.6 & {-} & 22.2 & 19.7 & 32.7 & 30.8 \\

\rowcolor{gray!16}
VLM2Vec-V2.0 (2B)
& 63.3 & 34.7 & 68.6 & {-} & 24.5 & 28.7 & 40.6 & 38.2 \\

GME (7B)
& 55.2 & 38.4 & 75.2 & {-} & 37.1 & 35.6 & 45.7 & 43.0 \\

\rowcolor{gray!16}
WAVE (7B)
& 41.5 & 43.1 & 42.8 & 31.8 & 13.7 & 11.3 & 26.0 & 26.0 \\

Omni-Embed-Nemotron (3B)
& 43.4 & 41.4 & 71.1 & 36.5 & 39.2 & 36.5 & 43.5 & 43.5 \\

\rowcolor{gray!16}
LCO-Embedding-Omni (7B)
& 49.6 & 48.4 & 68.7 & 43.2 & 32.4 & 27.8 & 41.3 & 41.3 \\

E5-Omni (3B)
& 63.5 & 48.9 & 73.5 & 30.8 & 26.7 & 36.9 & 44.6 & 44.6 \\

\rowcolor{gray!16}
E5-Omni (7B)
& \underline{70.5} & 50.8 & \underline{75.4} & 43.0 & 26.9 & 36.7 & 47.1 & 47.1 \\

AuroLA-Omni (3B)
& 63.8 & 48.9 & 69.2 & 46.8 & 35.2 & 36.5 & 47.3 & 47.3 \\

\rowcolor{gray!16}
AuroLA-Omni (7B)
& 66.3 & 52.0 & 69.7 & \underline{50.5} & 36.5 & 34.1 & 48.2 & 48.2 \\




\textbf{Omni2Vec (3B)}
  & 66.6 & 46.8 & 75.0 & 49.8 & 41.7 & \underline{45.2}
  & 52.6 & \underline{52.6} \\

\rowcolor{gray!16}
\textbf{Omni2Vec (7B)}
& 67.4 & 49.6 & \textbf{77.8} & \textbf{53.5} & \textbf{43.4} & \textbf{47.9} & \textbf{54.7} & \textbf{54.7} \\

\bottomrule
\end{tabular}%
}
\caption{
Performance comparison across Image, Video, VisDoc, Audio, Text, and Agent tasks.
\textit{$^{*}$ indicates that the overall score is averaged over available tasks only; the final All column averages over all modalities, treating missing ones as 0.}
}
\label{tab:main_results_overall_modalities}
\end{table}

\subsection{General Performance on MMEB-V3}

Table~\ref{tab:main_results_overall_modalities} compares Omni2Vec with representative embedding models across 190 MMEB-V3 datasets spanning six task families. Among the models included in this comparison, Omni2Vec (7B) achieves the highest overall score of \textbf{54.7}. Our 3B model ranks second with \textbf{52.6}, covering the same six task families with a smaller backbone. Detailed per-dataset results are provided in Appendix~\ref{app:detailed_results}.
Omni2Vec (7B) leads on audio, text, and agent tasks, achieving \textbf{53.5}, \textbf{43.4}, and \textbf{47.9}, respectively. Its audio score exceeds AuroLA-Omni (7B) by \textbf{3.0} points, and its text score exceeds Qwen3-VL-Embedding (8B) by \textbf{1.0} point. Omni2Vec (3B) also performs well on audio and agent tasks, scoring 49.8 and 45.2, respectively. On agent tasks, it surpasses every baseline shown and ranks second only to our 7B model.
Across the visual tasks, Omni2Vec is strongest on visual-document retrieval. The 7B model achieves \textbf{77.8}, surpassing E5-Omni (7B) by \textbf{2.4} points, and the 3B model reaches 75.0. On image and video tasks, Omni2Vec (7B) scores 67.4 and 49.6, respectively. Qwen3-VL-Embedding (8B) leads both families at 72.1 and 58.6, with the larger gap on video. Additional comparisons with models trained on substantially larger or partly proprietary data collections are reported in Appendix~\ref{app:large_scale_comparison}.

\subsection{Modality-Conditioned Retrieval on OmniSET}
\label{sec:exp_omniset}

We evaluate modality-conditioned retrieval on OmniSET, where the
top-ranked candidate must satisfy both the semantic intent and the
explicitly requested output modality.
We report Mod@1 for modality compliance and Joint@1 for simultaneous
modality and semantic correctness, with Joint@1 as the primary metric.
Omni-modal models are evaluated across 12 directed relations among
text, image, video, and audio (T/I/V/A).
Models without audio support are evaluated separately on the six
T/I/V relations; their aggregate scores are not directly comparable
to those from the full evaluation.

\begin{wraptable}[32]{r}{0.5\columnwidth}
\vspace{-2pt}
    \centering
    \small
    \setlength{\tabcolsep}{4pt}
    \renewcommand{\arraystretch}{1.08}
    \resizebox{\linewidth}{!}{%
        \begin{tabular}{lrr}
            \toprule
            \textbf{Method} & \textbf{Mod@1} & \textbf{Joint@1} \\
            \midrule
            \rowcolor{gray!16} \multicolumn{3}{l}{\textit{Pretrained Models: T/I/V/A (12 directions)}} \\
            WAVE (7B)~\citep{wave}
                & 7.76 & 7.59 \\
            Omni-Embed-Nemotron (3B)~\citep{nemotron}
                & 0.04 & 0.04 \\
            LCO-Embedding-Omni (7B)~\citep{xiao2025scaling}
                & 15.47 & 14.32 \\
            E5-Omni (3B)~\citep{e5omni}
                & 11.55 & 10.81 \\
            E5-Omni (7B)~\citep{e5omni}
                & 8.00 & 7.34 \\
            AuroLA-Omni (3B)~\citep{aurola}
                & 13.16 & 11.43 \\
            AuroLA-Omni (7B)~\citep{aurola}
                & 8.00 & 7.18 \\
            \midrule
            \rowcolor{gray!16} \multicolumn{3}{l}{\textit{Pretrained Models: T/I/V (6 directions)}} \\
            VLM2Vec (Qwen2-VL-7B)~\citep{vlm2vec}
                & 3.88 & 3.71 \\
            VLM2Vec-V2 (2B)~\citep{vlm2vecv2}
                & 1.57 & 1.24 \\
            Qwen3-VL-Embedding (2B)~\citep{qwen3vlembedding}
                & 6.52 & 6.02 \\
            Qwen3-VL-Embedding (8B)~\citep{qwen3vlembedding}
                & 5.28 & 4.79 \\
            GME (7B)~\citep{gme}
                & 5.12 & 4.54 \\
            \midrule
           \rowcolor{gray!16} \multicolumn{3}{l}{\textit{Post-hoc Baselines on Frozen Omni2Vec: T/I/V/A}} \\
            GR-CLIP~\citep{MixedModalitySearch}
                & 0.54 & 0.54 \\
            Procrustes (Global)~\citep{paischer2023linearalignment}
                & 10.52 & 9.69 \\
            Procrustes (TC)
                & 39.81 & 29.66 \\
            OLS (Global)~\citep{paischer2023linearalignment}
                & 29.21 & 20.21 \\
            OLS (TC)
                & 65.18 & 39.48 \\
            QB-Norm: IS (Global)~\citep{bogolin2022qbnorm}
                & 0.37 & 0.37 \\
            QB-Norm: DIS (Global)
                & 0.58 & 0.50 \\
            QB-Norm: IS (TC)
                & 1.61 & 1.61 \\
            QB-Norm: DIS (TC)
                & 0.70 & 0.62 \\
            \midrule
            \rowcolor{gray!16} \multicolumn{3}{l}{\textit{Omni2Vec Variants: T/I/V/A}} \\
            Frozen Base
                & 0.83 & 0.70 \\
            Fixed LDA + Dev-selected Strength (Ours)
                & \textbf{99.42} & \textbf{77.64} \\
            \midrule
            \rowcolor{gray!16} \multicolumn{3}{l}{\textit{Metadata-assisted Reference: T/I/V/A}} \\
            Keyword + Hard Filtering
                & 100.00 & 83.75 \\
            \bottomrule
        \end{tabular}%
    }
    \caption{\textbf{Modality-conditioned retrieval on OmniSET.}
    Mod@1 measures requested-modality compliance; Joint@1 requires
    both correct modality and semantic identity.
    TC denotes target-conditioned mappings or query banks.
    Post-hoc baselines share the frozen Omni2Vec backbone.
    The final fixed-LDA configuration uses $\alpha=0.7$.
    Metadata-assisted hard filtering provides an upper bound
    for the frozen base under its original similarity scores.}
    \label{tab:omniset_main}
\end{wraptable}

\paragraph{Pretrained embeddings struggle with modality compliance.}
As shown in Table~\ref{tab:omniset_main}, all evaluated pretrained
omni-modal models achieve Joint@1 below 15\%.
Their low Mod@1 scores indicate that failures extend beyond
semantic discrimination: the retrieved candidates frequently
violate the requested output modality.
Visual-language models exhibit a similar pattern on the separate
T/I/V evaluation, with Joint@1 below 7\%.
Our frozen \textsc{Omni2Vec} base likewise achieves only 0.83\%
Mod@1 and 0.70\% Joint@1.
These results show that semantic embedding models do not
automatically provide effective control over the modality of
retrieved outputs.

\paragraph{Fixed query calibration improves conditional retrieval.}
Our final method applies fixed, training-data-estimated LDA
directions to query embeddings, using a shared strength
$\alpha=0.7$ selected by source-dev Joint@1.
It achieves 99.42\% Mod@1 and 77.64\% Joint@1, improving Joint@1
by 76.94 percentage points over the frozen base.
It also exceeds all evaluated post-hoc baselines on the same
backbone by 38.16 percentage points over the strongest
alternative (target-conditioned OLS at 39.48\% Joint@1).
The intervention keeps the candidate index unchanged,
preserves standard inner-product search, and does not use
candidate modality labels for filtering.
The effect of calibration on semantic ranking within the target
modality is examined in
Section~\ref{sec:analysis_modality_tradeoff}.

\paragraph{Approaching the metadata-assisted upper bound.}
To quantify the remaining room for improvement in modality
control, we establish a metadata-assisted upper bound for
the frozen base encoder by explicitly filtering candidates
according to the requested modality.
This oracle modality filtering achieves 83.75\% Joint@1,
representing the performance attainable under perfect modality
selection while preserving the original semantic ranking.
Without access to candidate modality metadata at inference,
our method achieves 77.64\% Joint@1, narrowing the gap to
this upper bound from 83.05 to 6.11 percentage points.
These results demonstrate that modality-conditioned query
calibration can largely recover the benefits of explicit
modality filtering directly through embedding-space retrieval.

%% file: sec/5_analysis.tex
\section{Analysis}
\label{sec:analysis}

\subsection{Model and Training Data Scaling}
\label{sec:model_data_scaling}

\begin{figure*}[t]
    \centering
    \includegraphics[width=0.99\textwidth]{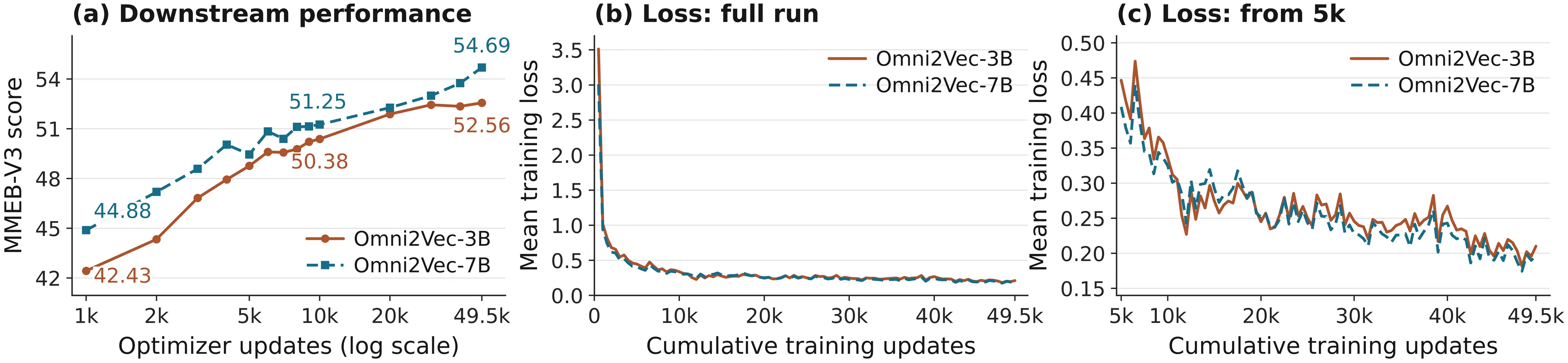}
    \caption{\textbf{Downstream performance and training dynamics.}
    (a) Mean score across 190 MMEB-V3 tasks for Omni2Vec-3B and
    Omni2Vec-7B at matched training checkpoints. Each marker denotes
    an evaluation; scores are annotated at 1k, 10k, and the final
    checkpoint (49,498 updates). The logarithmic horizontal axis
    emphasizes the early training stage.
    (b) Training loss over the full run.
    (c) A zoomed view of training loss from 5,000 updates onward.
    In both loss panels, losses are reported on a common scale and
    averaged over non-overlapping windows of 500 updates, with each
    mean plotted at the window's final update. The last window
    contains 498 updates. Both loss panels use linear axes.}
    \label{fig:model_data_scaling}
\end{figure*}

We examine how embedding performance changes with backbone size and
cumulative exposure to training data. We evaluate Omni2Vec-3B and
Omni2Vec-7B on all 190 MMEB-V3 tasks every 1,000 updates through
step 10,000, and additionally at steps 20,000, 30,000, 40,000,
and 49,498. Both models follow the same training data order with
a global batch size of 64, reaching 640,000 training examples seen
by step 10,000 and 3,167,872 (approximately 3.17 million) by the
final checkpoint, counting repeated examples.
Figure~\ref{fig:model_data_scaling}(a) shows that Omni2Vec-7B
outperforms Omni2Vec-3B at all 14 matched checkpoints. The largest
gains for both models occur early. Between steps 1,000 and 10,000,
the 3B model improves from 42.43 to 50.38 (+7.95 points), while the
7B model improves from 44.88 to 51.25 (+6.37 points). Over the next
39,498 updates, the models gain a further 2.18 and 3.44 points,
respectively, reaching 52.56 and 54.69. Thus, additional exposure
to the training mixture yields further overall improvements in
retrieval performance, with smaller gains per update later in
training. The consistent advantage of the 7B model supports
scaling the backbone at a fixed exposure budget.

The training objective follows a similar pattern
(Figure~\ref{fig:model_data_scaling}(b,c)). Mean contrastive loss
falls sharply early in training and declines more gradually
thereafter, with fluctuations across windows. From the window
ending at step 10,000 to the final window, mean loss falls from
0.336 to 0.210 for 3B and from 0.325 to 0.197 for 7B.
The larger model has lower loss in 78 of the 99 windows.
Together with the downstream gains, these results show that both
models benefited from training beyond 10,000 updates. The observed trends suggest that larger training datasets and longer
training may yield further reductions in loss and improvements in
downstream performance. We provide training loss curves for each task family in Appendix~\ref{app:task_family_loss}.

\subsection{Backbone Transferability}
\label{sec:backbone_transfer}

\begin{wraptable}[15]{r}{0.5\columnwidth}
\vspace{-12pt}
    \centering
    \small
    \setlength{\tabcolsep}{4pt}
    \renewcommand{\arraystretch}{1}
    \resizebox{\linewidth}{!}{%
        \begin{tabular}{lcc}
            \toprule
            \textbf{Task family}
                & \textbf{Omni2Vec-7B}
                & \textbf{Hybrid} \\
            \midrule
            Image   & 67.36 & 68.16 \\
            Video   & 49.60 & 51.73 \\
            VisDoc  & 77.83 & 76.66 \\
            Audio   & 53.54 & 41.37 \\
            Text    & 43.35 & 44.11 \\
            Agent   & 47.91 & 47.19 \\
            \midrule
            Non-audio (179) & 54.76 & \textbf{55.02} \\
            All (190)       & \textbf{54.69} & 54.23 \\
            \bottomrule
        \end{tabular}%
    }
    \caption{\textbf{Backbone transfer on MMEB-V3.}
    Hybrid pairs Qwen3.5-9B with the Qwen2.5-Omni-7B audio
    encoder. Each column reports task-level macro-averages
    from a single checkpoint. }
    \label{tab:backbone_transfer}
\vspace{-4pt}
\end{wraptable}

To examine whether the Omni2Vec training framework transfers
across backbones, we pair the Qwen3.5-9B vision--language
backbone with the pretrained audio encoder from Qwen2.5-Omni-7B.
A trainable linear projector maps the 3,584-dimensional audio
features into the 4,096-dimensional representation space of
Qwen3.5. We freeze the vision and audio encoders and jointly
train the projector and language-side LoRA adapters with the
Omni2Vec contrastive objective. As shown in
Table~\ref{tab:backbone_transfer}, the hybrid scores 0.80 points
higher on image, 2.13 higher on video, and 0.76 higher on text
than Omni2Vec-7B. Across the 179 non-audio tasks, it averages
55.02 compared with 54.76 for Omni2Vec-7B. These results support
the portability of the training framework, although differences
in training data exposure also contribute uncertainty to the
comparison.

Audio shows the largest gap between the two models. The hybrid
scores 41.37 on audio, 12.17 points below Omni2Vec-7B. Although
audio accounts for only 11 of the 190 tasks, this gap outweighs
the hybrid's modest advantage on the remaining tasks, yielding
overall scores of 54.23 and 54.69, respectively. One possible
explanation is that the audio encoder and the Qwen3.5 language
backbone were pretrained separately. Their interface therefore
relies on the projector and language adapters learned during
contrastive training. A controlled comparison with an additional
audio--language alignment stage would help test this explanation.

\subsection{Visual Input Budget Analysis}
\label{sec:visual_embedding_tasks}

We study how visual input configurations affect performance on the image, visual document, and video tasks of MMEB-V3. Omni2Vec-7B is trained with 8 video frames and a 1M-pixel budget. To examine alternative visual budgets, we vary the pixel budget for images and document pages, and both the frame count and pixel budget for videos. For a consistent comparison across configurations, we set \texttt{max\_len}=8192 throughout this analysis, whereas the main evaluation uses 2048. Consequently, the 8-frame, 1M-pixel video reference scores 49.70 here, compared with 49.60 in the main table (Table~\ref{tab:backbone_transfer}). The processor preserves visual tokens, so the actual input length varies with the visual configuration.

\begin{wraptable}[14]{r}{0.5\columnwidth}
\vspace{-10pt}
    \centering
    \small
    \setlength{\tabcolsep}{4pt}
    \renewcommand{\arraystretch}{1.08}
    \resizebox{\linewidth}{!}{%
        \begin{tabular}{@{}lrrrr@{}}
            \toprule
            & \multicolumn{2}{c}{8 frames}
            & \multicolumn{2}{c}{32 frames} \\
            \cmidrule(lr){2-3}\cmidrule(l){4-5}
            Task & 1M & 4M & 1M & 4M \\
            \midrule
            Action classification (5)
                & 60.09 & 60.49 & 58.86 & \textbf{65.95} \\
            Video retrieval (5)
                & 43.61 & 39.93 & \textbf{47.55} & 46.37 \\
            Video QA (5)
                & 58.31 & 57.04 & \textbf{58.35} & 58.20 \\
            Temporal grounding (3)
                & 28.18 & 25.40 & \textbf{28.34} & 23.07 \\
            \midrule
            All video tasks (18)
                & 49.70 & 47.97 & 50.49 & \textbf{51.21} \\
            \bottomrule
        \end{tabular}%
    }
    \caption{\textbf{Video input budget analysis.}
    Hit@1 (\%) for Omni2Vec-7B under four input configurations.
    Pixel budgets are per clip (1M = 1,003,520 pixels).
    Parentheses indicate the number of datasets; each dataset
    receives equal weight in the overall mean.}
    \label{tab:video_input_budget}
\vspace{-4pt}
\end{wraptable}

\paragraph{Video frame count and spatial resolution.}
Table~\ref{tab:video_input_budget} shows that the effect of increasing spatial resolution depends on the number of sampled frames. With 8 frames, increasing the pixel budget from 1M to 4M reduces mean Hit@1 from 49.70 to 47.97. With 32 frames, the same increase improves it from 50.49 to 51.21. We use the 8-frame, 1M-pixel setting as the reference for comparisons within this analysis.
The preferred allocation varies by task. Action classification gains 5.86 points when moving from 8 frames at 1M pixels to 32 frames at 4M pixels, but benefits little from increasing resolution alone. Video retrieval performs best with 32 frames at 1M pixels, gaining 3.94 points over the reference, suggesting that distributing the same pixel budget across more frames can be beneficial. Video QA remains relatively stable between the two extreme configurations, although individual datasets vary: EgoSchema gains 6.20 points, while ActivityNetQA loses 5.10. Temporal grounding drops by 5.11 points, primarily due to a 16.25-point decline on QVHighlights; Charades-STA and MomentSeeker instead gain 0.41 and 0.50 points, respectively.

\paragraph{Image and visual document retrieval.}
Increasing the pixel budget from 1M to 2M to 4M reduces mean Hit@1 across the 37 image tasks from 67.33 to 66.14 to 65.61. This decline is largely driven by DocVQA (70.90 to 38.30) and InfographicsVQA (54.40 to 29.30). In contrast, mean nDCG@5 across the 24 visual document retrieval tasks remains nearly unchanged at 73.68, 73.79, and 73.69. This difference is particularly evident when comparing document question answering with document retrieval: DocVQA is sensitive to resolution, whereas ViDoRe-DocVQA changes only from 57.49 to 57.95 across the same fourfold increase in pixel budget.

\subsection{Improving Embedding Models with KL Distillation}
\label{sec:kl-distillation}

We investigate whether a retrieval embedding model can benefit
from relative candidate scores produced by a stronger teacher.
On the 18 video retrieval-style tasks in MMEB-V3 (hereafter
\textbf{Video18}), \textbf{WeMM-Embedding-9B} serves as a strong
teacher. Using eight frames per video, a total pixel budget of
roughly one million pixels, and a maximum sequence length of
8,192, it reaches 64.26 macro-average Hit@1, compared with
49.70 for \textbf{Omni2Vec-7B}. This 14.56-point gap motivates
two experiments: adding KL distillation during continued training,
and comparing training objectives from a shared base model.

\begin{wrapfigure}[19]{r}{0.50\columnwidth}
    \vspace{-10pt}
    \centering
    \includegraphics[width=\linewidth]{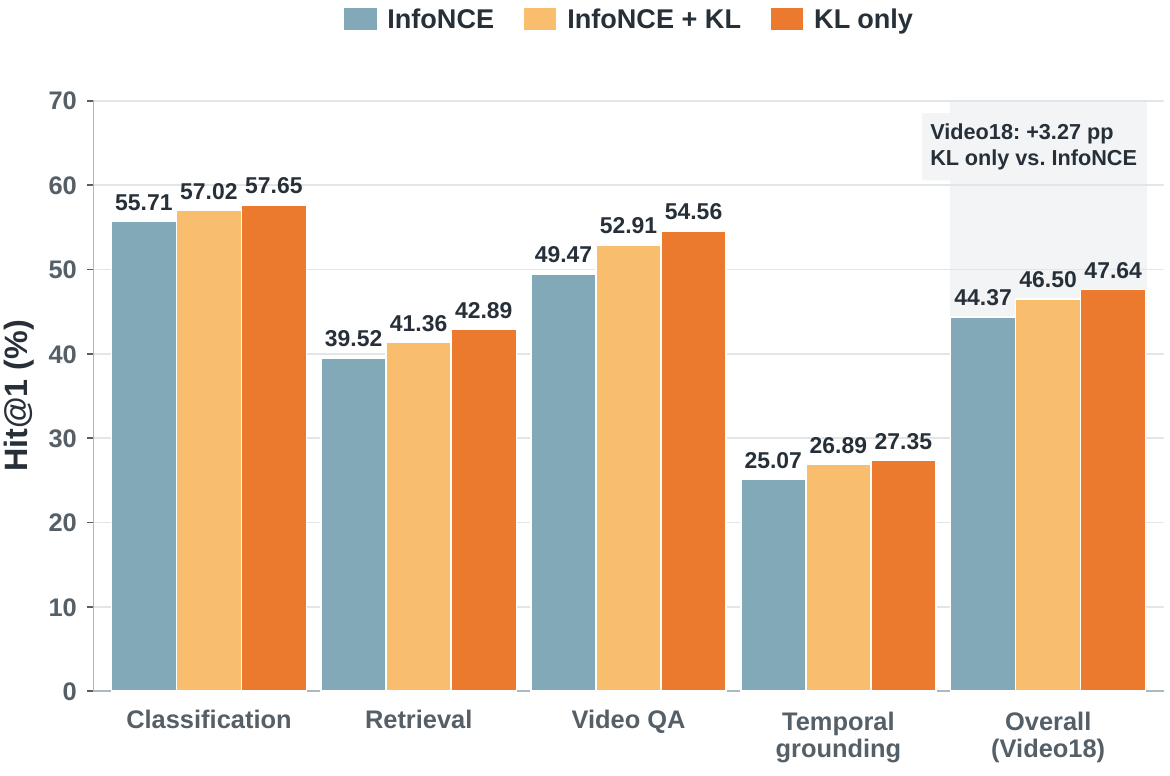}
    \vspace{-8pt}
    \caption{\textbf{Training objectives under a fixed video budget.}
    Macro-average Hit@1 (\%) is reported for classification,
    retrieval, question answering, temporal grounding, and
    the overall Video18 benchmark. All students share the same
    base model, training data, and optimization schedule.
    KL-only performs best in all categories and improves
    Video18 by 3.27 points over InfoNCE.}
    \label{fig:kl_distillation_objectives}
    \vspace{-10pt}
\end{wrapfigure}

\paragraph{Continued training of Omni2Vec-7B.}
Starting from the trained Omni2Vec-7B checkpoint, we replay
755 distinct training queries from DiDeMo, MSR-VTT, and MSVD
across 128 updates under identical queries, candidates, and
training budgets. The control uses InfoNCE, whereas the
distillation run adds a KL term on queries where the teacher
ranks an annotated positive first. InfoNCE continuation
achieves 49.73 on Video18, while adding KL reaches 49.83,
a modest gain of 0.10 points over the matched control.

\paragraph{Comparing objectives from the base model.}
Next, we initialize three students from Qwen2.5-Omni-7B with
identical fresh LoRA weights and train each for one epoch on
400k video--text pairs, holding data order, in-batch candidates,
and the optimizer schedule fixed. For each query, InfoNCE uses
the annotated positives, whereas KL distillation aligns the
student's candidate distribution with that of the frozen WeMM
teacher. We compare InfoNCE, forward KL alone, and an equal-weight
combination of both losses.
As shown in Figure~\ref{fig:kl_distillation_objectives}, KL alone
achieves the highest score in every reported category, raising
Video18 from 44.37 to 47.64 ($+3.27$ points) and exceeding the
mixed objective by 1.14 points. These gains extend beyond retrieval:
KL improves 15 of the 18 tasks, with the largest average gain in
question answering (about 5.1 points), followed by retrieval
($+3.37$ points). Because the teacher ranks an annotated positive
first on 99.18\% of training queries within their batches, its
output distribution provides useful supervision on the relative
plausibility of alternative candidates, even when top-1 agreement
already holds.

Overall, KL distillation yields only a small gain during brief
continuation but a substantial gain when training from the base
model for a full epoch. Because these two settings differ in
initialization, data coverage, and update budget, future work
should isolate the effect of the starting checkpoint under a
fixed data and compute budget, and test whether teachers
specialized in other retrieval domains provide comparable benefits.

\subsection{Query Adaptation and Instruction Access}
\label{sec:analysis_query_adaptation}

We examine exploratory query adaptation, compare statistical
modality directions, and analyze the balance between modality
control and semantic preservation.
Alongside Mod@1 and Joint@1, we report within-target accuracy
(WT@1): semantic top-1 accuracy after restricting candidates
to the requested modality while retaining the method's scores.
This diagnostic separates within-target ranking from
cross-modality competition.

We first explore whether a lightweight residual adapter can
learn modality-conditioned retrieval directly from query
representations.
The embedding encoder and candidate index remain frozen.
For a query embedding $q$, the query-only configuration applies
\begin{equation}
\widetilde q
=
\operatorname{norm}\!\left(q+\alpha A_{\phi}(q)\right),
\label{eq:analysis_query_adapter}
\end{equation}
where $A_{\phi}$ is a trainable residual adapter.
The instruction-augmented configuration additionally receives
an instruction-only embedding $h(u)$, replacing
$A_{\phi}(q)$ with $A_{\phi}(q,h(u))$.
Both configurations use conditional retrieval supervision
and within-target ranking preservation, without an explicit
modality direction or instruction reader.
The query embedding $q$ already encodes the retrieval
instruction; $h(u)$ provides a separate representation
of its text.

\begin{table}[!htbp]
\centering
\small
\setlength{\tabcolsep}{3pt}
\renewcommand{\arraystretch}{1}
\resizebox{0.7\columnwidth}{!}{%
\begin{tabular}{lrrrr}
\toprule
& \multicolumn{2}{c}{Original}
& \multicolumn{2}{c}{Reworded} \\
\cmidrule(lr){2-3}
\cmidrule(lr){4-5}
Configuration
    & Joint@1 & WT@1
    & Joint@1 & WT@1 \\
\midrule
Frozen Base
    & 0.70 & 83.75 & 0.66 & 83.33 \\
Query-Only Adapter
    & 29.50 & 83.58 & 25.48 & 82.85 \\
Query + Instruction Adapter
    & 49.46 & 83.90 & 35.20 & 83.53 \\
\bottomrule
\end{tabular}%
}
\caption{\textbf{Exploratory query adaptation.}
Scores are percentages over twelve modality relations.
Adapters are trained on ten relations, excluding
image-to-video and video-to-image.
Configurations are selected on source-development data
and evaluated under original and reworded instructions
without further adjustment.
Both adapters omit explicit modality directions and
instruction-reader predictions.}
\label{tab:omniset_query_adaptation}
\end{table}

Table~\ref{tab:omniset_query_adaptation} shows that query-only
adaptation improves original-instruction Joint@1 from 0.70\%
to 29.50\%, while retaining 83.58\% WT@1.
The instruction-augmented configuration reaches 49.46\%
Joint@1 and 83.90\% WT@1.
These results demonstrate that lightweight adaptation can
improve conditional retrieval while largely preserving
within-target semantic ranking.
Under reworded instructions, Joint@1 decreases to 25.48\%
and 35.20\% for the two adapters, respectively, while WT@1
remains above 82\%.
The larger changes in Joint@1 than WT@1 suggest that
instruction-dependent modality selection remains challenging
for these configurations.
We therefore examine training-derived modality directions
as an alternative steering mechanism.

\subsection{Effect of Modality Direction Construction}
\label{sec:analysis_modality_directions}

\begin{figure}[tbp]
    \centering
    \includegraphics[width=0.485\linewidth]{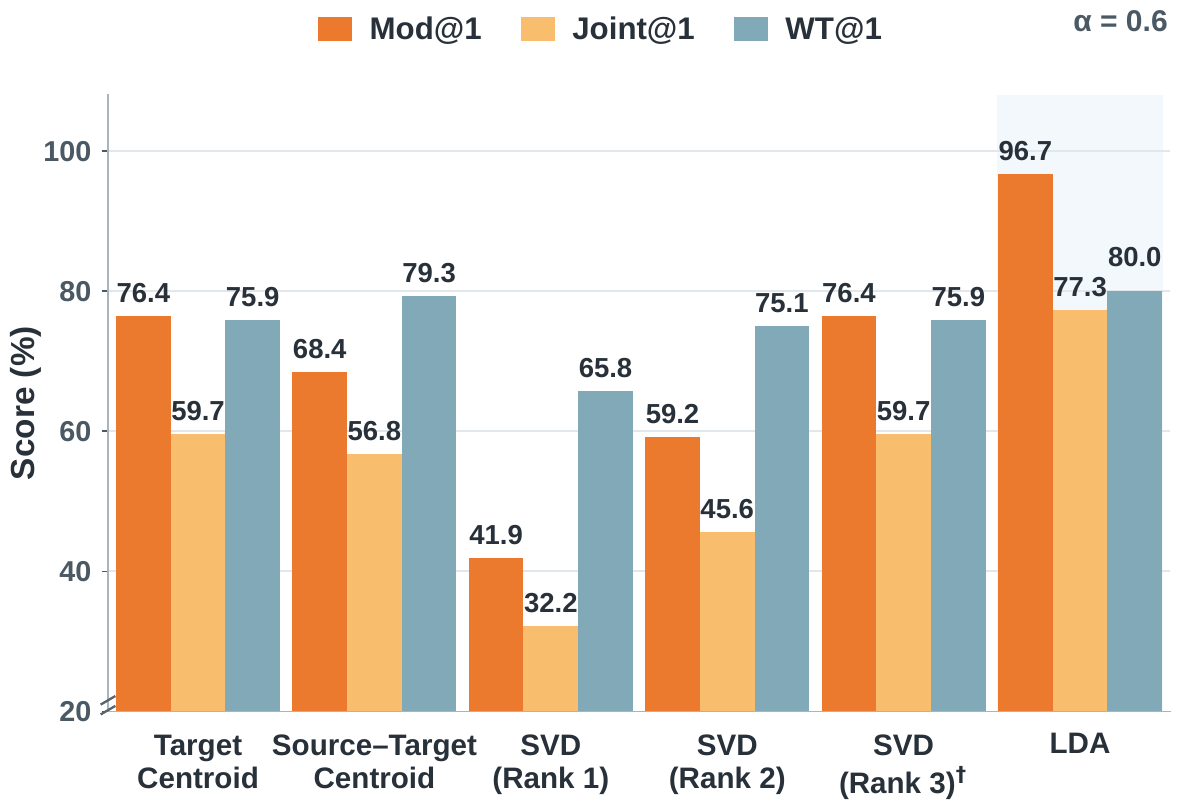}\hfill
    \includegraphics[width=0.485\linewidth]{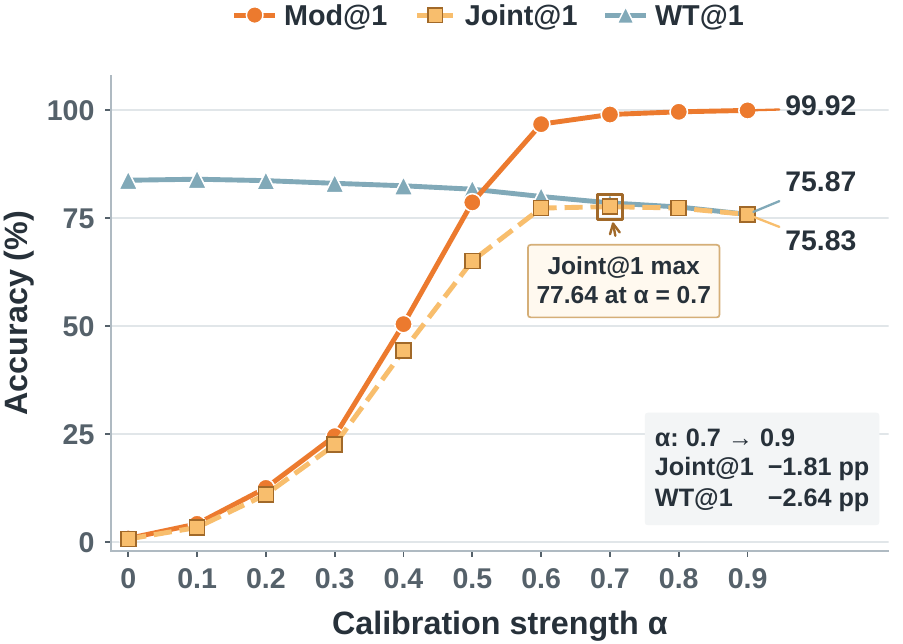}\par
    \noindent
    \begin{minipage}[t]{0.485\linewidth}
        \caption{\textbf{Modality direction construction at fixed
        calibration strength.}
        All methods use the same frozen queries and candidates at
        $\alpha=0.60$. Mod@1, Joint@1, and WT@1 are averaged over
        twelve retrieval directions under the original instructions.
        SVD projects the centered modality means onto their leading
        right-singular vectors, while LDA uses within-modality covariance.
        $^{\dagger}$Rank-three SVD recovers the centroid directions
        because the four centered means span at most three dimensions.}
        \label{fig:omniset_direction_construction}
    \end{minipage}\hfill
    \begin{minipage}[t]{0.485\linewidth}
        \caption{\textbf{Calibration strength and semantic
        preservation.}
        We vary $\alpha$ in
        $q'=\operatorname{normalize}(q+\alpha w_{\widehat m})$,
        where the instruction reader predicts the target modality
        $\widehat m$. The encoder, reader, LDA directions, and candidate
        vectors remain fixed. WT@1 measures semantic accuracy within
        the requested modality using the same calibrated scores.
        Increasing $\alpha$ from $0.7$ to $0.9$ raises Mod@1 but
        lowers both Joint@1 and WT@1.}
        \label{fig:omniset_strength_tradeoff}
    \end{minipage}
\end{figure}

We compare centroid-, SVD-, and LDA-based directions using
the same frozen query embeddings and candidate index.
Each construction applies
$q'=\operatorname{normalize}(q+\alpha d)$
with a shared coefficient $\alpha=0.60$.
Figure~\ref{fig:omniset_direction_construction} shows that
target-centroid directions achieve 59.65\% Joint@1,
substantially above the frozen base's 0.70\%.
The source--target centroid yields lower Joint@1
(56.77\%) but higher WT@1 (79.33\% versus 75.87\%),
illustrating different balances between modality control
and semantic preservation.
Increasing the SVD rank from one to three raises Joint@1
from 32.18\% to 59.65\%.
Rank three reproduces the target-centroid result because
it preserves the span of the centered modality means.
LDA achieves the highest Mod@1 (96.74\%), Joint@1
(77.31\%), and WT@1 (79.99\%) among the evaluated
constructions at this coefficient.
These results support covariance-aware directions for
modality calibration.
The comparison evaluates complete constructions, including
their scaling, under a common coefficient rather than
individually optimized strengths.

\subsection{Modality Control and Semantic Preservation}
\label{sec:analysis_modality_tradeoff}

We fix the encoder, LDA directions, candidate vectors,
and instruction reader, and vary only the shared calibration
strength $\alpha$.
The sensitivity grid is
$\{0,0.1,\ldots,0.9\}$.
The final configuration remains $\alpha=0.7$, determined
by the earlier source-development selection; the test curves
are used only to characterize sensitivity.
The frozen base achieves 83.75\% WT@1 but only 0.70\%
Joint@1, revealing the gap between retrieval within the
target modality and successful retrieval from the mixed pool.
As shown in Figure~\ref{fig:omniset_strength_tradeoff},
Mod@1 increases throughout the evaluated range, while
Joint@1 initially improves and then declines.
WT@1 rises slightly to 83.99\% at $\alpha=0.1$ and
decreases thereafter.

From $\alpha=0.5$ to $0.6$, Joint@1 increases from 65.10\%
to 77.31\%, while WT@1 decreases from 81.68\% to 79.99\%.
In this range, improved modality selection outweighs the
loss in within-target ranking accuracy.
Increasing $\alpha$ from $0.6$ to $0.7$ yields a small
numerical Joint@1 gain of 0.33 percentage points, accompanied
by a 1.48-point WT@1 decrease.
From $\alpha=0.7$ to $0.9$, Mod@1 rises from 99.42\%
to 99.92\%, but Joint@1 falls from 77.64\% to 75.83\%
and WT@1 from 78.51\% to 75.87\%.
Thus, near-saturated modality compliance does not guarantee
better conditional retrieval: stronger calibration can
increasingly disrupt semantic ranking.
With fixed scores and consistent tie handling,
Joint@1 cannot exceed WT@1.
Their difference measures the accuracy recoverable through
target-modality filtering under unchanged scores.
For the frozen base, this gap is 83.05 percentage points
(83.75\% versus 0.70\%).
It narrows to 0.87 points at $\alpha=0.7$
(78.51\% versus 77.64\%) and 0.04 points at $\alpha=0.9$
(75.87\% versus 75.83\%).
However, WT@1 at $\alpha=0.9$ is 7.88 points below the
frozen base.
These results distinguish successful modality selection
from semantic preservation and show why both Joint@1
and WT@1 are needed to assess query calibration.

%% file: sec/6_conclusion.tex
\section{Conclusion and Future Directions}

We presented \textsc{Omni2Vec}, an open and reproducible framework
for learning what to retrieve and controlling which modality to return.
Trained exclusively on public datasets with a multi-positive contrastive
objective, the encoder achieves an overall score of 54.7 across 190
MMEB-V3 tasks. Beyond semantic alignment, instruction-conditioned
query calibration with fixed LDA directions enables explicit control
over the requested output modality without modifying the candidate
index. On OmniSET, this improves Joint@1 from 0.70\% to 77.64\%,
achieving 99.42\% modality compliance. Our analysis further reveals
a trade-off between modality compliance and within-modality semantic
preservation, highlighting the importance of jointly modeling these
two aspects of omni-modal retrieval.

\paragraph{Future directions.}
Our training dynamics show continued performance improvements
with increasing training steps and cumulative data exposure,
suggesting considerable potential for scaling up training data
and extending training schedules.
Visual tasks, particularly video tasks, remain an important
direction for improvement. Our analysis demonstrates the benefits
of increasing the number of sampled video frames, motivating
further exploration of richer temporal representations and
more effective visual input configurations during both training
and inference. Moreover, KL distillation provides a promising
alternative to conventional contrastive learning under limited
training budgets. In our controlled video experiment, KL
distillation outperforms InfoNCE by 3.27 points across 18 tasks
under matched data and update budgets, suggesting that richer
teacher supervision can improve learning effectiveness.
Future work could extend distillation to larger-scale training
and other modalities. Finally, while our current approach relies
on post-hoc query calibration with fixed LDA directions, a
promising direction is to incorporate modality-conditioned
supervision directly into encoder training. By jointly optimizing
semantic relevance and target-modality compliance, we aim to
enable embedding models to intrinsically follow modality
instructions while preserving fine-grained semantic ranking,
reducing the need for post-hoc calibration.
\newpage

%% file: sec/X_suppl.tex

\section{Training Data Sources and Construction}
\label{app:training_details}

\subsection{Overview and Data Composition}

Omni2Vec is trained on publicly available datasets spanning
eight retrieval families: image, video, visual documents,
audio, text, tools, GUI trajectories, and agent memory.
These sources provide complementary supervision for general
semantic matching, instruction-dependent retrieval, and
agent-oriented applications.
Table~\ref{tab:app_training_data_mix} summarizes the reference
training mixture.
The reported proportions measure query--positive training
exposures rather than unique media assets.
Different queries or retrieval relations may share the same
underlying content, and repeated sampling contributes
additional exposures.

\begin{table}[h]
\centering
\small
\setlength{\tabcolsep}{4pt}
\renewcommand{\arraystretch}{1.12}
\begin{tabular}{@{}p{0.16\textwidth}rp{0.60\textwidth}@{}}
\toprule
\textbf{Family} & \textbf{Exposure share}
    & \textbf{Public data sources} \\
\midrule
Image & 27.1\%
    & MMEB image training collection~\citep{vlm2vec}. \\
Video & 16.9\%
    & MSR-VTT~\citep{msrvtt}, MSVD~\citep{msvd},
      DiDeMo~\citep{didemo}, LLaVA-Hound~\citep{llavahound},
      and Something-Something V2~\citep{something}. \\
Visual documents & 15.8\%
    & PixMo-Docs~\citep{pixmo,cosyn},
      ColPali training set~\citep{colpali},
      and VisRAG in-domain training data~\citep{visrag}. \\
Audio & 8.8\%
    & AudioCaps~\citep{audiocaps}, AVE~\citep{ave},
      Clotho~\citep{clotho}, Speech-COCO~\citep{speechcoco},
      FSD50K~\citep{fsd50k}, NSynth~\citep{nsynth},
      Speech Commands~\citep{speechcommands},
      and UrbanSound8K~\citep{urbansound8k}. \\
Text & 13.1\%
    & BGE-M3 training data~\citep{bgem3},
      Promptriever~\citep{promptriever},
      and the MS MARCO component of InF-IR~\citep{infir}. \\
Tools & 9.6\%
    & ToolRet~\citep{shi2025toolret}
      and Tool-REX~\citep{toolret} training sets. \\
GUI & 3.8\%
    & AutoWebGLM~\citep{autowebglm},
      WebArena~\citep{webarena}, and WebLINX~\citep{weblinx}. \\
Memory & 4.9\%
    & EvoTrain-180K~\citep{evoembedding}, converted into
      query--evidence retrieval pairs. \\
\midrule
Total & 100.0\% & Eight retrieval families. \\
\bottomrule
\end{tabular}
\caption{\textbf{Reference training mixture.}
Shares are rounded proportions of query--positive training
exposures, not unique-asset counts.
A dataset may contribute multiple retrieval relations.}
\label{tab:app_training_data_mix}
\end{table}

\subsection{Family-Specific Construction}

\paragraph{Image.}
We preserve the task relations in the MMEB training
collection~\citep{vlm2vec}.
Classification pairs images with category descriptions;
visual question answering pairs image-conditioned questions
with annotated answers; image--text sources provide
cross-modal pairs; and composed retrieval combines a
reference image with a modification instruction to retrieve
the target image.
Repeated references to the same image retain a shared
media identity.

\paragraph{Video.}
MSR-VTT~\citep{msrvtt}, MSVD~\citep{msvd},
DiDeMo~\citep{didemo}, LLaVA-Hound~\citep{llavahound},
and Something-Something V2~\citep{something}
provide caption, question-answer, and action-label supervision.
We preserve clip identities when constructing text--video,
video-question-answering, and action-classification relations.
The reference configuration uniformly samples at most eight
frames per clip.
Multiple captions or questions associated with one clip
are counted as distinct supervision records rather than
independent videos.

\paragraph{Visual Documents.}
We use query--page pairs from ColPali~\citep{colpali}
and VisRAG~\citep{visrag}, together with question--answer
annotations from PixMo-Docs~\citep{pixmo,cosyn}.
For PixMo-Docs, the question serves as the query and the
corresponding document image as the positive candidate;
the answer is not appended to the candidate input.
Questions referring to the same page share its candidate
identity, while distinct pages remain separate retrieval items.

\paragraph{Audio.}
We use AudioCaps~\citep{audiocaps}, AVE~\citep{ave},
Clotho~\citep{clotho}, Speech-COCO~\citep{speechcoco},
FSD50K~\citep{fsd50k}, NSynth~\citep{nsynth},
Speech Commands~\citep{speechcommands},
and UrbanSound8K~\citep{urbansound8k}.
The mixture covers caption retrieval, speech,
environmental sounds, instrument classification,
and audio--visual associations.
Waveforms are decoded and resampled using the backbone's
native audio frontend.
Paired examples retain recording identities, while
classification labels are qualified by their source.
For sources such as Speech-COCO, linked image assets are
retained to preserve the released cross-modal relations.

\paragraph{Text.}
BGE-M3~\citep{bgem3} provides general and multilingual
retrieval supervision.
Promptriever~\citep{promptriever} and the MS MARCO
component of InF-IR~\citep{infir} contribute
instruction-dependent relevance annotations.
We normalize field types and whitespace while preserving
instructions and their semantic constraints.
We retain selected source-provided negatives from the
instruction-retrieval collections.

\paragraph{Tool Documents.}
We represent tools using their released textual descriptions.
For ToolRet~\citep{shi2025toolret}, each query contributes
one deterministically selected positive and one
source-provided negative.
Candidates matching a known positive description for that
query are excluded from negative selection.
Tool-REX~\citep{toolret} contributes released
query--tool positives; randomly constructed rejected
responses are not used as semantic hard negatives.
Normalized tool descriptions receive consistent candidate
identities.

\paragraph{GUI Trajectories.}
We construct instruction-to-trajectory and
instruction-conditioned view-retrieval examples from
AutoWebGLM~\citep{autowebglm}, WebArena~\citep{webarena},
and WebLINX~\citep{weblinx}.
Textual views retain the released instruction, action,
or state descriptions, and visual views use the associated
screenshots.
For a view containing multiple screenshots, the reference
single-image configuration uses the final screenshot.
Trajectory and relation identities retain the association
between each request and its target view.

\paragraph{Agent Memory.}
We construct query--memory pairs from
EvoTrain-180K~\citep{evoembedding}.
The final user request serves as the query, and annotated
evidence indices identify relevant historical turns.
When several turns are relevant, we concatenate their text
in the annotation-provided order into one positive memory
document.
The final query and its target assistant response are
excluded from this document.
Single-evidence examples retain a one-turn positive.

This construction yields approximately 116K usable
session-level records.
Identical normalized positive documents share a candidate
identity.
Each record pairs a query with aggregated evidence rather
than expanding the session into separate query--turn examples.
Encoding follows the length limits of the training configuration.

\subsection{Sampling and Data Validation}

We control exposure at both the family and source levels,
using finite selections and source-specific caps for large
collections.
Sampling and ordering account for repeated labels, queries,
and media assets to maintain diversity within compatible
retrieval comparisons.
Repeated use of a source or asset is included in the
reported exposure counts.

Before training, we validate query and candidate fields
and required media references.
Sampler padding is masked from the loss.
Source-qualified identifiers preserve task compatibility
and known positive relations throughout preprocessing
and distributed training.

The general-retrieval mixture uses released training data.
OmniSET and other evaluation-only resources are excluded
from this inventory.
The data used to estimate calibration statistics and
select hyperparameters are documented separately from
the general-retrieval mixture.

\subsection{Reproducibility}

All sources are publicly accessible through their dataset
releases, subject to the original access and licensing
conditions.
We plan to release the training configurations, data-processing
scripts, and source manifests, including dataset identifiers,
split specifications, selection rules, and sampling parameters.
These materials will document how the training mixture is
constructed from the upstream releases and support reproduction
without requiring redistribution of the underlying media.

\section{Implementation Details}
\label{app:implementation_details}

\subsection{Backbone and Embedding Training}

We initialize Omni2Vec from the Thinker component of
Qwen2.5-Omni-3B/7B and share the encoder between queries and candidates.
Attention-masked mean pooling over the final language-layer
hidden states, including valid multimodal positions, produces
2,048-dimensional embeddings for the 3B model and
3,584-dimensional embeddings for the 7B model.
We apply $\ell_2$ normalization and compute retrieval scores
by inner product.

We train approximately 40.4 million LoRA parameters in the
language-model attention and feed-forward projections.
The LoRA rank, scaling parameter, and dropout are 16, 64,
and 0.1, respectively.
The pretrained backbone and visual/audio frontends remain frozen.

The reference configuration uses AdamW with a peak learning rate
of $10^{-5}$, 1,000 warmup updates, and linear decay.
Training uses bfloat16 on eight GPUs, with a per-device batch
size of eight and no gradient accumulation, yielding a global
batch size of 64.
The contrastive temperature is $\tau=0.02$.

\subsection{Input Processing}

We use the backbone's native multimodal processor with consistent
preprocessing during training and evaluation.
The maximum sequence length is 4,096 tokens.
Images use dynamic resizing with a maximum pixel budget of
1,003,520; videos use up to eight temporally sampled frames
sharing the same aggregate pixel budget.
Audio is resampled to 16\,kHz.
Task instructions are included in the encoder input, while
storage paths and bookkeeping identifiers are excluded.

\subsection{Training Dynamics by Task Family}
\label{app:task_family_loss}

\begin{figure*}[p]
    \centering
    \includegraphics[
        width=0.98\textwidth,
        height=0.76\textheight,
        keepaspectratio
    ]{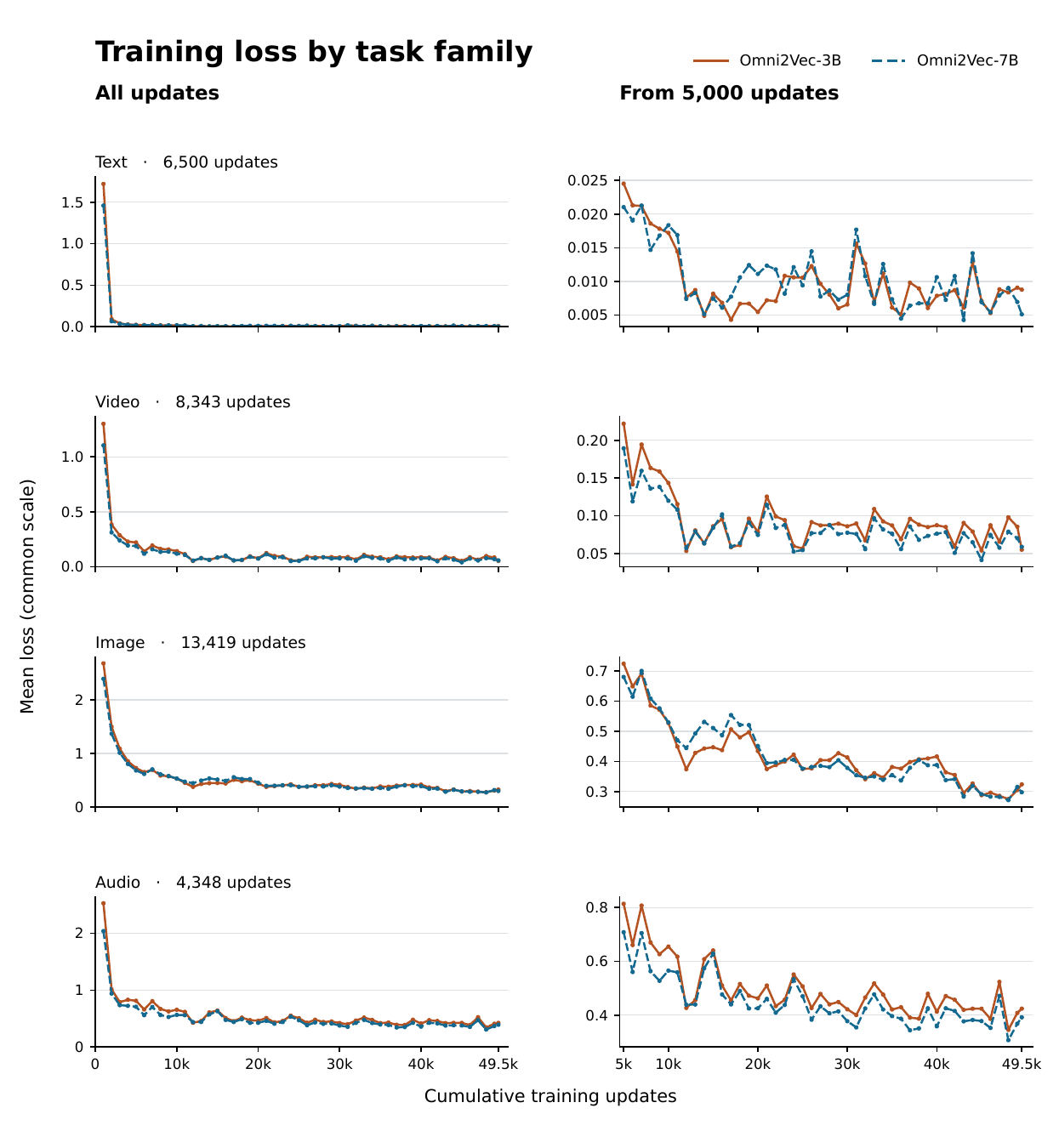}
    \caption{\textbf{Training loss by task family: text, video,
    image, and audio.}
    Mean training loss on the common scale for Omni2Vec-3B
    and Omni2Vec-7B. The left column shows the full training
    run, and the right column shows a zoomed view from 5,000
    global updates onward. The horizontal axis denotes
    cumulative global training updates, rather than updates
    within an individual task family. The count accompanying
    each family name indicates the number of training updates
    assigned to that family over the full run.
    Axis ranges vary across panels to highlight within-family
    training dynamics.}
    \label{fig:task_family_loss_1}
\end{figure*}

\begin{figure*}[p]
    \centering
    \includegraphics[
        width=0.98\textwidth,
        height=0.76\textheight,
        keepaspectratio
    ]{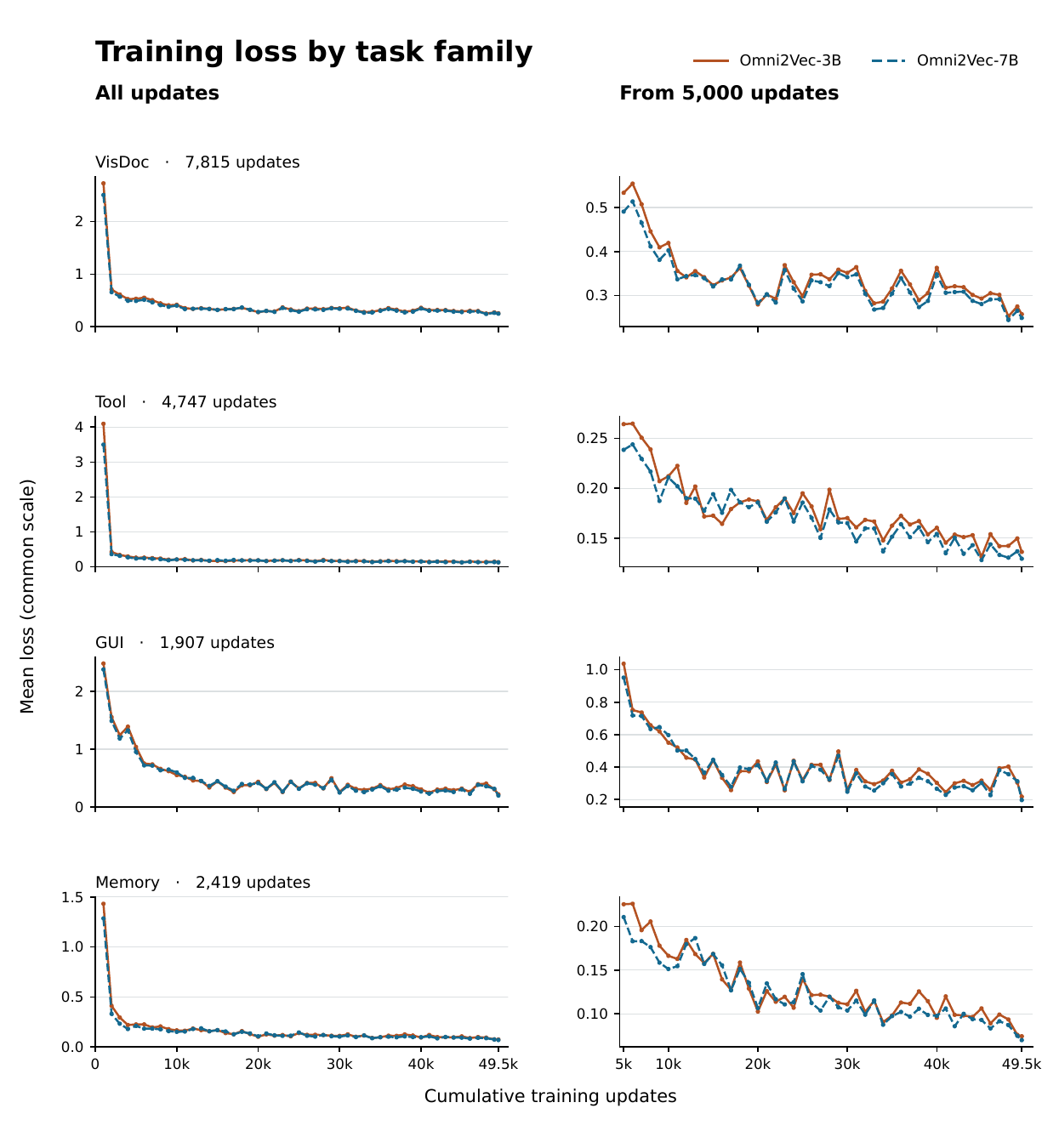}
    \caption{\textbf{Training loss by task family: visual
    documents, tools, GUI, and memory.}
    The plotting conventions follow
    Figure~\ref{fig:task_family_loss_1}: the left column shows
    the full training run, and the right column shows the
    trajectory from 5,000 global updates onward.
    Counts indicate the total training updates assigned to
    each family, and axis ranges vary across panels.}
    \label{fig:task_family_loss_2}
\end{figure*}

To complement the aggregate training loss reported in
Figure~\ref{fig:model_data_scaling}, we examine training dynamics
separately for the eight task families.
Figures~\ref{fig:task_family_loss_1}
and~\ref{fig:task_family_loss_2} show the loss trajectories of
Omni2Vec-3B and Omni2Vec-7B over the full training run, together
with zoomed views from 5,000 global updates onward.

Most task families exhibit a sharp initial reduction in loss,
followed by slower improvement or fluctuations around lower values.
The family-level trajectories also reveal differences that are
less apparent in the aggregate curve: text loss reaches a low
level early, whereas several other families exhibit more gradual
declines and persistent window-to-window fluctuations.
The relative ordering of the two models varies across task
families and training stages. These curves provide a more granular
view of optimization, but absolute loss magnitudes should not be
interpreted as directly comparable measures of difficulty or
downstream performance across task families.

\subsection{Training-Derived LDA Directions}

We estimate four fixed modality directions from 20,886
deduplicated training candidates labeled as text, image,
video, or audio.
OmniSET evaluation candidates are excluded.

Let $z_j$ be a normalized candidate embedding, $m_j$ its modality,
$\mu_m$ the modality mean, and $\bar{\mu}$ the unweighted
mean of the four modality means.
We compute
\begin{align}
\Sigma
&=\frac{1}{N}\sum_{j=1}^{N}
(z_j-\mu_{m_j})(z_j-\mu_{m_j})^\top,
\nonumber\\
\Sigma_{\mathrm{reg}}
&=(1-\lambda)\Sigma
+\lambda\frac{\operatorname{tr}(\Sigma)}{d}I,
\label{eq:app_lda_covariance}
\end{align}
where $d=3{,}584$ and $\lambda=0.1$.
We solve $v_m=\Sigma_{\mathrm{reg}}^{-1}(\mu_m-\bar{\mu})$
and scale each direction by its empirical target-versus-rest
mean score separation:
\begin{align}
\Delta_m
&=\mathbb{E}[v_m^\top z\mid \text{modality}=m]
-\mathbb{E}[v_m^\top z\mid \text{modality}\ne m],
\nonumber\\
w_m&=v_m/\Delta_m.
\label{eq:app_lda_scaling}
\end{align}
This yields unit mean score separation for each direction,
rather than unit vector norm.
Statistics and linear solves use float64; the fixed directions
are stored in float32.

\subsection{Instruction Reader and Calibration}

The instruction reader applies a nonaffine LayerNorm and
a four-class linear classifier to an instruction-only embedding
from the frozen encoder.
We train it with inverse-frequency-weighted cross-entropy
using AdamW, a learning rate of $10^{-3}$, and weight decay
of 0.01.
Training uses full batches of 70 instructions for up to
300 updates.
Checkpoints are evaluated every 25 updates and selected by
development cross-entropy on 20 instructions.
Reader experiments use seeds 42, 43, and 44.

The template set covers ten directed modality relations,
with seven training wordings and two development wordings
per relation.
Image-to-video and video-to-image templates are held out,
while all four target-modality classes are represented.

Given a query embedding $q$ and predicted target modality
$\widehat m$, we apply
\begin{equation}
\widetilde q
=\frac{q+\alpha w_{\widehat m}}
{\lVert q+\alpha w_{\widehat m}\rVert_2}.
\label{eq:app_query_calibration}
\end{equation}
We select a shared $\alpha$ by Joint@1 on 3,604
source-development requests using predicted instruction routing.
The search grid is
$\{0,0.1,0.2,0.3,0.4,0.5,0.6,0.7,0.8,0.9\}$,
with ties favoring the smaller value.
The selected strength is $\alpha=0.7$.

Training and source-development partitions are separated
by source groups and content keys.
The configuration is fixed before test evaluation.
Calibration uses instruction text without candidate-modality
filtering and leaves the candidate embeddings and index unchanged.
Ordinary retrieval uses the original query embedding;
requests with an explicit target modality enable calibration.

\section{Evaluation Protocols and Baseline Configurations}
\label{app:evaluation_protocols}

\subsection{MMEB-V3 Aggregation}

We evaluate 190 tasks: 37 Image, 18 Video, 24 VisDoc,
11 Audio, 53 Text, 35 Tool, 8 GUI, and 4 Memory tasks.
Text and VisDoc use nDCG@5 with linear relevance gains;
the remaining families use Hit@1.
The overall score is the unweighted mean across tasks,
equivalently weighting family means by task counts.

\subsection{OmniSET Candidates and Metrics}

OmniSET contains 202 semantic contents evaluated across
12 directed T/I/V/A relations, excluding same-modality
retrieval, yielding 2,424 queries.
We retain the released per-query mixed-modality candidate
pools and preserve candidate eligibility when using shared
embedding caches.
Original and reworded instructions share the same content
and candidate pools and are evaluated separately.
Mod@1 measures top-ranked target-modality compliance;
Joint@1 requires both correct semantic identity and modality.
WT@1 measures semantic accuracy after restricting each
method's ranking to the target modality, providing an
oracle-filtered diagnostic.

\subsection{Post-hoc Baselines and Parameter Selection}

All post-hoc baselines use the frozen Omni2Vec encoder.
Procrustes fits an orthogonal query-to-positive mapping,
while OLS fits an unconstrained least-squares mapping
with singular-value truncation.
QB-Norm uses training-query banks to normalize gallery
similarities: IS applies normalization throughout, whereas
DIS activates it when the top-ranked gallery item belongs
to a bank-derived activation set.
GR-CLIP subtracts training-derived modality means from
queries and candidates and renormalizes both, requiring
updated candidate embeddings.

Global configurations use a shared mapping or query bank.
TC denotes our target-conditioned extension, which selects
a target-specific mapping or bank partition trained across
source modalities without changing candidate eligibility.
TC inference uses the instruction reader; its predictions
agree with the annotated target modalities on all evaluated
original and reworded instructions.

Mappings and query banks use 14,316 training relations.
Hyperparameters are selected by Joint@1 on 3,604
source-development requests and fixed before testing:
\begin{itemize}
    \item OLS relative singular-value cutoffs:
    $\{10^{-5},10^{-4},10^{-3},10^{-2}\}$.
    \item Linear-map mixing weights:
    $\{0,0.25,0.5,0.75,1\}$;
    the reported configurations select full mapping.
    \item QB-Norm inverse temperatures:
    $\{1,5,10,20,50\}$, with DIS activation
    top-$k\in\{1,5\}$.
    The official default $(20,1)$ is reported
    separately where indicated.
\end{itemize}

Keyword-based hard filtering is a metadata-assisted
reference that restricts candidates to the requested
modality before ranking.

\section{Detailed Results on MMEB-V3}
\label{app:detailed_results}

Tables~\ref{tab:image_appendix_results},
\ref{tab:video_appendix_results},
\ref{tab:visdoc_appendix_results},
\ref{tab:audio_appendix_results},
\ref{tab:text_appendix_results}, and
\ref{tab:agent_appendix_results}
present results for image, video, visual-document, audio,
text, and agent retrieval, respectively.
Each table reports modality-level and task-category averages,
followed by scores on individual datasets, enabling a closer
comparison of model strengths across different retrieval settings.
We report NDCG@5 for text and visual-document tasks and Hit@1
for the remaining task families, with all scores expressed
as percentages.
Aggregate scores are computed as unweighted averages over
the corresponding tasks.
For each Omni2Vec model, all reported results use the same
checkpoint across task families.
  
\begin{table}[p]
\centering
\small
\setlength{\tabcolsep}{3pt}
\renewcommand{\arraystretch}{0.95}
\begin{adjustbox}{max totalsize={\linewidth}{0.84\textheight}}
\begin{tabular}{@{}l|ccccccc@{}}
\toprule
\textbf{Dataset}
 &  \textbf{Qwen3-VL}
 &  \textbf{Qwen3-VL}
 &  \textbf{VLM2Vec}
 &  \textbf{VLM2Vec}
 &  \textbf{GME}
 &  \textbf{WAVE}
 &  \textbf{Omni-Embed}
\\
 &  \textbf{-Embedding(2B)}
 &  \textbf{-Embedding(8B)}
 &  \textbf{-Qwen2VL (7B)}
 &  \textbf{-V2.0 (2B)}
 &  \textbf{(7B)}
 &  \textbf{(7B)}
 &  \textbf{-Nemotron (3B)}
\\
\midrule

\rowcolor{blue!10}
\textbf{Avg - Image (37 tasks, Hit@1)}  & 69.5  & 72.1  & 63.6  & 63.3  & 55.2  & 41.5  & 43.4 \\

\midrule

\rowcolor{orange!15}
\textbf{I-CLS (10)}  &  63.6  &  65.2  &  62.8  &  62.9  &  57.6  &  50.1  &  48.3 \\
\rowcolor{orange!15}
\textbf{I-QA (10)}  &  71.5  &  76.8  &  56.5  &  56.4  &  34.6  &  26.3  &  19.9 \\
\rowcolor{orange!15}
\textbf{I-RET (13)}  &  68.4  &  69.0  &  69.4  &  69.6  &  71.2  &  42.1  &  56.1 \\
\rowcolor{orange!15}
\textbf{I-VG (4)}  &  82.9  &  87.7  &  81.9  &  77.1  &  59.5  &  56.1  &  48.9 \\

\midrule

ImageNet-1K  &  71.2  &  75.3  &  80.2  &  80.8  &  64.7  &  43.8  &  61.6 \\
N24News  &  65.2  &  64.4  &  79.5  &  73.0  &  50.3  &  43.7  &  36.7 \\
HatefulMemes  &  59.7  &  68.4  &  70.3  &  55.8  &  53.9  &  51.1  &  48.8 \\
VOC2007  &  84.1  &  84.8  &  80.6  &  84.9  &  80.1  &  79.9  &  53.2 \\
SUN397  &  67.9  &  64.7  &  77.3  &  70.9  &  69.4  &  64.1  &  55.1 \\
Place365  &  37.8  &  37.6  &  37.2  &  36.1  &  39.1  &  34.0  &  31.9 \\
ImageNet-A  &  59.9  &  61.6  &  57.6  &  47.6  &  40.6  &  25.2  &  42.0 \\
ImageNet-R  &  91.1  &  92.0  &  74.2  &  89.3  &  83.9  &  69.1  &  82.8 \\
ObjectNet  &  78.7  &  78.2  &  40.5  &  65.1  &  69.0  &  69.1  &  46.6 \\
Country211  &  20.7  &  24.5  &  30.2  &  25.8  &  24.6  &  21.0  &  24.4 \\
OK-VQA  &  65.9  &  74.7  &  56.8  &  51.7  &  33.1  &  32.7  &  17.7 \\
A-OKVQA  &  58.8  &  66.6  &  47.5  &  44.0  &  20.8  &  24.8  &  12.5 \\
DocVQA  &  93.9  &  95.2  &  88.8  &  90.1  &  41.1  &  19.7  &  17.1 \\
InfographicsVQA  &  69.5  &  81.5  &  59.0  &  59.1  &  20.5  &  16.9  &  8.5 \\
ChartQA  &  61.4  &  70.4  &  56.6  &  48.1  &  17.7  &  13.3  &  13.6 \\
Visual7W  &  62.8  &  65.9  &  52.7  &  52.8  &  22.2  &  19.2  &  7.3 \\
ScienceQA  &  71.4  &  75.6  &  38.2  &  38.1  &  28.2  &  21.6  &  24.8 \\
VizWiz  &  57.2  &  59.5  &  39.6  &  43.3  &  38.9  &  33.1  &  34.2 \\
GQA  &  85.9  &  88.6  &  54.4  &  65.4  &  76.8  &  50.6  &  28.0 \\
TextVQA  &  88.1  &  90.2  &  71.6  &  71.6  &  46.4  &  30.6  &  35.3 \\
VisDial  &  74.8  &  66.8  &  81.6  &  82.7  &  60.9  &  21.8  &  51.3 \\
CIRR  &  55.5  &  56.7  &  51.4  &  57.3  &  54.9  &  31.9  &  13.2 \\
VisualNews\_t2i  &  68.4  &  75.7  &  80.3  &  74.7  &  79.5  &  45.7  &  60.2 \\
VisualNews\_i2t  &  74.0  &  81.9  &  81.2  &  78.3  &  83.6  &  40.2  &  58.5 \\
MSCOCO\_t2i  &  75.4  &  74.0  &  77.5  &  75.9  &  71.5  &  64.0  &  59.6 \\
MSCOCO\_i2t  &  71.2  &  73.7  &  73.6  &  71.1  &  57.4  &  55.8  &  55.8 \\
NIGHTS  &  67.5  &  68.2  &  67.5  &  68.4  &  67.6  &  58.8  &  64.9 \\
WebQA  &  88.7  &  89.3  &  88.3  &  90.6  &  91.3  &  49.7  &  90.2 \\
FashionIQ  &  35.3  &  31.8  &  16.8  &  19.6  &  37.6  &  7.2  &  8.4 \\
Wiki-SS-NQ  &  78.9  &  80.3  &  62.1  &  67.6  &  78.4  &  50.5  &  87.2 \\
OVEN  &  70.2  &  70.7  &  66.6  &  64.8  &  75.6  &  57.3  &  72.3 \\
EDIS  &  87.3  &  88.9  &  85.9  &  84.2  &  96.1  &  54.9  &  81.1 \\
MCMR  &  42.0  &  38.0  &  0.9  &  4.1  &  27.3  &  8.9  &  26.1 \\
MSCOCO  &  66.0  &  75.3  &  75.4  &  66.2  &  31.4  &  30.3  &  31.7 \\
RefCOCO  &  89.0  &  93.8  &  87.1  &  87.0  &  61.2  &  57.4  &  55.8 \\
RefCOCO-Matching  &  93.1  &  93.7  &  84.4  &  86.3  &  78.7  &  83.4  &  65.8 \\
Visual7W-Pointing  &  83.5  &  87.8  &  80.7  &  69.0  &  66.5  &  53.4  &  42.3 \\

\bottomrule
\end{tabular}
\end{adjustbox}
\caption{Detailed Scores on Image Tasks (part 1 of 2).}
\label{tab:image_appendix_results}
\end{table}

\begin{table}[p]
\ContinuedFloat
\centering
\small
\setlength{\tabcolsep}{3pt}
\renewcommand{\arraystretch}{0.95}
\begin{adjustbox}{max totalsize={\linewidth}{0.84\textheight}}
\begin{tabular}{@{}l|ccccccc@{}}
\toprule
\textbf{Dataset}
 &  \textbf{LCO-Embedding}
 &  \textbf{E5-Omni}
 &  \textbf{E5-Omni}   &  \textbf{AuroLA-Omni}  &  \textbf{AuroLA-Omni}  &  \textbf{Omni2Vec}  &  \textbf{Omni2Vec} \\
 &  \textbf{-Omni (7B)}
 &  \textbf{(3B)}
 &  \textbf{(7B)}   &  \textbf{(3B)}  &  \textbf{(7B)}  &  \textbf{(3B)}  &  \textbf{(7B)} \\
\midrule

\rowcolor{blue!10}
\textbf{Avg - Image (37 tasks, Hit@1)}  & 49.6  & 63.5  &  70.5    &  63.8  &  66.3  &  66.6  &  67.4 \\

\midrule

\rowcolor{orange!15}
\textbf{I-CLS (10)}  &  57.3  &  60.7  &  68.2   &  63.9  &  66.3  &  67.5  &  70.3 \\
\rowcolor{orange!15}
\textbf{I-QA (10)}  &  39.5  &  62.2  &  70.3   &  58.3  &  62.3  &  61.8  &  59.6 \\
\rowcolor{orange!15}
\textbf{I-RET (13)}  &  48.8  &  65.0  &  69.7   &  63.4  &  64.9  &  66.2  &  68.0 \\
\rowcolor{orange!15}
\textbf{I-VG (4)}  &  58.1  &  68.6  &  79.6   &  78.5  &  80.8  &  77.5  &  77.2 \\

\midrule

ImageNet-1K  &  69.9  &  72.0  &  79.9   &  72.7  &  75.1  &  79.5  &  80.4 \\
N24News  &  37.4  &  73.2  &  77.9   &  73.9  &  69.7  &  74.6  &  76.6 \\
HatefulMemes  &  46.8  &  56.6  &  69.9   &  68.7  &  70.6  &  68.5  &  72.5 \\
VOC2007  &  74.5  &  75.2  &  84.5   &  88.5  &  87.1  &  89.4  &  89.6 \\
SUN397  &  70.2  &  71.0  &  76.0   &  75.0  &  76.6  &  79.1  &  79.5 \\
Place365  &  39.0  &  41.0  &  44.5   &  40.5  &  42.5  &  44.1  &  46.7 \\
ImageNet-A  &  50.7  &  42.3  &  60.5   &  55.6  &  60.9  &  55.5  &  62.5 \\
ImageNet-R  &  91.0  &  85.2  &  86.6   &  85.5  &  84.3  &  85.6  &  89.6 \\
ObjectNet  &  66.2  &  64.7  &  69.8   &  49.7  &  62.3  &  68.5  &  73.2 \\
Country211  &  27.2  &  25.9  &  32.3   &  29.1  &  33.8  &  30.4  &  32.8 \\
OK-VQA  &  46.7  &  62.7  &  70.6   &  60.7  &  65.0  &  65.3  &  66.6 \\
A-OKVQA  &  39.5  &  52.3  &  59.7   &  48.5  &  52.5  &  53.6  &  57.1 \\
DocVQA  &  80.7  &  86.6  &  93.6   &  89.2  &  89.3  &  91.6  &  70.9 \\
InfographicsVQA  &  7.4  &  55.3  &  72.7   &  67.5  &  73.1  &  65.2  &  54.6 \\
ChartQA  & 12.5  & 48.2  & 65.1   &  53.2  &  60.7  &  58.8  &  62.3 \\
Visual7W  &  9.3  &  55.7  &  63.6   &  45.6  &  47.3  &  50.8  &  54.6 \\
ScienceQA  &  22.6  &  47.9  &  56.4   &  41.7  &  47.4  &  42.1  &  47.0 \\
VizWiz  &  31.1  &  51.8  &  56.1   &  47.7  &  49.6  &  49.9  &  47.0 \\
GQA  &  69.8  &  78.5  &  78.9   &  49.5  &  56.9  &  57.6  &  61.5 \\
TextVQA  &  74.9  &  82.8  &  86.3   &  79.2  &  81.7  &  83.1  &  74.6 \\
VisDial  &  51.0  &  77.8  &  80.2   &  72.4  &  75.1  &  79.5  &  82.4 \\
CIRR  &  8.1  &  36.8  &  49.7   &  52.8  &  51.5  &  50.9  &  50.4 \\
VisualNews\_t2i  &  63.7  &  69.1  &  74.1   &  72.9  &  73.4  &  75.7  &  79.0 \\
VisualNews\_i2t  &  59.2  &  76.9  &  82.1   &  73.0  &  76.0  &  77.7  &  79.1 \\
MSCOCO\_t2i  &  64.8  &  74.8  &  76.3   &  71.3  &  72.8  &  74.7  &  78.3 \\
MSCOCO\_i2t  &  55.6  &  71.1  &  74.9   &  61.0  &  60.1  &  73.0  &  73.7 \\
NIGHTS  &  65.2  &  66.0  &  64.6   &  66.6  &  66.4  &  66.7  &  68.2 \\
WebQA  &  52.7  &  90.1  &  88.6   &  89.2  &  90.1  &  90.5  &  91.4 \\
FashionIQ  &  4.0  &  16.6  &  21.4   &  17.6  &  16.0  &  17.6  &  22.3 \\
Wiki-SS-NQ  &  60.8  &  74.6  &  83.2   &  63.1  &  66.2  &  65.3  &  69.2 \\
OVEN  &  64.4  &  75.2  &  78.9   &  78.4  &  78.5  &  75.9  &  71.3 \\
EDIS  &  73.8  &  84.7  &  90.4   &  88.0  &  92.0  &  91.9  &  90.5 \\
MCMR  &  11.0  &  31.9  &  41.1   &  17.9  &  26.2  &  21.7  &  28.2 \\
MSCOCO  &  33.3  &  46.5  &  62.0   &  62.6  &  65.8  &  58.1  &  56.3 \\
RefCOCO  &  55.1  &  76.4  &  84.7   &  86.8  &  90.0  &  85.4  &  83.5 \\
RefCOCO-Matching  &  97.2  &  80.3  &  92.0   &  88.3  &  91.1  &  89.2  &  85.5 \\
Visual7W-Pointing  &  46.6  &  71.1  &  79.5   &  76.5  &  76.1  &  77.1  &  83.6 \\

\bottomrule
\end{tabular}
\end{adjustbox}
\caption{Detailed Scores on Image Tasks (part 2 of 2).}
\end{table}

\begin{table}[p]
\centering
\small
\setlength{\tabcolsep}{3pt}
\renewcommand{\arraystretch}{0.95}
\begin{adjustbox}{max totalsize={\linewidth}{0.84\textheight}}
\begin{tabular}{@{}l|ccccccc@{}}
\toprule
\textbf{Dataset} 
 &  \textbf{Qwen3-VL} 
 &  \textbf{Qwen3-VL} 
 &  \textbf{VLM2Vec} 
 &  \textbf{VLM2Vec} 
 &  \textbf{GME} 
 &  \textbf{WAVE} 
 &  \textbf{Omni-Embed} 
\\
 &  \textbf{-Embedding(2B)} 
 &  \textbf{-Embedding(8B)} 
 &  \textbf{-Qwen2VL (7B)} 
 &  \textbf{-V2.0 (2B)} 
 &  \textbf{(7B)} 
 &  \textbf{(7B)} 
 &  \textbf{-Nemotron (3B)} 
\\
\midrule
\rowcolor{blue!10}
\textbf{Avg - Video (18 tasks, Hit@1)}  & 55.9  & 58.6  & 33.8  & 34.7  & 38.4  & 43.1  & 41.4 \\

\midrule

\rowcolor{orange!15}
\textbf{V-CLS (5)}  &  62.1  &  65.0  &  39.0  &  39.2  &  37.3  &  50.7  &  48.3 \\
\rowcolor{orange!15}
\textbf{V-QA (5)}  &  61.7  &  67.6  &  30.1  &  34.7  &  50.3  &  45.9  &  47.8 \\
\rowcolor{orange!15}
\textbf{V-RET (5)}  &  46.9  &  48.9  &  29.1  &  28.4  &  28.3  &  34.7  &  38.7 \\
\rowcolor{orange!15}
\textbf{V-MR (3)}  &  51.2  &  49.2  &  39.2  &  37.5  &  37.5  &  39.5  &  23.5 \\

\midrule

K700  &  55.2  &  51.7  &  35.4  &  38.2  &  39.6  &  54.2  &  43.4 \\
SmthSmthV2  &  66.0  &  73.3  &  32.0  &  43.0  &  30.5  &  49.8  &  46.2 \\
HMDB51  &  68.8  &  75.5  &  41.9  &  40.2  &  48.0  &  54.2  &  52.1 \\
UCF101  &  83.7  &  85.5  &  62.1  &  60.0  &  54.4  &  74.1  &  66.6 \\
Breakfast  &  36.7  &  38.8  &  23.6  &  14.8  &  13.9  &  21.2  &  33.3 \\
MVBench  &  56.2  &  64.8  &  28.6  &  33.6  &  46.3  &  41.4  &  43.0 \\
Video-MME  &  51.3  &  55.6  &  28.0  &  30.8  &  39.2  &  32.3  &  38.0 \\
NExTQA  &  65.4  &  72.4  &  20.3  &  20.9  &  53.5  &  36.8  &  45.2 \\
EgoSchema  &  62.6  &  64.8  &  22.2  &  35.0  &  46.4  &  47.8  &  54.8 \\
ActivityNetQA  &  72.9  &  80.3  &  51.4  &  53.0  &  66.0  &  71.3  &  58.2 \\
DiDeMo  &  47.9  &  44.9  &  29.6  &  30.0  &  26.3  &  29.8  &  41.7 \\
MSR-VTT  &  48.3  &  50.1  &  34.7  &  27.8  &  31.8  &  37.3  &  40.1 \\
MSVD  &  70.4  &  72.8  &  46.7  &  47.3  &  49.6  &  60.9  &  60.3 \\
VATEX  &  42.5  &  45.4  &  25.4  &  26.2  &  24.7  &  34.2  &  32.8 \\
YouCook2  &  25.1  &  31.1  &  9.0  &  10.6  &  8.9  &  11.4  &  18.5 \\
QVHighlight  &  74.0  &  71.3  &  57.9  &  49.7  &  59.4  &  54.5  &  20.9 \\
Charades-STA  &  31.5  &  26.4  &  18.6  &  20.1  &  13.9  &  27.8  &  12.8 \\
MomentSeeker  &  48.2  &  49.9  &  41.0  &  42.9  &  39.3  &  36.4  &  36.8 \\
\bottomrule
\end{tabular}
\end{adjustbox}
\caption{Detailed Scores on Video Tasks (part 1 of 2).}
\label{tab:video_appendix_results}
\end{table}

\begin{table}[p]
\ContinuedFloat
\centering
\small
\setlength{\tabcolsep}{3pt}
\renewcommand{\arraystretch}{0.95}
\begin{adjustbox}{max totalsize={\linewidth}{0.84\textheight}}
\begin{tabular}{@{}l|ccccccc@{}}
\toprule
\textbf{Dataset} 
 &  \textbf{LCO-Embedding} 
 &  \textbf{E5-Omni} 
 &  \textbf{E5-Omni}   &  \textbf{AuroLA-Omni}  &  \textbf{AuroLA-Omni}  &  \textbf{Omni2Vec}  &  \textbf{Omni2Vec} \\
 &  \textbf{-Omni (7B)} 
 &  \textbf{(3B)} 
 &  \textbf{(7B)}    &  \textbf{(3B)}  &  \textbf{(7B)}  &  \textbf{(3B)}  &  \textbf{(7B)} \\
\midrule
\rowcolor{blue!10}
\textbf{Avg - Video (18 tasks, Hit@1)}  & 48.4  &  48.9  & 50.8   &  48.9  &  52.0  &  46.8  &  49.6 \\

\midrule

\rowcolor{orange!15}
\textbf{V-CLS (5)}  &  58.1  &  46.9  &  53.9   &  51.2  &  54.5  &  55.6  &  60.0 \\
\rowcolor{orange!15}
\textbf{V-QA (5)}  &  62.4  &  60.4  &  65.9   &  56.9  &  61.2  &  52.0  &  58.2 \\
\rowcolor{orange!15}
\textbf{V-RET (5)}  &  42.2  &  42.7  &  40.5   &  42.0  &  44.4  &  42.2  &  43.4 \\
\rowcolor{orange!15}
\textbf{V-MR (3)}  &  19.3  &  43.4  &  37.9   &  43.1  &  45.1  &  31.1  &  28.2 \\

\midrule

K700  &  53.6  &  48.5  &  57.4   &  49.7  &  53.6  &  51.7  &  55.8 \\
SmthSmthV2  &  60.6  &  45.7  &  51.7   &  52.6  &  57.6  &  75.2  &  80.5 \\
HMDB51  &  52.4  &  42.6  &  56.4   &  58.9  &  62.7  &  56.9  &  59.7 \\
UCF101  &  75.7  &  60.5  &  71.0   &  72.9  &  72.9  &  72.6  &  75.1 \\
Breakfast  &  48.3  &  37.2  &  32.8   &  21.9  &  25.9  &  21.7  &  28.9 \\
MVBench  &  62.7  &  56.9  &  64.0   &  53.9  &  57.9  &  51.4  &  54.4 \\
Video-MME  &  51.9  &  47.4  &  52.7   &  48.1  &  48.4  &  42.1  &  44.0 \\
NExTQA  &  69.4  &  67.5  &  74.9   &  65.0  &  69.7  &  56.8  &  62.9 \\
EgoSchema  &  49.8  &  59.0  &  57.2   &  37.8  &  49.4  &  44.0  &  58.8 \\
ActivityNetQA  &  78.0  &  71.5  &  80.6   &  79.7  &  80.5  &  65.7  &  70.9 \\
DiDeMo  &  43.3  &  47.7  &  42.4   &  44.3  &  43.9  &  47.5  &  50.2 \\
MSR-VTT  &  44.7  &  45.6  &  44.8   &  46.5  &  47.7  &  47.6  &  47.9 \\
MSVD  &  64.8  &  63.1  &  64.3   &  63.7  &  68.8  &  63.3  &  66.0 \\
VATEX  &  36.5  &  36.5  &  32.3   &  39.0  &  42.5  &  36.4  &  35.6 \\
YouCook2  &  21.9  &  20.5  &  18.7   &  16.3  &  19.1  &  16.1  &  17.6 \\
QVHighlight  &  15.1  &  49.3  &  52.9   &  65.3  &  65.4  &  42.0  &  34.2 \\
Charades-STA  &  11.0  &  19.8  &  19.4   &  24.8  &  27.1  &  15.1  &  14.0 \\
MomentSeeker  &  31.7  &  61.0  &  41.3   &  39.2  &  42.9  &  36.3  &  36.4 \\
\bottomrule
\end{tabular}
\end{adjustbox}
\caption{Detailed Scores on Video Tasks (part 2 of 2).}
\end{table}

\begin{table}[p]
\centering
\small
\setlength{\tabcolsep}{3pt}
\renewcommand{\arraystretch}{0.95}
\begin{adjustbox}{max totalsize={\linewidth}{0.84\textheight}}
\begin{tabular}{@{}l|ccccccc@{}}
\toprule
\textbf{Dataset} 
 &  \textbf{Qwen3-VL} 
 &  \textbf{Qwen3-VL} 
 &  \textbf{VLM2Vec} 
 &  \textbf{VLM2Vec} 
 &  \textbf{GME} 
 &  \textbf{WAVE} 
 &  \textbf{Omni-Embed} 
\\
 &  \textbf{-Embedding(2B)} 
 &  \textbf{-Embedding(8B)} 
 &  \textbf{-Qwen2VL (7B)} 
 &  \textbf{-V2.0 (2B)} 
 &  \textbf{(7B)} 
 &  \textbf{(7B)} 
 &  \textbf{-Nemotron (3B)} 
\\
\midrule
\rowcolor{blue!10}
\textbf{Avg - VisDoc (24 tasks, NDCG@5)}  & 70.6  & 70.9  & 32.6  & 68.6  & 75.2  & 42.8  & 71.1 \\

\midrule

\rowcolor{orange!15}
\textbf{ViDoRe-V1 (10)}  &  81.2  &  82.1  &  20.0  &  74.4  &  89.6  &  52.3  &  84.8 \\
\rowcolor{orange!15}
\textbf{ViDoRe-V2 (4)}  &  58.5  &  54.6  &  9.2  &  44.6  &  55.5  &  30.7  &  51.6 \\
\rowcolor{orange!15}
\textbf{VisRAG (6)}  &  80.2  &  82.4  &  58.9  &  79.3  &  85.0  &  48.0  &  85.4 \\
\rowcolor{orange!15}
\textbf{VisDoc-OOD (4)}  &  41.9  &  41.8  &  48.1  &  62.0  &  44.4  &  23.3  &  35.2 \\

\midrule

ViDoRe\_arxivqa  &  77.5  &  80.0  &  28.2  &  78.9  &  87.5  &  42.0  &  83.3 \\
ViDoRe\_docvqa  &  43.7  &  45.8  &  19.0  &  37.1  &  56.6  &  27.9  &  56.3 \\
ViDoRe\_infovqa  &  85.2  &  85.5  &  44.8  &  82.7  &  92.2  &  64.2  &  88.4 \\
ViDoRe\_tabfquad  &  94.9  &  94.8  &  17.0  &  87.8  &  92.7  &  68.0  &  92.3 \\
ViDoRe\_tatdqa  &  59.5  &  59.4  &  5.7  &  44.3  &  76.6  &  19.9  &  68.9 \\
ViDoRe\_shiftproject  &  79.4  &  81.0  &  1.6  &  61.0  &  95.6  &  43.1  &  79.7 \\
ViDoRe\_syntheticDocQA\_artificial\_intelligence  &  95.8  &  96.4  &  18.2  &  89.1  &  99.6  &  55.6  &  95.9 \\
ViDoRe\_syntheticDocQA\_energy  &  88.2  &  89.2  &  23.9  &  86.3  &  95.7  &  67.2  &  92.7 \\
ViDoRe\_syntheticDocQA\_government\_reports  &  93.8  &  93.5  &  13.9  &  85.6  &  99.5  &  62.9  &  93.8 \\
ViDoRe\_syntheticDocQA\_healthcare\_industry  &  94.1  &  95.8  &  27.6  &  91.1  &  99.5  &  71.8  &  96.3 \\
ViDoRe\_esg\_reports\_human\_labeled\_v2  &  57.1  &  56.6  &  7.0  &  45.8  &  62.8  &  37.2  &  60.2 \\
ViDoRe\_biomedical\_lectures\_v2\_multilingual  &  63.5  &  61.2  &  5.2  &  44.6  &  49.8  &  27.2  &  51.2 \\
ViDoRe\_economics\_reports\_v2\_multilingual  &  57.7  &  50.4  &  13.8  &  42.3  &  53.9  &  32.0  &  44.2 \\
ViDoRe\_esg\_reports\_v2\_multilingual  &  55.6  &  50.2  &  11.1  &  45.7  &  55.4  &  26.3  &  50.7 \\

VisRAG\_ArxivQA  &  79.6  &  78.7  &  52.9  &  76.7  &  87.7  &  31.6  &  83.2 \\
VisRAG\_ChartQA  &  79.2  &  86.4  &  69.0  &  84.2  &  81.3  &  56.7  &  89.2 \\
VisRAG\_MP-DocVQA  &  77.5  &  80.2  &  52.7  &  71.8  &  89.1  &  41.9  &  86.1 \\
VisRAG\_SlideVQA  &  91.8  &  92.3  &  72.8  &  91.4  &  94.7  &  68.0  &  95.2 \\
VisRAG\_InfoVQA  &  90.3  &  90.3  &  71.3  &  85.9  &  93.5  &  71.4  &  92.8 \\
VisRAG\_PlotQA  &  62.7  &  66.2  &  34.5  &  65.9  &  63.4  &  18.4  &  65.9 \\
ViDoSeek-page  &  22.1  &  21.9  &  77.4  &  80.3  &  23.2  &  13.6  &  1.8 \\
ViDoSeek-doc  &  84.5  &  84.6  &  54.2  &  80.3  &  83.9  &  48.0  &  83.1 \\
MMLongBench-page  &  16.5  &  15.9  &  36.8  &  44.7  &  16.2  &  8.3  &  5.8 \\
MMLongBench-doc  &  44.5  &  45.0  &  24.0  &  42.9  &  54.3  &  23.4  &  50.1 \\

\bottomrule
\end{tabular}
\end{adjustbox}
\caption{Detailed Scores on VisDoc Tasks (part 1 of 2).}
\label{tab:visdoc_appendix_results}
\end{table}

\begin{table}[p]
\ContinuedFloat
\centering
\small
\setlength{\tabcolsep}{3pt}
\renewcommand{\arraystretch}{0.95}
\begin{adjustbox}{max totalsize={\linewidth}{0.84\textheight}}
\begin{tabular}{@{}l|ccccccc@{}}
\toprule
\textbf{Dataset}
 & \textbf{LCO-Embedding}
 & \textbf{E5-Omni} & \textbf{E5-Omni}
 & \textbf{AuroLA-Omni} & \textbf{AuroLA-Omni}
 & \textbf{Omni2Vec} & \textbf{Omni2Vec} \\
 & \textbf{-Omni (7B)}
 & \textbf{(3B)} & \textbf{(7B)}
 & \textbf{(3B)} & \textbf{(7B)}
 & \textbf{(3B)} & \textbf{(7B)} \\
\midrule
\rowcolor{blue!10}
\textbf{Avg - VisDoc (24 tasks, NDCG@5)}
 & 68.7 & 73.5 & 75.4 & 69.2 & 69.7 & 75.0 & 77.8 \\

\midrule
\rowcolor{orange!15}
\textbf{ViDoRe-V1 (10)} & 80.1 & 84.5 & 87.3 & 79.7 & 80.1 & 82.9 & 85.3 \\
\rowcolor{orange!15}
\textbf{ViDoRe-V2 (4)} & 54.1 & 57.3 & 58.3 & 54.9 & 53.1 & 49.7 & 55.4 \\
\rowcolor{orange!15}
\textbf{VisRAG (6)} & 79.6 & 86.0 & 87.6 & 79.3 & 81.6 & 84.5 & 85.9 \\
\rowcolor{orange!15}
\textbf{VisDoc-OOD (4)} & 38.6 & 43.1 & 44.2 & 41.9 & 42.5 & 66.5 & 69.4 \\

\midrule
ViDoRe\_arxivqa & 78.1 & 83.2 & 87.9 & 78.9 & 79.3 & 84.3 & 87.7 \\
ViDoRe\_docvqa & 51.3 & 53.0 & 58.1 & 49.2 & 49.6 & 58.4 & 57.5 \\
ViDoRe\_infovqa & 85.8 & 90.2 & 92.2 & 84.6 & 85.2 & 89.5 & 90.4 \\
ViDoRe\_tabfquad & 92.1 & 93.4 & 93.0 & 93.0 & 90.5 & 86.0 & 88.0 \\
ViDoRe\_tatdqa & 58.5 & 61.9 & 70.5 & 54.5 & 58.5 & 66.8 & 67.6 \\
ViDoRe\_shiftproject & 71.4 & 83.2 & 84.7 & 72.9 & 74.1 & 71.2 & 79.7 \\
ViDoRe\_syntheticDocQA\_artificial\_intelligence & 91.9 & 98.2 & 98.9 & 92.4 & 91.9 & 92.8 & 97.6 \\
ViDoRe\_syntheticDocQA\_energy & 89.4 & 92.5 & 94.1 & 88.8 & 88.0 & 93.2 & 94.5 \\
ViDoRe\_syntheticDocQA\_government\_reports & 89.7 & 95.0 & 95.8 & 89.9 & 90.2 & 92.6 & 94.6 \\
ViDoRe\_syntheticDocQA\_healthcare\_industry & 92.6 & 95.0 & 98.2 & 93.0 & 93.8 & 94.6 & 95.5 \\
ViDoRe\_esg\_reports\_human\_labeled\_v2 & 59.3 & 63.8 & 61.3 & 55.1 & 56.7 & 53.0 & 61.7 \\
ViDoRe\_biomedical\_lectures\_v2\_multilingual & 57.3 & 57.0 & 60.1 & 54.7 & 54.6 & 49.6 & 58.5 \\
ViDoRe\_economics\_reports\_v2\_multilingual & 55.2 & 56.5 & 53.5 & 56.5 & 53.7 & 52.2 & 53.1 \\
ViDoRe\_esg\_reports\_v2\_multilingual & 44.8 & 52.0 & 58.4 & 53.3 & 47.6 & 43.9 & 48.3 \\

VisRAG\_ArxivQA & 77.0 & 84.8 & 88.1 & 76.3 & 77.9 & 83.2 & 84.6 \\
VisRAG\_ChartQA & 85.2 & 87.6 & 87.8 & 81.0 & 88.0 & 84.5 & 87.8 \\
VisRAG\_MP-DocVQA & 78.4 & 86.8 & 88.9 & 77.1 & 79.6 & 85.3 & 85.8 \\
VisRAG\_SlideVQA & 90.7 & 95.8 & 96.0 & 90.6 & 92.5 & 93.6 & 94.2 \\
VisRAG\_InfoVQA & 87.4 & 93.8 & 94.7 & 88.7 & 88.5 & 91.4 & 91.9 \\
VisRAG\_PlotQA & 58.7 & 67.0 & 70.1 & 61.8 & 63.1 & 69.0 & 71.2 \\
ViDoSeek-page & 16.1 & 22.0 & 23.4 & 21.8 & 21.5 & 79.9 & 84.0 \\
ViDoSeek-doc & 80.8 & 83.1 & 83.9 & 82.6 & 83.3 & 82.9 & 84.2 \\
MMLongBench-page & 9.2 & 15.5 & 15.6 & 15.0 & 14.9 & 50.3 & 55.0 \\
MMLongBench-doc & 48.2 & 51.6 & 53.9 & 48.1 & 50.3 & 52.6 & 54.3 \\

\bottomrule
\end{tabular}
\end{adjustbox}
\caption{Detailed Scores on VisDoc Tasks (part 2 of 2).}
\end{table}

\begin{table}[p]
\centering
\small
\setlength{\tabcolsep}{3pt}
\renewcommand{\arraystretch}{0.95}
\begin{adjustbox}{max totalsize={\linewidth}{0.84\textheight}}
\begin{tabular}{@{}l|ccccc@{}}
\toprule
\textbf{Dataset}  
 &  \textbf{WAVE} 
 &  \textbf{Omni-Embed} 
 &  \textbf{LCO-Embedding} 
 &  \textbf{E5-Omni} 
 &  \textbf{E5-Omni}  \\
 &  \textbf{(7B)} 
 &  \textbf{-Nemotron (3B)} 
 &  \textbf{-Omni (7B)} 
 &  \textbf{(3B)} 
 &  \textbf{(7B)}  \\
\midrule

\rowcolor{blue!10}
\textbf{Avg - Audio (11 tasks, Hit@1)}  & 31.8  & 36.5  & 43.2  & 30.8  & 43.0    \\

\midrule

\rowcolor{orange!15}
\textbf{A-CLS (5)}  &  52.3   &  53.7  &  64.3  &  41.4  &  63.0  \\
\rowcolor{orange!15}
\textbf{A-RET (4)}  &  12.9   &  18.8  &  19.9  &  22.0  &  23.5  \\
\rowcolor{orange!15}
\textbf{A-TG (2)}  &  21.5   &  29.1  &  36.8  &  21.6  &  32.2  \\

\midrule

NSynth  &  28.2  &  23.0  &  53.0  &  32.9  &  44.3  \\
UrbanSound8K  &  50.2  &  54.4  &  56.0  &  48.9  &  57.4  \\
ESC-50  &  83.3  &  76.5  &  66.1  &  40.0  &  68.8  \\
SpeechCommands  &  43.6  &  87.0  &  84.8  &  50.4  &  86.9  \\
CREMA-D  &  56.0  &  27.5  &  61.8  &  34.9  &  57.6  \\

Clotho  &  14.8  &  12.3  &  14.0  &  17.5  &  19.3  \\
SoundDescs  &  16.9  &  17.2  &  18.6  &  23.1  &  28.3  \\
AVE  &  6.9  &  13.4  &  10.0  &  9.7  &  8.5  \\
SpeechCOCO  &  7.4  &  32.2  &  37.0  &  37.7  &  37.9  \\

TUTSound  &  38.4  &  53.7  &  66.9  &  39.5  &  59.3  \\
TUTSound\_hard  &  4.6  &  4.4  &  6.7  &  3.8  &  5.2  \\

\bottomrule
\end{tabular}
\end{adjustbox}
\caption{Detailed Scores on Audio Tasks (part 1 of 2).}
\label{tab:audio_appendix_results}
\end{table}

\begin{table}[p]
\ContinuedFloat
\centering
\small
\setlength{\tabcolsep}{3pt}
\renewcommand{\arraystretch}{0.95}
\begin{adjustbox}{max totalsize={\linewidth}{0.84\textheight}}
\begin{tabular}{@{}l|cccc@{}}
\toprule
\textbf{Dataset}  
 &  \textbf{AuroLA-Omni}  &  \textbf{AuroLA-Omni}  &  \textbf{Omni2Vec}  &  \textbf{Omni2Vec} \\
 &  \textbf{(3B)}  &  \textbf{(7B)}  &  \textbf{(3B)}  &  \textbf{(7B)} \\
\midrule

\rowcolor{blue!10}
\textbf{Avg - Audio (11 tasks, Hit@1)}  &  46.8  &  50.5  &  49.8  &  53.5 \\

\midrule

\rowcolor{orange!15}
\textbf{A-CLS (5)}  &  67.5  &  71.1  &  76.6  &  82.5 \\
\rowcolor{orange!15}
\textbf{A-RET (4)}  &  28.9  &  34.6  &  28.8  &  33.3 \\
\rowcolor{orange!15}
\textbf{A-TG (2)}  &  31.1  &  30.9  &  25.0  &  21.7 \\

\midrule

NSynth  &  43.0  &  46.0  &  75.0  &  74.8 \\
UrbanSound8K  &  74.8  &  76.0  &  89.5  &  90.1 \\
ESC-50  &  89.0  &  90.0  &  90.1  &  89.8 \\
SpeechCommands  &  87.5  &  87.0  &  89.9  &  90.0 \\
CREMA-D  &  43.3  &  56.3  &  38.5  &  67.6 \\

Clotho  &  22.7  &  25.3  &  23.0  &  23.6 \\
SoundDescs  &  38.5  &  49.2  &  29.3  &  36.3 \\
AVE  &  19.7  &  20.4  &  14.2  &  21.4 \\
SpeechCOCO  &  34.6  &  43.4  &  48.6  &  51.9 \\

TUTSound  &  57.1  &  56.0  &  46.0  &  39.6 \\
TUTSound\_hard  &  5.2  &  5.8  &  4.1  &  3.8 \\

\bottomrule
\end{tabular}
\end{adjustbox}
\caption{Detailed Scores on Audio Tasks (part 2 of 2).}
\end{table}

\begin{table}[p]
\centering
\small
\setlength{\tabcolsep}{3pt}
\renewcommand{\arraystretch}{0.95}
\begin{adjustbox}{max totalsize={\linewidth}{0.84\textheight}}
\begin{tabular}{@{}l|ccccccc@{}}
\toprule
\textbf{Dataset} 
 &  \textbf{Qwen3-VL} 
 &  \textbf{Qwen3-VL} 
 &  \textbf{VLM2Vec} 
 &  \textbf{VLM2Vec} 
 &  \textbf{GME} 
 &  \textbf{WAVE} 
 &  \textbf{Omni-Embed} 
\\
 &  \textbf{-Embedding(2B)} 
 &  \textbf{-Embedding(8B)} 
 &  \textbf{-Qwen2VL (7B)} 
 &  \textbf{-V2.0 (2B)} 
 &  \textbf{(7B)} 
 &  \textbf{(7B)} 
 &  \textbf{-Nemotron (3B)} 
\\
\midrule
\rowcolor{blue!10}
\textbf{Avg - Text (53 tasks, NDCG@5)}  & 39.2  & 42.5  & 22.2  & 24.5  & 37.1  & 13.7  & 39.2 \\

\midrule

\rowcolor{orange!15}
\textbf{T-RR (20)}  &  16.6  &  18.2  &  7.2  &  7.8  &  12.5  &  5.9  &  17.2 \\
\rowcolor{orange!15}
\textbf{T-IF (9)}  &  40.6  &  44.8  &  28.1  &  29.2  &  52.4  &  31.3  &  42.8 \\
\rowcolor{orange!15}
\textbf{T-LR (6)}  &  53.1  &  58.0  &  5.9  &  11.5  &  17.8  &  2.6  &  50.0 \\
\rowcolor{orange!15}
\textbf{T-MR (5)}  &  61.2  &  61.2  &  40.9  &  50.3  &  59.0  &  22.9  &  69.7 \\
\rowcolor{orange!15}
\textbf{T-GR (13)}  &  58.0  &  61.2  &  41.7  &  41.2  &  62.5  &  18.6  &  56.9 \\

\midrule

BRIGHT\_aops  &  2.4  &  1.1  &  2.2  &  1.2  &  5.0  &  5.3  &  3.3 \\
BRIGHT\_biology  &  14.7  &  17.1  &  9.4  &  12.3  &  3.0  &  2.7  &  13.6 \\
BRIGHT\_earth\_science  &  26.2  &  28.9  &  0.7  &  11.4  &  12.8  &  3.9  &  26.4 \\
BRIGHT\_economics  &  15.9  &  16.7  &  2.8  &  3.9  &  7.0  &  2.1  &  15.4 \\
BRIGHT\_leetcode  &  13.7  &  17.3  &  4.7  &  8.5  &  17.3  &  12.0  &  18.5 \\
BRIGHT\_pony  &  2.5  &  9.1  &  9.5  &  1.5  &  2.1  &  0.5  &  2.6 \\
BRIGHT\_psychology  &  18.6  &  12.0  &  3.0  &  4.4  &  11.0  &  2.8  &  18.1 \\
BRIGHT\_robotics  &  11.3  &  12.5  &  1.5  &  4.8  &  5.7  &  0.7  &  12.1 \\
BRIGHT\_stackoverflow  &  14.5  &  12.0  &  0.0  &  2.1  &  6.1  &  0.9  &  9.6 \\
BRIGHT\_sustainable\_living  &  9.7  &  14.2  &  3.6  &  2.6  &  9.7  &  5.1  &  6.6 \\
BRIGHT\_theoremqa\_questions  &  10.6  &  12.8  &  15.1  &  9.4  &  12.8  &  7.7  &  13.9 \\
BRIGHT\_theoremqa\_theorems  &  12.8  &  21.2  &  3.2  &  4.7  &  17.0  &  1.9  &  23.0 \\

FollowIR\_core17-instructions  &  34.5  &  34.3  &  21.0  &  21.3  &  34.8  &  20.7  &  30.1 \\
FollowIR\_news21-instructions  &  21.8  &  20.4  &  9.7  &  4.6  &  13.3  &  11.1  &  31.6 \\
FollowIR\_robust04-instructions  &  39.5  &  44.0  &  21.1  &  24.7  &  30.6  &  11.0  &  33.5 \\

InfoSearch\_Audience-v1  &  31.3  &  34.5  &  25.0  &  17.2  &  61.8  &  31.9  &  27.4 \\
InfoSearch\_Clarity-v1  &  62.8  &  55.4  &  34.5  &  43.6  &  57.9  &  59.2  &  34.5 \\
InfoSearch\_Format-v1  &  38.2  &  46.2  &  10.2  &  20.4  &  47.5  &  7.2  &  52.5 \\
InfoSearch\_Language-v1  &  56.5  &  67.6  &  45.3  &  49.2  &  77.5  &  60.8  &  71.3 \\
InfoSearch\_Length-v1  &  44.2  &  55.9  &  40.0  &  43.9  &  75.4  &  38.0  &  56.9 \\
InfoSearch\_Source-v1  &  36.8  &  44.5  &  46.1  &  37.6  &  72.5  &  42.1  &  47.7 \\

LongEmbed\_2wikimqa  &  83.8  &  89.0  &  6.0  &  13.7  &  14.7  &  1.9  &  71.1 \\
LongEmbed\_narrativeqa  &  52.9  &  60.9  &  1.3  &  3.6  &  6.8  &  1.2  &  32.7 \\
LongEmbed\_needle  &  15.5  &  21.2  &  3.2  &  7.6  &  21.2  &  5.0  &  24.3 \\
LongEmbed\_passkey  &  32.8  &  38.2  &  12.7  &  11.3  &  26.7  &  1.1  &  35.9 \\
LongEmbed\_qmsum  &  37.5  &  42.3  &  4.7  &  11.9  &  9.8  &  2.4  &  40.2 \\
LongEmbed\_summ\_screen\_fd  &  95.9  &  96.3  &  7.5  &  20.9  &  27.4  &  3.8  &  96.0 \\

MultiConIR\_Books  &  62.1  &  60.9  &  35.0  &  47.1  &  56.8  &  27.7  &  64.0 \\
MultiConIR\_Legal Document  &  57.2  &  57.7  &  38.0  &  52.4  &  56.7  &  8.8  &  68.8 \\
MultiConIR\_Medical Case  &  60.0  &  61.4  &  35.8  &  43.9  &  52.8  &  17.5  &  65.7 \\
MultiConIR\_Movies  &  64.9  &  62.9  &  42.0  &  48.7  &  64.6  &  13.0  &  74.7 \\
MultiConIR\_People  &  61.8  &  62.9  &  53.4  &  59.2  &  64.1  &  47.3  &  75.1 \\

NanoBEIR\_NanoArguAna  &  49.4  &  45.0  &  32.4  &  36.1  &  54.3  &  21.6  &  42.8 \\
NanoBEIR\_NanoClimateFEVER  &  29.5  &  33.5  &  14.2  &  14.4  &  31.9  &  3.4  &  23.6 \\
NanoBEIR\_NanoDBPedia  &  60.6  &  61.1  &  51.7  &  48.4  &  60.5  &  23.6  &  53.8 \\
NanoBEIR\_NanoFEVER  &  89.2  &  89.8  &  55.9  &  52.3  &  87.1  &  10.5  &  75.4 \\
NanoBEIR\_NanoFiQA2018  &  43.7  &  53.2  &  20.1  &  21.0  &  58.8  &  4.8  &  54.4 \\
NanoBEIR\_NanoHotpotQA  &  73.8  &  77.4  &  53.6  &  50.0  &  84.5  &  15.3  &  92.0 \\
NanoBEIR\_NanoMSMARCO  &  53.6  &  64.9  &  28.1  &  38.6  &  65.5  &  19.0  &  53.4 \\
NanoBEIR\_NanoNFCorpus  &  39.5  &  39.9  &  31.8  &  29.5  &  39.9  &  11.7  &  31.8 \\
NanoBEIR\_NanoNQ  &  56.0  &  66.6  &  34.5  &  28.2  &  65.9  &  12.5  &  64.5 \\
NanoBEIR\_NanoQuoraRetrieval  &  94.9  &  96.0  &  93.4  &  92.8  &  95.2  &  87.1  &  91.5 \\
NanoBEIR\_NanoSCIDOCS  &  35.7  &  37.5  &  30.1  &  24.3  &  44.1  &  12.2  &  32.7 \\
NanoBEIR\_NanoSciFact  &  77.5  &  78.5  &  61.7  &  58.4  &  73.4  &  14.4  &  73.8 \\
NanoBEIR\_NanoTouche2020  &  50.1  &  52.0  &  34.2  &  41.6  &  52.0  &  5.6  &  50.3 \\

R2MED\_Bioinformatics  &  35.8  &  42.2  &  15.1  &  19.4  &  33.2  &  2.5  &  36.9 \\
R2MED\_Biology  &  14.7  &  17.2  &  9.3  &  12.3  &  3.2  &  2.7  &  13.9 \\
R2MED\_IIYi-Clinical  &  21.3  &  26.3  &  2.3  &  8.5  &  18.5  &  0.1  &  15.7 \\
R2MED\_MedQA-Diag  &  33.6  &  34.4  &  16.4  &  21.8  &  28.9  &  17.8  &  6.9 \\
R2MED\_MedXpertQA-Exam  &  11.5  &  17.4  &  6.0  &  5.6  &  5.3  &  0.5  &  5.3 \\
R2MED\_Medical-Sciences  &  10.1  &  13.1  &  3.5  &  4.7  &  9.3  &  0.8  &  27.3 \\
R2MED\_PMC-Clinical  &  21.4  &  37.1  &  13.5  &  14.0  &  32.2  &  1.0  &  21.7 \\
R2MED\_PMC-Treatment  &  30.4  &  37.4  &  21.4  &  28.3  &  42.0  &  1.1  &  14.2 \\

\bottomrule
\end{tabular}
\end{adjustbox}
\caption{Detailed Scores on Text Tasks (part 1 of 2).}
\label{tab:text_appendix_results}
\end{table}

\begin{table}[p]
\ContinuedFloat
\centering
\small
\setlength{\tabcolsep}{3pt}
\renewcommand{\arraystretch}{0.95}
\begin{adjustbox}{max totalsize={\linewidth}{0.84\textheight}}
\begin{tabular}{@{}l|ccccccc@{}}
\toprule
\textbf{Dataset} 
 &  \textbf{LCO-Embedding} 
 &  \textbf{E5-Omni} 
 &  \textbf{E5-Omni}   &  \textbf{AuroLA-Omni}  &  \textbf{AuroLA-Omni}  &  \textbf{Omni2Vec}  &  \textbf{Omni2Vec} \\
 &  \textbf{-Omni (7B)} 
 &  \textbf{(3B)} 
 &  \textbf{(7B)}    &  \textbf{(3B)}  &  \textbf{(7B)}  &  \textbf{(3B)}  &  \textbf{(7B)} \\
\midrule
\rowcolor{blue!10}
\textbf{Avg - Text (53 tasks, NDCG@5)}  & 32.4  & 26.7  &  26.9   &  35.2  &  36.5  &  41.7  &  43.4 \\

\midrule

\rowcolor{orange!15}
\textbf{T-RR (20)}  &  13.6  &  11.5  &  11.1   &  17.2  &  19.1  &  15.5  &  17.3 \\
\rowcolor{orange!15}
\textbf{T-IF (9)}  &  52.0  &  44.4  &  42.1   &  44.9  &  44.6  &  64.2  &  64.6 \\
\rowcolor{orange!15}
\textbf{T-LR (6)}  &  12.6  &  8.3  &  9.7   &  15.3  &  17.6  &  41.2  &  41.8 \\
\rowcolor{orange!15}
\textbf{T-MR (5)}  &  61.4  &  60.7  &  56.9   &  58.7  &  60.0  &  66.2  &  68.2 \\
\rowcolor{orange!15}
\textbf{T-GR (13)}  &  52.1  &  34.4  &  35.9   &  56.1  &  57.6  &  57.0  &  59.9 \\

\midrule

BRIGHT\_aops  &  8.2  &  3.7  &  3.9   &  3.0  &  4.2  &  1.6  &  1.7 \\
BRIGHT\_biology  &  11.1  &  2.0  &  1.6   &  17.3  &  19.9  &  16.2  &  16.1 \\
BRIGHT\_earth\_science  &  13.6  &  7.7  &  6.1   &  21.1  &  21.1  &  25.3  &  27.6 \\
BRIGHT\_economics  &  10.3  &  4.5  &  3.8   &  19.6  &  14.9  &  16.4  &  19.2 \\
BRIGHT\_leetcode  &  5.6  &  17.9  &  20.3   &  16.7  &  20.4  &  15.7  &  17.8 \\
BRIGHT\_pony  &  0.5  &  2.4  &  1.3   &  1.2  &  1.5  &  5.1  &  2.0 \\
BRIGHT\_psychology  &  8.5  &  5.6  &  4.2   &  23.5  &  21.3  &  20.5  &  24.7 \\
BRIGHT\_robotics  &  2.8  &  7.9  &  7.0   &  11.6  &  10.1  &  9.7  &  15.7 \\
BRIGHT\_stackoverflow  &  1.6  &  6.8  &  6.0   &  15.4  &  14.7  &  15.9  &  16.1 \\
BRIGHT\_sustainable\_living  &  10.9  &  4.7  &  4.9   &  13.5  &  11.9  &  12.0  &  14.9 \\
BRIGHT\_theoremqa\_questions  &  9.9  &  12.3  &  16.9   &  13.2  &  18.2  &  14.5  &  13.8 \\
BRIGHT\_theoremqa\_theorems  &  8.6  &  11.2  &  11.6   &  13.7  &  21.7  &  13.0  &  12.9 \\

FollowIR\_core17-instructions  &  45.3  &  28.6  &  26.9   &  42.2  &  36.9  &  49.9  &  55.7 \\
FollowIR\_news21-instructions  &  26.7  &  25.3  &  24.9   &  31.4  &  32.0  &  51.2  &  50.2 \\
FollowIR\_robust04-instructions  &  40.2  &  32.1  &  27.4   &  46.2  &  48.6  &  50.4  &  56.3 \\

InfoSearch\_Audience-v1  &  48.6  &  29.1  &  34.2   &  26.7  &  23.9  &  62.5  &  43.2 \\
InfoSearch\_Clarity-v1  &  50.5  &  62.3  &  43.8   &  39.4  &  31.1  &  98.7  &  95.8 \\
InfoSearch\_Format-v1  &  47.3  &  49.9  &  49.2   &  45.2  &  50.4  &  53.4  &  60.9 \\
InfoSearch\_Language-v1  &  68.9  &  67.9  &  66.5   &  70.8  &  62.6  &  79.0  &  82.0 \\
InfoSearch\_Length-v1  &  73.3  &  56.4  &  58.6   &  49.0  &  52.6  &  61.0  &  69.9 \\
InfoSearch\_Source-v1  &  67.0  &  47.8  &  46.9   &  53.7  &  63.1  &  72.0  &  67.5 \\

LongEmbed\_2wikimqa  &  2.5  &  1.4  &  1.2   &  8.3  &  10.9  &  60.2  &  61.8 \\
LongEmbed\_narrativeqa  &  1.8  &  1.2  &  1.1   &  4.4  &  5.1  &  24.4  &  30.0 \\
LongEmbed\_needle  &  17.1  &  14.9  &  21.7   &  17.1  &  19.2  &  22.7  &  23.2 \\
LongEmbed\_passkey  &  31.8  &  27.7  &  31.4   &  27.3  &  29.1  &  26.3  &  20.8 \\
LongEmbed\_qmsum  &  8.4  &  1.5  &  1.5   &  12.3  &  11.5  &  29.8  &  30.4 \\
LongEmbed\_summ\_screen\_fd  &  13.8  &  3.1  &  1.3   &  22.4  &  29.7  &  83.7  &  84.4 \\

MultiConIR\_Books  &  56.1  &  52.1  &  52.5   &  57.7  &  57.1  &  63.7  &  65.9 \\
MultiConIR\_Legal Document  &  59.8  &  57.7  &  54.7   &  52.7  &  59.3  &  61.5  &  66.0 \\
MultiConIR\_Medical Case  &  59.4  &  57.7  &  51.6   &  57.8  &  60.0  &  64.0  &  68.9 \\
MultiConIR\_Movies  &  65.2  &  66.3  &  61.9   &  62.6  &  59.1  &  70.8  &  71.2 \\
MultiConIR\_People  &  66.2  &  69.8  &  64.0   &  63.0  &  64.5  &  71.1  &  68.9 \\

NanoBEIR\_NanoArguAna  &  25.7  &  53.3  &  49.9   &  48.2  &  50.8  &  43.8  &  47.0 \\
NanoBEIR\_NanoClimateFEVER  &  25.0  &  2.2  &  1.3   &  32.1  &  29.8  &  27.8  &  27.9 \\
NanoBEIR\_NanoDBPedia  &  65.8  &  38.2  &  36.2   &  58.4  &  60.9  &  58.5  &  64.7 \\
NanoBEIR\_NanoFEVER  &  80.0  &  18.6  &  19.0   &  83.2  &  79.0  &  79.3  &  82.5 \\
NanoBEIR\_NanoFiQA2018  &  43.2  &  15.4  &  24.0   &  46.6  &  49.0  &  49.8  &  50.7 \\
NanoBEIR\_NanoHotpotQA  &  62.2  &  73.0  &  56.9   &  59.3  &  75.3  &  79.5  &  83.1 \\
NanoBEIR\_NanoMSMARCO  &  45.7  &  47.0  &  44.4   &  48.3  &  50.8  &  52.1  &  55.0 \\
NanoBEIR\_NanoNFCorpus  &  34.8  &  10.8  &  13.2   &  38.4  &  38.7  &  39.1  &  45.8 \\
NanoBEIR\_NanoNQ  &  58.5  &  28.8  &  23.9   &  59.2  &  61.7  &  58.4  &  56.2 \\
NanoBEIR\_NanoQuoraRetrieval  &  90.5  &  92.9  &  87.5   &  93.3  &  93.3  &  93.4  &  94.2 \\
NanoBEIR\_NanoSCIDOCS  &  33.0  &  7.2  &  33.1   &  34.6  &  37.1  &  35.5  &  36.7 \\
NanoBEIR\_NanoSciFact  &  66.9  &  33.5  &  43.4   &  74.9  &  77.1  &  74.9  &  77.1 \\
NanoBEIR\_NanoTouche2020  &  46.3  &  25.7  &  33.6   &  53.2  &  44.9  &  48.4  &  57.7 \\

R2MED\_Bioinformatics  &  14.0  &  17.5  &  33.7   &  39.3  &  36.0  &  29.0  &  39.0 \\
R2MED\_Biology  &  11.0  &  2.0  &  1.6   &  17.5  &  20.1  &  16.4  &  16.3 \\
R2MED\_IIYi-Clinical  &  4.2  &  15.5  &  21.9   &  15.5  &  20.4  &  18.8  &  21.4 \\
R2MED\_MedQA-Diag  &  6.7  &  8.4  &  6.8   &  8.9  &  11.1  &  8.9  &  6.1 \\
R2MED\_MedXpertQA-Exam  &  6.5  &  5.3  &  6.9   &  6.7  &  8.7  &  5.2  &  4.6 \\
R2MED\_Medical-Sciences  &  33.1  &  25.8  &  20.0   &  35.0  &  38.2  &  33.6  &  37.6 \\
R2MED\_PMC-Clinical  &  8.7  &  28.8  &  25.7   &  20.4  &  28.2  &  17.9  &  22.8 \\
R2MED\_PMC-Treatment  &  13.9  &  27.6  &  34.9   &  31.6  &  38.5  &  15.3  &  15.5 \\

\bottomrule
\end{tabular}
\end{adjustbox}
\caption{Detailed Scores on Text Tasks (part 2 of 2).}
\end{table}

\begin{table}[p]
\centering
\small
\setlength{\tabcolsep}{3pt}
\renewcommand{\arraystretch}{0.95}
\begin{adjustbox}{max totalsize={\linewidth}{0.84\textheight}}
\begin{tabular}{@{}l|ccccccc@{}}
\toprule
\textbf{Dataset} 
 &  \textbf{Qwen3-VL} 
 &  \textbf{Qwen3-VL} 
 &  \textbf{VLM2Vec} 
 &  \textbf{VLM2Vec} 
 &  \textbf{GME} 
 &  \textbf{WAVE} 
 &  \textbf{Omni-Embed} 
\\
 &  \textbf{-Embedding(2B)} 
 &  \textbf{-Embedding(8B)} 
 &  \textbf{-Qwen2VL (7B)} 
 &  \textbf{-V2.0 (2B)} 
 &  \textbf{(7B)} 
 &  \textbf{(7B)} 
 &  \textbf{-Nemotron (3B)} 
\\
\midrule
\rowcolor{blue!10}
\textbf{Avg - Agent (47 tasks, Hit@1)}  & 39.3  & 38.4  & 19.7  & 28.7  & 35.6  & 11.3  & 36.5 \\

\midrule

\rowcolor{orange!15}
\textbf{Tool (35)}  &  42.6  &  41.3  &  19.8  &  27.6  &  39.0  &  11.9  &  38.1 \\
\rowcolor{orange!15}
\textbf{GUI (8)}  &  30.4  &  33.5  &  21.4  &  36.2  &  30.0  &  11.8  &  32.0 \\
\rowcolor{orange!15}
\textbf{Memory (4)}  &  28.4  &  22.8  &  15.9  &  23.3  &  17.1  &  5.7  &  32.2 \\

\midrule

Tool-craft-math-algebra  &  84.6  &  83.9  &  57.1  &  65.0  &  84.6  &  17.5  &  85.0 \\
Tool-craft-tabmwp  &  36.8  &  34.5  &  10.9  &  14.4  &  27.6  &  4.0  &  29.3 \\
Tool-craft-vqa  &  52.0  &  54.5  &  23.0  &  43.5  &  60.5  &  12.5  &  65.5 \\
Tool-gorilla-huggingface  &  26.4  &  28.4  &  18.6  &  20.2  &  24.6  &  6.4  &  26.6 \\
Tool-gorilla-pytorch  &  11.6  &  9.3  &  0.0  &  4.7  &  14.0  &  2.3  &  11.6 \\
Tool-gorilla-tensor  &  16.4  &  16.4  &  1.8  &  7.3  &  21.8  &  1.8  &  20.0 \\
Tool-toolink  &  67.8  &  67.6  &  36.4  &  40.4  &  66.4  &  25.0  &  67.0 \\

Tool-apibank  &  62.4  &  58.4  &  1.0  &  38.6  &  52.5  &  0.0  &  45.5 \\
Tool-apigen  &  55.4  &  55.5  &  49.3  &  46.5  &  54.0  &  23.8  &  64.0 \\
Tool-mnms  &  36.4  &  30.3  &  27.3  &  30.3  &  30.3  &  21.2  &  42.4 \\
Tool-reversechain  &  61.0  &  57.5  &  22.5  &  51.5  &  54.5  &  0.5  &  50.0 \\
Tool-rotbench  &  3.3  &  4.2  &  1.1  &  1.8  &  7.3  &  1.1  &  6.9 \\
Tool-t-eval-dialog  &  24.0  &  20.0  &  26.0  &  22.0  &  34.0  &  0.0  &  14.0 \\
Tool-t-eval-step  &  16.0  &  12.0  &  38.0  &  10.0  &  30.0  &  8.0  &  12.0 \\
Tool-taskbench-daily  &  65.0  &  62.5  &  45.0  &  52.5  &  72.5  &  2.5  &  67.5 \\
Tool-toolace  &  65.7  &  62.3  &  33.3  &  56.4  &  69.0  &  24.3  &  67.0 \\
Tool-toolbench  &  40.6  &  36.0  &  6.0  &  24.8  &  17.4  &  4.6  &  13.3 \\
Tool-toolemu  &  31.6  &  26.3  &  0.0  &  10.5  &  13.2  &  0.0  &  34.2 \\
Tool-tooleyes  &  19.0  &  20.0  &  4.2  &  15.8  &  20.0  &  0.0  &  10.5 \\
Tool-toollens  &  8.0  &  7.0  &  1.3  &  8.9  &  1.3  &  1.6  &  1.0 \\
Tool-ultratool  &  50.6  &  41.2  &  0.4  &  4.6  &  40.4  &  5.2  &  43.6 \\
Tool-autotools-food  &  50.0  &  50.0  &  9.1  &  4.6  &  18.2  &  0.0  &  13.6 \\
Tool-autotools-music  &  12.5  &  37.5  &  0.0  &  0.0  &  0.0  &  0.0  &  3.1 \\
Tool-autotools-weather  &  18.2  &  9.1  &  0.0  &  0.0  &  0.0  &  0.0  &  0.0 \\
Tool-restgpt-spotify  &  60.0  &  67.5  &  27.5  &  12.5  &  20.0  &  0.0  &  25.0 \\
Tool-restgpt-tmdb  &  37.0  &  38.9  &  0.0  &  0.0  &  11.1  &  0.0  &  16.7 \\

Tool-appbench  &  71.9  &  84.4  &  65.6  &  65.6  &  81.2  &  71.9  &  87.5 \\
Tool-gpt4tools  &  84.4  &  68.8  &  28.1  &  46.9  &  81.2  &  50.0  &  75.0 \\
Tool-gta  &  14.3  &  21.4  &  14.3  &  0.0  &  35.7  &  0.0  &  42.9 \\
Tool-taskbench-huggingface  &  60.9  &  39.1  &  4.3  &  56.5  &  56.5  &  8.7  &  52.2 \\
Tool-taskbench-multimedia  &  70.0  &  62.5  &  32.5  &  65.0  &  87.5  &  42.5  &  77.5 \\
Tool-metatool  &  52.5  &  51.5  &  32.0  &  44.0  &  54.0  &  26.5  &  49.0 \\
Tool-tool-be-honest  &  51.1  &  49.1  &  47.1  &  46.0  &  55.4  &  23.1  &  54.3 \\
Tool-toolalpaca  &  62.8  &  67.0  &  26.6  &  51.1  &  59.6  &  27.7  &  50.0 \\
Tool-toolbench-sam  &  11.7  &  11.7  &  1.0  &  4.1  &  7.6  &  3.0  &  8.1 \\

GAE-guiact-q2s  &  19.8  &  29.5  &  7.7  &  25.9  &  31.3  &  5.5  &  26.1 \\
GAE-guiact-q2t  &  48.4  &  46.3  &  42.6  &  52.6  &  31.3  &  7.4  &  39.8 \\
GAE-guiact-s2s  &  25.5  &  30.2  &  33.2  &  35.8  &  32.7  &  17.2  &  35.9 \\
GAE-guiact-t2s  &  25.0  &  24.9  &  8.6  &  24.1  &  17.1  &  5.9  &  20.7 \\
GAE-mind2web-q2s  &  27.1  &  37.7  &  12.2  &  43.0  &  42.1  &  10.9  &  41.7 \\
GAE-mind2web-q2t  &  44.3  &  37.2  &  32.4  &  47.8  &  32.4  &  11.9  &  33.6 \\
GAE-mind2web-s2s  &  30.2  &  35.2  &  32.4  &  37.1  &  37.1  &  28.0  &  37.1 \\
GAE-mind2web-t2s  &  23.1  &  27.4  &  1.9  &  23.4  &  15.9  &  7.8  &  21.5 \\
KnowMeBench  &  41.5  &  35.3  &  22.3  &  32.6  &  19.0  &  11.6  &  44.4 \\
REALTALK  &  35.4  &  30.5  &  11.8  &  18.4  &  19.6  &  6.6  &  32.0 \\
PeerQA  &  17.7  &  16.2  &  11.0  &  21.3  &  14.7  &  3.7  &  18.4 \\
DeepPlanning  &  19.2  &  9.2  &  18.3  &  20.8  &  15.0  &  0.8  &  34.2 \\

\bottomrule
\end{tabular}
\end{adjustbox}
\caption{Detailed Scores on Agent Tasks (part 1 of 2).}
\label{tab:agent_appendix_results}
\end{table}

\begin{table}[p]
\ContinuedFloat
\centering
\small
\setlength{\tabcolsep}{3pt}
\renewcommand{\arraystretch}{0.95}
\begin{adjustbox}{max totalsize={\linewidth}{0.84\textheight}}
\begin{tabular}{@{}l|ccccccc@{}}
\toprule
\textbf{Dataset} 
 &  \textbf{LCO-Embedding} 
 &  \textbf{E5-Omni} 
 &  \textbf{E5-Omni}   &  \textbf{AuroLA-Omni}  &  \textbf{AuroLA-Omni}  &  \textbf{Omni2Vec}  &  \textbf{Omni2Vec} \\
 &  \textbf{-Omni (7B)} 
 &  \textbf{(3B)} 
 &  \textbf{(7B)}   &  \textbf{(3B)}  &  \textbf{(7B)}  &  \textbf{(3B)}  &  \textbf{(7B)} \\
\midrule
\rowcolor{blue!10}
\textbf{Avg - Agent (47 tasks, Hit@1)}  &  27.8  & 36.9  & 36.7   &  36.5  &  34.1  &  45.2  &  47.9 \\

\midrule

\rowcolor{orange!15}
\textbf{Tool (35)}  &  29.0  &  37.7  &  37.4   &  37.4  &  33.6  &  48.8  &  51.8 \\
\rowcolor{orange!15}
\textbf{GUI (8)}  &  25.0  &  35.6  &  38.0   &  36.5  &  39.2  &  37.7  &  39.2 \\
\rowcolor{orange!15}
\textbf{Memory (4)}  &  23.0  &  32.3  &  27.3   &  28.2  &  28.2  &  28.7  &  31.3 \\

\midrule

Tool-craft-math-algebra  &  63.9  &  75.7  &  81.4   &  79.6  &  80.4  &  85.7  &  88.9 \\
Tool-craft-tabmwp  &  25.3  &  19.0  &  29.9   &  33.3  &  29.9  &  37.4  &  40.8 \\
Tool-craft-vqa  &  34.5  &  47.0  &  50.5   &  45.0  &  43.5  &  62.0  &  69.0 \\
Tool-gorilla-huggingface  &  20.2  &  25.8  &  19.2   &  23.2  &  25.0  &  30.2  &  32.8 \\
Tool-gorilla-pytorch  &  16.3  &  20.9  &  14.0   &  16.3  &  7.0  &  18.6  &  23.3 \\
Tool-gorilla-tensor  &  5.5  &  16.4  &  12.7   &  7.3  &  21.8  &  25.5  &  23.6 \\
Tool-toolink  &  65.6  &  68.4  &  70.6   &  70.4  &  62.2  &  74.8  &  76.1 \\

Tool-apibank  &  7.9  &  53.5  &  47.5   &  53.5  &  46.5  &  69.3  &  65.3 \\
Tool-apigen  &  50.2  &  59.7  &  61.2   &  52.7  &  51.2  &  69.7  &  66.8 \\
Tool-mnms  &  27.3  &  54.5  &  51.5   &  42.4  &  18.2  &  69.7  &  66.7 \\
Tool-reversechain  &  18.5  &  64.0  &  56.5   &  54.0  &  55.0  &  71.0  &  73.5 \\
Tool-rotbench  &  2.5  &  5.1  &  4.2   &  4.5  &  2.4  &  4.2  &  6.9 \\
Tool-t-eval-dialog  &  20.0  &  16.0  &  24.0   &  34.0  &  20.0  &  26.0  &  16.0 \\
Tool-t-eval-step  &  22.0  &  26.0  &  12.0   &  26.0  &  10.0  &  18.0  &  24.0 \\
Tool-taskbench-daily  &  62.5  &  90.0  &  75.0   &  62.5  &  77.5  &  90.0  &  92.5 \\
Tool-toolace  &  51.7  &  67.1  &  71.4   &  61.7  &  64.1  &  80.0  &  81.1 \\
Tool-toolbench  &  16.9  &  29.2  &  28.9   &  33.9  &  30.9  &  73.8  &  72.4 \\
Tool-toolemu  &  7.9  &  10.5  &  5.3   &  26.3  &  23.7  &  28.9  &  36.8 \\
Tool-tooleyes  &  11.6  &  24.2  &  12.6   &  23.2  &  16.8  &  34.7  &  38.9 \\
Tool-toollens  &  2.9  &  5.1  &  10.2   &  6.4  &  6.4  &  9.9  &  12.4 \\
Tool-ultratool  &  41.2  &  44.0  &  43.8   &  30.0  &  43.4  &  51.0  &  56.8 \\
Tool-autotools-food  &  4.5  &  9.1  &  18.2   &  4.5  &  22.7  &  27.3  &  45.5 \\
Tool-autotools-music  &  0.0  &  0.0  &  0.0   &  0.0  &  0.0  &  9.4  &  15.6 \\
Tool-autotools-weather  &  0.0  &  0.0  &  9.1   &  0.0  &  0.0  &  9.1  &  9.1 \\
Tool-restgpt-spotify  &  0.0  &  20.0  &  30.0   &  22.5  &  32.5  &  57.5  &  60.0 \\
Tool-restgpt-tmdb  &  9.3  &  9.3  &  13.0   &  11.1  &  9.3  &  46.3  &  42.6 \\

Tool-appbench  &  59.4  &  87.5  &  84.4   &  87.5  &  71.9  &  96.9  &  93.8 \\
Tool-gpt4tools  &  81.2  &  37.5  &  50.0   &  59.4  &  56.2  &  81.2  &  90.6 \\
Tool-gta  &  28.6  &  28.6  &  14.3   &  42.9  &  14.3  &  21.4  &  21.4 \\
Tool-taskbench-huggingface  &  52.2  &  47.8  &  56.5   &  47.8  &  17.4  &  56.5  &  87.0 \\
Tool-taskbench-multimedia  &  60.0  &  92.5  &  82.5   &  77.5  &  52.5  &  77.5  &  90.0 \\
Tool-metatool  &  48.5  &  46.0  &  51.0   &  49.5  &  49.0  &  63.0  &  64.5 \\
Tool-tool-be-honest  &  35.4  &  54.0  &  52.0   &  48.0  &  50.0  &  58.0  &  50.6 \\
Tool-toolalpaca  &  60.6  &  58.5  &  60.6   &  63.8  &  56.4  &  61.7  &  67.0 \\
Tool-toolbench-sam  &  2.5  &  5.6  &  6.6   &  7.6  &  6.6  &  10.2  &  11.2 \\

GAE-guiact-q2s  &  24.1  &  29.9  &  32.3   &  29.9  &  32.2  &  31.2  &  31.1 \\
GAE-guiact-q2t  &  42.8  &  50.9  &  55.5   &  52.1  &  54.2  &  47.4  &  44.4 \\
GAE-guiact-s2s  &  17.9  &  36.5  &  36.4   &  28.7  &  29.8  &  35.7  &  39.3 \\
GAE-guiact-t2s  &  13.8  &  21.9  &  23.0   &  23.2  &  25.8  &  24.1  &  26.3 \\
GAE-mind2web-q2s  &  33.0  &  43.0  &  44.9   &  44.5  &  48.3  &  51.1  &  52.0 \\
GAE-mind2web-q2t  &  25.3  &  40.3  &  50.2   &  55.3  &  56.1  &  52.2  &  51.0 \\
GAE-mind2web-s2s  &  25.9  &  38.3  &  37.7   &  32.7  &  38.6  &  35.2  &  38.6 \\
GAE-mind2web-t2s  &  17.1  &  23.7  &  23.7   &  25.5  &  28.3  &  24.9  &  30.5 \\
KnowMeBench  &  35.8  &  45.1  &  38.4   &  36.2  &  42.0  &  43.7  &  49.2 \\
REALTALK  &  28.1  &  27.8  &  27.5   &  29.9  &  27.0  &  27.4  &  32.8 \\
PeerQA  &  15.4  &  22.8  &  19.9   &  17.6  &  19.9  &  16.9  &  19.9 \\
DeepPlanning  &  12.5  &  33.3  &  23.3   &  29.2  &  24.2  &  26.7  &  23.3 \\

\bottomrule
\end{tabular}
\end{adjustbox}
\caption{Detailed Scores on Agent Tasks (part 2 of 2).}
\end{table}

\FloatBarrier
\section{Comparison with Models Trained on Larger or Partly Proprietary Corpora}
\label{app:large_scale_comparison}

Table~\ref{tab:app_data_regime_comparison} compares our evaluations
of Omni2Vec with results reported by the WeMM and Ovis authors on
the MMEB-V3 leaderboard.\footnote{\url{https://huggingface.co/spaces/TIGER-Lab/MMEB-Leaderboard}}
Omni2Vec uses approximately 3M public training examples.
WeMM reports several hundred million training pairs in its first
stage, drawn from public datasets, web sources, synthetic data,
and in-house collections~\citep{wemm}.
Ovis gives a provisional estimate of approximately 50M training
pairs from public and proprietary sources~\citep{ovis}.

\begin{table}[!htbp]
\centering
\small
\setlength{\tabcolsep}{4pt}
\renewcommand{\arraystretch}{1.1}
\resizebox{\textwidth}{!}{%
\begin{tabular}{@{}lcccccccc@{}}
\toprule
\textbf{Model} & \textbf{Data scale}
& \textbf{Image} & \textbf{Video} & \textbf{VisDoc}
& \textbf{Audio} & \textbf{Text} & \textbf{Agent}
& \textbf{All} \\
\midrule
Omni2Vec (3B) & $\approx$3M
& 66.6 & 46.8 & 75.0 & 49.8 & 41.7 & 45.2 & 52.6 \\
Omni2Vec (7B) & $\approx$3M
& 67.4 & 49.6 & 77.8 & 53.5 & 43.4 & 47.9 & 54.7 \\
\midrule
WeMM-Embedding (2B)~\citep{wemm} & several hundred million
& 78.6 & 70.8 & 80.8 & -- & 45.3 & 44.1 & 55.8 \\
WeMM-Embedding (9B)~\citep{wemm} & several hundred million
& 81.0 & 74.3 & 83.3 & -- & 48.8 & 50.1 & 59.3 \\
Ovis-Omni-Embedding (3B)~\citep{ovis} & $\approx$50M
& 77.6 & 65.0 & 78.3 & 50.1 & 47.2 & 45.5 & 58.5 \\
\bottomrule
\end{tabular}%
}
\caption{\textbf{MMEB-V3 results across training-data regimes.}
Omni2Vec scores are measured in our evaluation pipeline.
WeMM and Ovis scores are taken from their leaderboard submissions
under their respective inference settings.
All is the macro-average over 190 tasks, with the 11 unsupported
audio tasks contributing zero for WeMM.
Data scales are approximate counts of training examples or pairs.}
\label{tab:app_data_regime_comparison}
\end{table}

The largest gaps in Table~\ref{tab:app_data_regime_comparison}
occur on image and video tasks. On video, Omni2Vec (7B) scores
49.6, compared with 74.3 reported by WeMM (9B) and 65.0 by
Ovis (3B). On visual documents, Omni2Vec is close to Ovis
(77.8 vs.\ 78.3). It also scores higher than Ovis on audio
(53.5 vs.\ 50.1) and agent tasks (47.9 vs.\ 45.5).
WeMM (9B) has the highest text and agent scores among the
models in this comparison.

The video comparison is particularly sensitive to the inference
protocol. WeMM reports using 64 frames per video for its
leaderboard submission.\footnote{\url{https://github.com/Tencent/WeMM-Embedding/blob/main/mmeb_v3_eval/README.md}}
To compare the models under the same video input budget, we
evaluated WeMM (9B) on all 18 MMEB-V3 video tasks with up to
8 frames and a total budget of 1,003,520 pixels per video,
matching our Omni2Vec evaluation. Under this budget, WeMM (9B)
achieves a macro-average Hit@1 of 64.26, compared with 49.60 for
Omni2Vec (7B). The resulting 14.67-point gap makes video a
priority for improvement even when both models receive the same
frame and pixel budgets. Broader public video coverage and
stronger supervision for temporal relevance are two directions
for future work.

%% file: main.bbl
\begin{thebibliography}{63}
\providecommand{\natexlab}[1]{#1}
\providecommand{\url}[1]{\texttt{#1}}
\expandafter\ifx\csname urlstyle\endcsname\relax
  \providecommand{\doi}[1]{doi: #1}\else
  \providecommand{\doi}{doi: \begingroup \urlstyle{rm}\Url}\fi

\bibitem[Assadi et~al.(2026)Assadi, Chung, Xiao, Solomatin, Jha, Chand, Singh, Wang, Khan, Nasser, et~al.]{maeb}
Adnan~El Assadi, Isaac Chung, Chenghao Xiao, Roman Solomatin, Animesh Jha, Rahul Chand, Silky Singh, Kaitlyn Wang, Ali~Sartaz Khan, Marc~Moussa Nasser, et~al.
\newblock {MAEB}: Massive audio embedding benchmark.
\newblock \emph{arXiv preprint arXiv:2602.16008}, 2026.

\bibitem[Bogolin et~al.(2022)Bogolin, Croitoru, Jin, Liu, and Albanie]{bogolin2022qbnorm}
Simion-Vlad Bogolin, Ioana Croitoru, Hailin Jin, Yang Liu, and Samuel Albanie.
\newblock Cross modal retrieval with {Querybank Normalisation}.
\newblock In \emph{Proceedings of the IEEE/CVF Conference on Computer Vision and Pattern Recognition}, pages 5194--5205, 2022.
\newblock URL \url{https://openaccess.thecvf.com/content/CVPR2022/html/Bogolin_Cross_Modal_Retrieval_With_Querybank_Normalisation_CVPR_2022_paper.html}.

\bibitem[Chen and Dolan(2011)]{msvd}
David Chen and William Dolan.
\newblock Collecting highly parallel data for paraphrase evaluation.
\newblock In \emph{Proceedings of the 49th Annual Meeting of the Association for Computational Linguistics: Human Language Technologies}, pages 190--200, 2011.
\newblock URL \url{https://aclanthology.org/P11-1020/}.

\bibitem[Chen et~al.(2026)Chen, Gao, Timofte, Sakai, and Dou]{e5omni}
Haonan Chen, Sicheng Gao, Radu Timofte, Tetsuya Sakai, and Zhicheng Dou.
\newblock {e5-omni}: Explicit cross-modal alignment for omni-modal embeddings.
\newblock \emph{arXiv preprint arXiv:2601.03666}, 2026.
\newblock URL \url{https://arxiv.org/abs/2601.03666}.

\bibitem[Chen et~al.(2024)Chen, Xiao, Zhang, Luo, Lian, and Liu]{bgem3}
Jianlyu Chen, Shitao Xiao, Peitian Zhang, Kun Luo, Defu Lian, and Zheng Liu.
\newblock {M3-Embedding}: Multi-linguality, multi-functionality, multi-granularity text embeddings through self-knowledge distillation.
\newblock In \emph{Findings of the Association for Computational Linguistics: ACL 2024}, pages 2318--2335, 2024.
\newblock \doi{10.18653/v1/2024.findings-acl.137}.
\newblock URL \url{https://aclanthology.org/2024.findings-acl.137/}.

\bibitem[Deitke et~al.(2025)Deitke, Clark, Lee, Tripathi, Yang, Park, Salehi, Muennighoff, Lo, Soldaini, Lu, Anderson, Bransom, Ehsani, Ngo, Chen, Patel, Yatskar, Callison{-}Burch, Head, Hendrix, Bastani, VanderBilt, Lambert, Chou, Chheda, Sparks, Skjonsberg, Schmitz, Sarnat, Bischoff, Walsh, Newell, Wolters, Gupta, Zeng, Borchardt, Groeneveld, Nam, Lebrecht, Wittlif, Schoenick, Michel, Krishna, Weihs, Smith, Hajishirzi, Girshick, Farhadi, and Kembhavi]{pixmo}
Matt Deitke, Christopher Clark, Sangho Lee, Rohun Tripathi, Yue Yang, Jae~Sung Park, Mohammadreza Salehi, Niklas Muennighoff, Kyle Lo, Luca Soldaini, Jiasen Lu, Taira Anderson, Erin Bransom, Kiana Ehsani, Huong Ngo, Yen{-}Sung Chen, Ajay Patel, Mark Yatskar, Chris Callison{-}Burch, Andrew Head, Rose Hendrix, Favyen Bastani, Eli VanderBilt, Nathan Lambert, Yvonne Chou, Arnavi Chheda, Jenna Sparks, Sam Skjonsberg, Michael Schmitz, Aaron Sarnat, Byron Bischoff, Pete Walsh, Chris Newell, Piper Wolters, Tanmay Gupta, Kuo{-}Hao Zeng, Jon Borchardt, Dirk Groeneveld, Crystal Nam, Sophie Lebrecht, Caitlin Wittlif, Carissa Schoenick, Oscar Michel, Ranjay Krishna, Luca Weihs, Noah~A. Smith, Hannaneh Hajishirzi, Ross~B. Girshick, Ali Farhadi, and Aniruddha Kembhavi.
\newblock Molmo and pixmo: Open weights and open data for state-of-the-art vision-language models.
\newblock In \emph{{IEEE/CVF} Conference on Computer Vision and Pattern Recognition, {CVPR} 2025, Nashville, TN, USA, June 11-15, 2025}, pages 91--104. Computer Vision Foundation / {IEEE}, 2025.
\newblock \doi{10.1109/CVPR52734.2025.00018}.
\newblock URL \url{https://openaccess.thecvf.com/content/CVPR2025/html/Deitke\_Molmo\_and\_PixMo\_Open\_Weights\_and\_Open\_Data\_for\_State-of-the-Art\_CVPR\_2025\_paper.html}.

\bibitem[Drossos et~al.(2020)Drossos, Lipping, and Virtanen]{clotho}
Konstantinos Drossos, Samuel Lipping, and Tuomas Virtanen.
\newblock {Clotho}: An audio captioning dataset.
\newblock In \emph{IEEE International Conference on Acoustics, Speech and Signal Processing}, pages 736--740, 2020.
\newblock \doi{10.1109/ICASSP40776.2020.9052990}.
\newblock URL \url{https://arxiv.org/abs/1910.09387}.

\bibitem[Engel et~al.(2017)Engel, Resnick, Roberts, Dieleman, Norouzi, Eck, and Simonyan]{nsynth}
Jesse Engel, Cinjon Resnick, Adam Roberts, Sander Dieleman, Mohammad Norouzi, Douglas Eck, and Karen Simonyan.
\newblock Neural audio synthesis of musical notes with {WaveNet} autoencoders.
\newblock In \emph{Proceedings of the 34th International Conference on Machine Learning}, volume~70, pages 1068--1077, 2017.
\newblock URL \url{https://proceedings.mlr.press/v70/engel17a.html}.

\bibitem[Faysse et~al.(2025)Faysse, Sibille, Wu, Omrani, Viaud, Hudelot, and Colombo]{colpali}
Manuel Faysse, Hugues Sibille, Tony Wu, Bilel Omrani, Gautier Viaud, C{\'{e}}line Hudelot, and Pierre Colombo.
\newblock Colpali: Efficient document retrieval with vision language models.
\newblock In \emph{The Thirteenth International Conference on Learning Representations, {ICLR} 2025, Singapore, April 24-28, 2025}. OpenReview.net, 2025.
\newblock URL \url{https://openreview.net/forum?id=ogjBpZ8uSi}.

\bibitem[Fonseca et~al.(2022)Fonseca, Favory, Pons, Font, and Serra]{fsd50k}
Eduardo Fonseca, Xavier Favory, Jordi Pons, Frederic Font, and Xavier Serra.
\newblock {FSD50K}: An open dataset of human-labeled sound events.
\newblock \emph{IEEE/ACM Transactions on Audio, Speech, and Language Processing}, 30:\penalty0 829--852, 2022.
\newblock URL \url{https://arxiv.org/abs/2010.00475}.

\bibitem[Goyal et~al.(2017)Goyal, Ebrahimi~Kahou, Michalski, Materzynska, Westphal, Kim, Haenel, Fruend, Yianilos, Mueller-Freitag, Hoppe, Thurau, Bax, and Memisevic]{something}
Raghav Goyal, Samira Ebrahimi~Kahou, Vincent Michalski, Joanna Materzynska, Susanne Westphal, Heuna Kim, Valentin Haenel, Ingo Fruend, Peter Yianilos, Moritz Mueller-Freitag, Florian Hoppe, Christian Thurau, Ingo Bax, and Roland Memisevic.
\newblock The ``something something'' video database for learning and evaluating visual common sense.
\newblock In \emph{Proceedings of the IEEE International Conference on Computer Vision}, pages 5842--5850, 2017.
\newblock URL \url{https://openaccess.thecvf.com/content_iccv_2017/html/Goyal_The_Something_Something_ICCV_2017_paper.html}.

\bibitem[Gu et~al.(2026)Gu, Yang, Zhang, An, Feng, Zhang, Cai, Deng, and Bing]{gu2026unimev2}
Tiancheng Gu, Kaicheng Yang, Kaichen Zhang, Xiang An, Ziyong Feng, Yueyi Zhang, Weidong Cai, Jiankang Deng, and Lidong Bing.
\newblock Unime-v2: Mllm-as-a-judge for universal multimodal embedding learning.
\newblock In \emph{Proceedings of the Fortieth AAAI Conference on Artificial Intelligence and Thirty-Eighth Conference on Innovative Applications of Artificial Intelligence and Sixteenth Symposium on Educational Advances in Artificial Intelligence}, AAAI'26/IAAI'26/EAAI'26. AAAI Press, 2026.
\newblock ISBN 978-1-57735-906-7.
\newblock \doi{10.1609/aaai.v40i26.39284}.
\newblock URL \url{https://doi.org/10.1609/aaai.v40i26.39284}.

\bibitem[Havard et~al.(2017)Havard, Besacier, and Rosec]{speechcoco}
William Havard, Laurent Besacier, and Olivier Rosec.
\newblock {SPEECH-COCO}: 600k visually grounded spoken captions aligned to {MSCOCO} data set.
\newblock In \emph{GLU 2017 International Workshop on Grounding Language Understanding}, pages 42--46, 2017.
\newblock \doi{10.21437/GLU.2017-9}.
\newblock URL \url{https://www.isca-archive.org/glu_2017/havard17_glu.html}.

\bibitem[Hendricks et~al.(2017)Hendricks, Wang, Shechtman, Sivic, Darrell, and Russell]{didemo}
Lisa~Anne Hendricks, Oliver Wang, Eli Shechtman, Josef Sivic, Trevor Darrell, and Bryan Russell.
\newblock Localizing moments in video with natural language.
\newblock In \emph{Proceedings of the IEEE International Conference on Computer Vision}, pages 5803--5812, 2017.
\newblock URL \url{https://openaccess.thecvf.com/content_iccv_2017/html/Hendricks_Localizing_Moments_in_ICCV_2017_paper.html}.

\bibitem[Hu et~al.(2022)Hu, Shen, Wallis, Allen-Zhu, Li, Wang, Wang, and Chen]{lora}
Edward~J. Hu, Yelong Shen, Phillip Wallis, Zeyuan Allen-Zhu, Yuanzhi Li, Shean Wang, Lu~Wang, and Weizhu Chen.
\newblock {LoRA}: Low-rank adaptation of large language models.
\newblock In \emph{International Conference on Learning Representations}, 2022.
\newblock URL \url{https://arxiv.org/abs/2106.09685}.

\bibitem[Huang et~al.(2026)Huang, Lu, Su, Zhang, Jiang, Nie, Zou, Pfister, Chen, Zhang, Shen, and Meng]{mmebv3}
Haohang Huang, Xuan Lu, Mingyi Su, Xuan Zhang, Ziyan Jiang, Ping Nie, Kai Zou, Tomas Pfister, Wenhu Chen, Wei Zhang, Xiaoyu Shen, and Rui Meng.
\newblock {MMEB-V3}: Measuring the performance gaps of omni-modality embedding models.
\newblock \emph{arXiv preprint arXiv:2604.23321}, 2026.
\newblock URL \url{https://arxiv.org/abs/2604.23321}.

\bibitem[Huynh et~al.(2026)Huynh, Luong, and Shrivastava]{omniret}
Chuong Huynh, Manh Luong, and Abhinav Shrivastava.
\newblock Efficient and high-fidelity omni modality retrieval.
\newblock \emph{arXiv preprint arXiv:2603.02098}, 2026.
\newblock URL \url{https://arxiv.org/abs/2603.02098}.

\bibitem[Jiang et~al.(2024)Jiang, Song, Zhang, Huang, Deng, Sun, Zhang, Wang, and Zhuang]{e5v}
Ting Jiang, Minghui Song, Zihan Zhang, Haizhen Huang, Weiwei Deng, Feng Sun, Qi~Zhang, Deqing Wang, and Fuzhen Zhuang.
\newblock {E5-V}: Universal embeddings with multimodal large language models.
\newblock \emph{arXiv preprint arXiv:2407.12580}, 2024.
\newblock URL \url{https://arxiv.org/abs/2407.12580}.

\bibitem[Jiang et~al.(2025)Jiang, Meng, Yang, Yavuz, Zhou, and Chen]{vlm2vec}
Ziyan Jiang, Rui Meng, Xinyi Yang, Semih Yavuz, Yingbo Zhou, and Wenhu Chen.
\newblock {VLM2Vec}: Training vision-language models for massive multimodal embedding tasks.
\newblock In \emph{International Conference on Learning Representations}, 2025.
\newblock URL \url{https://arxiv.org/abs/2410.05160}.

\bibitem[Karpukhin et~al.(2020)Karpukhin, Oguz, Min, Lewis, Wu, Edunov, Chen, and Yih]{dpr}
Vladimir Karpukhin, Barlas Oguz, Sewon Min, Patrick Lewis, Ledell Wu, Sergey Edunov, Danqi Chen, and Wen-tau Yih.
\newblock Dense passage retrieval for open-domain question answering.
\newblock In \emph{Proceedings of the 2020 conference on empirical methods in natural language processing (EMNLP)}, pages 6769--6781, 2020.

\bibitem[Khosla et~al.(2020)Khosla, Teterwak, Wang, Sarna, Tian, Isola, Maschinot, Liu, and Krishnan]{supcon}
Prannay Khosla, Piotr Teterwak, Chen Wang, Aaron Sarna, Yonglong Tian, Phillip Isola, Aaron Maschinot, Ce~Liu, and Dilip Krishnan.
\newblock Supervised contrastive learning.
\newblock In \emph{Advances in Neural Information Processing Systems}, volume~33, pages 18661--18673, 2020.

\bibitem[Kim et~al.(2019)Kim, Kim, Lee, and Kim]{audiocaps}
Chris~Dongjoo Kim, Byeongchang Kim, Hyunmin Lee, and Gunhee Kim.
\newblock {AudioCaps}: Generating captions for audios in the wild.
\newblock In \emph{Proceedings of the 2019 Conference of the North American Chapter of the Association for Computational Linguistics: Human Language Technologies, Volume 1 (Long and Short Papers)}, pages 119--132, 2019.
\newblock \doi{10.18653/v1/N19-1011}.
\newblock URL \url{https://aclanthology.org/N19-1011/}.

\bibitem[Lai et~al.(2024)Lai, Liu, Iong, Yao, Chen, Shen, Yu, Zhang, Zhang, Dong, and Tang]{autowebglm}
Hanyu Lai, Xiao Liu, Iat~Long Iong, Shuntian Yao, Yuxuan Chen, Pengbo Shen, Hao Yu, Hanchen Zhang, Xiaohan Zhang, Yuxiao Dong, and Jie Tang.
\newblock {AutoWebGLM}: A large language model-based web navigating agent.
\newblock \emph{arXiv preprint arXiv:2404.03648}, 2024.
\newblock URL \url{https://arxiv.org/abs/2404.03648}.

\bibitem[Lewis et~al.(2020)Lewis, Perez, Piktus, Petroni, Karpukhin, Goyal, K{\"u}ttler, Lewis, Yih, Rockt{\"a}schel, et~al.]{rag}
Patrick Lewis, Ethan Perez, Aleksandra Piktus, Fabio Petroni, Vladimir Karpukhin, Naman Goyal, Heinrich K{\"u}ttler, Mike Lewis, Wen-tau Yih, Tim Rockt{\"a}schel, et~al.
\newblock Retrieval-augmented generation for knowledge-intensive nlp tasks.
\newblock \emph{Advances in neural information processing systems}, 33:\penalty0 9459--9474, 2020.

\bibitem[Li et~al.(2025)Li, Zhang, Wang, Liang, Schmidt, and Yeung-Levy]{MixedModalitySearch}
Binxu Li, Yuhui Zhang, Xiaohan Wang, Weixin Liang, Ludwig Schmidt, and Serena Yeung-Levy.
\newblock Closing the modality gap for mixed modality search.
\newblock \emph{arXiv preprint arXiv:2507.19054}, 2025.
\newblock URL \url{https://arxiv.org/abs/2507.19054}.

\bibitem[Li et~al.(2022)Li, Li, Xiong, and Hoi]{blip}
Junnan Li, Dongxu Li, Caiming Xiong, and Steven Hoi.
\newblock {BLIP}: Bootstrapping language-image pre-training for unified vision-language understanding and generation.
\newblock In \emph{International Conference on Machine Learning (ICML)}, pages 12888--12900, 2022.

\bibitem[Li et~al.(2026)Li, Zhang, Long, Chen, Song, Bai, Yang, Xie, Yang, Liu, et~al.]{qwen3vlembedding}
Mingxin Li, Yanzhao Zhang, Dingkun Long, Keqin Chen, Sibo Song, Shuai Bai, Zhibo Yang, Pengjun Xie, An~Yang, Dayiheng Liu, et~al.
\newblock Qwen3-vl-embedding and qwen3-vl-reranker: A unified framework for state-of-the-art multimodal retrieval and ranking.
\newblock \emph{arXiv preprint arXiv:2601.04720}, 2026.

\bibitem[Lu et~al.(2024)Lu, Kasner, and Reddy]{weblinx}
Xing~Han Lu, Zden\v{e}k Kasner, and Siva Reddy.
\newblock {WebLINX}: Real-world website navigation with multi-turn dialogue.
\newblock In \emph{Proceedings of the 41st International Conference on Machine Learning}, volume 235, pages 33007--33056, 2024.
\newblock URL \url{https://proceedings.mlr.press/v235/lu24e.html}.

\bibitem[Lu et~al.(2025)Lu, Liu, Yin, Li, Chen, Su, Jin, Zeng, and Shen]{multiconir}
Xuan Lu, Sifan Liu, Bochao Yin, Yongqi Li, Xinghao Chen, Hui Su, Yaohui Jin, Wenjun Zeng, and Xiaoyu Shen.
\newblock {MultiConIR}: Towards multi-condition information retrieval.
\newblock In \emph{Findings of the Association for Computational Linguistics: EMNLP 2025}, pages 13471--13494, 2025.
\newblock URL \url{https://aclanthology.org/2025.findings-emnlp.726/}.

\bibitem[Lu et~al.(2026{\natexlab{a}})Lu, Huang, Meng, Jin, Zeng, and Shen]{toolret}
Xuan Lu, Haohang Huang, Rui Meng, Yaohui Jin, Wenjun Zeng, and Xiaoyu Shen.
\newblock Tools are under-documented: Simple document expansion boosts tool retrieval.
\newblock In \emph{International Conference on Learning Representations (ICLR)}, 2026{\natexlab{a}}.
\newblock URL \url{https://openreview.net/forum?id=g9D9MgG7iW}.

\bibitem[Lu et~al.(2026{\natexlab{b}})Lu, Li, Huang, Meng, Zeng, and Shen]{lu2026beyond}
Xuan Lu, Kangle Li, Haohang Huang, Rui Meng, Wenjun Zeng, and Xiaoyu Shen.
\newblock Beyond global similarity: Multi-conditional retrieval for fine-grained cross-modal understanding.
\newblock In \emph{Proceedings of the IEEE/CVF Conference on Computer Vision and Pattern Recognition}, pages 9699--9709, 2026{\natexlab{b}}.

\bibitem[Mac{\'e} et~al.(2025)Mac{\'e}, Loison, and Faysse]{vidore}
Quentin Mac{\'e}, Ant{\'o}nio Loison, and Manuel Faysse.
\newblock {ViDoRe} benchmark v2: Raising the bar for visual retrieval.
\newblock \emph{arXiv preprint arXiv:2505.17166}, 2025.
\newblock URL \url{https://arxiv.org/abs/2505.17166}.

\bibitem[Meng et~al.(2025)Meng, Jiang, Liu, Su, Yang, Fu, Qin, Chen, Xu, Xiong, Zhou, Chen, and Yavuz]{vlm2vecv2}
Rui Meng, Ziyan Jiang, Ye~Liu, Mingyi Su, Xinyi Yang, Yuepeng Fu, Can Qin, Zeyuan Chen, Ran Xu, Caiming Xiong, Yingbo Zhou, Wenhu Chen, and Semih Yavuz.
\newblock {VLM2Vec-V2}: Advancing multimodal embedding for videos, images, and visual documents.
\newblock \emph{arXiv preprint arXiv:2507.04590}, 2025.
\newblock URL \url{https://arxiv.org/abs/2507.04590}.

\bibitem[Muennighoff et~al.(2023)Muennighoff, Tazi, Magne, and Reimers]{mteb}
Niklas Muennighoff, Nouamane Tazi, Lo{\"\i}c Magne, and Nils Reimers.
\newblock {MTEB}: Massive text embedding benchmark.
\newblock In \emph{Proceedings of the 17th Conference of the European Chapter of the Association for Computational Linguistics (EACL)}, 2023.
\newblock URL \url{https://arxiv.org/abs/2210.07316}.

\bibitem[Nie et~al.(2026)Nie, Fu, Feng, and Shan]{evoembedding}
Chang Nie, Chaoyou Fu, Junlan Feng, and Caifeng Shan.
\newblock {EvoEmbedding}: Evolvable representations for long-context retrieval and agentic memory.
\newblock \emph{arXiv preprint arXiv:2606.21649}, 2026.
\newblock URL \url{https://arxiv.org/abs/2606.21649}.

\bibitem[{Ovis-Embedding Team}(2026)]{ovis}
{Ovis-Embedding Team}.
\newblock {Ovis-Embedding}: Pushing the frontiers of universal omni-modal embeddings.
\newblock \emph{arXiv preprint arXiv:2609.25165}, 2026.
\newblock URL \url{https://arxiv.org/abs/2609.25165}.

\bibitem[Paischer et~al.(2023)Paischer, Hofmarcher, Hochreiter, and Adler]{paischer2023linearalignment}
Fabian Paischer, Markus Hofmarcher, Sepp Hochreiter, and Thomas Adler.
\newblock Linear alignment of vision-language models for image captioning.
\newblock \emph{arXiv preprint arXiv:2307.05591}, 2023.
\newblock URL \url{https://arxiv.org/abs/2307.05591}.

\bibitem[Radford et~al.(2021)Radford, Kim, Hallacy, Ramesh, Goh, Agarwal, Sastry, Askell, Mishkin, Clark, Krueger, and Sutskever]{clip}
Alec Radford, Jong~Wook Kim, Chris Hallacy, Aditya Ramesh, Gabriel Goh, Sandhini Agarwal, Girish Sastry, Amanda Askell, Pamela Mishkin, Jack Clark, Gretchen Krueger, and Ilya Sutskever.
\newblock Learning transferable visual models from natural language supervision.
\newblock In \emph{International Conference on Machine Learning (ICML)}, 2021.
\newblock URL \url{https://arxiv.org/abs/2103.00020}.

\bibitem[Ren et~al.(2021)Ren, Qu, Liu, Zhao, She, Wu, Wang, and Wen]{ren-etal-2021-rocketqav2}
Ruiyang Ren, Yingqi Qu, Jing Liu, Wayne~Xin Zhao, QiaoQiao She, Hua Wu, Haifeng Wang, and Ji-Rong Wen.
\newblock {RocketQAv2}: A joint training method for dense passage retrieval and passage re-ranking.
\newblock In \emph{Proceedings of the 2021 Conference on Empirical Methods in Natural Language Processing}, pages 2825--2835. Association for Computational Linguistics, 2021.
\newblock \doi{10.18653/v1/2021.emnlp-main.224}.
\newblock URL \url{https://aclanthology.org/2021.emnlp-main.224/}.

\bibitem[Salamon et~al.(2014)Salamon, Jacoby, and Bello]{urbansound8k}
Justin Salamon, Christopher Jacoby, and Juan~Pablo Bello.
\newblock A dataset and taxonomy for urban sound research.
\newblock In \emph{Proceedings of the 22nd ACM International Conference on Multimedia}, 2014.
\newblock URL \url{https://zenodo.org/records/1203745}.

\bibitem[Shi et~al.(2025)Shi, Wang, Yan, Ren, Wang, Yin, and Ren]{shi2025toolret}
Zhengliang Shi, Yuhan Wang, Lingyong Yan, Pengjie Ren, Shuaiqiang Wang, Dawei Yin, and Zhaochun Ren.
\newblock Retrieval models aren't tool-savvy: Benchmarking tool retrieval for large language models.
\newblock In \emph{Findings of the Association for Computational Linguistics: ACL 2025}, 2025.
\newblock URL \url{https://aclanthology.org/2025.findings-acl.1258/}.

\bibitem[Song et~al.(2026)Song, Li, Zhang, Long, Liu, Xie, Zhao, and Wu]{song2026core}
Tingyu Song, Mingxin Li, Yanzhao Zhang, Dingkun Long, Chu Liu, Pengjun Xie, Yilun Zhao, and Shu Wu.
\newblock {CORE}: Improving compositional reasoning in {MLLM} embedding via reranker distillation.
\newblock \emph{arXiv preprint arXiv:2609.04083}, 2026.
\newblock URL \url{https://arxiv.org/abs/2609.04083}.

\bibitem[Tang et~al.(2025)Tang, Xiao, Mei, Wang, Rao, and Zhang]{wave}
Changli Tang, Qinfan Xiao, Ke~Mei, Tianyi Wang, Fengyun Rao, and Chao Zhang.
\newblock {WAVE}: Learning unified \& versatile audio-visual embeddings with multimodal {LLM}.
\newblock \emph{arXiv preprint arXiv:2509.21990}, 2025.
\newblock URL \url{https://arxiv.org/abs/2509.21990}.

\bibitem[Tian et~al.(2018)Tian, Shi, Li, Duan, and Xu]{ave}
Yapeng Tian, Jing Shi, Bochen Li, Zhiyao Duan, and Chenliang Xu.
\newblock Audio-visual event localization in unconstrained videos.
\newblock In \emph{Proceedings of the European Conference on Computer Vision}, pages 247--263, 2018.
\newblock URL \url{https://openaccess.thecvf.com/content_ECCV_2018/html/Yapeng_Tian_Audio-Visual_Event_Localization_ECCV_2018_paper.html}.

\bibitem[van~den Oord et~al.(2018)van~den Oord, Li, and Vinyals]{infonce}
Aaron van~den Oord, Yazhe Li, and Oriol Vinyals.
\newblock Representation learning with contrastive predictive coding.
\newblock \emph{arXiv preprint arXiv:1807.03748}, 2018.
\newblock URL \url{https://arxiv.org/abs/1807.03748}.

\bibitem[Wang et~al.(2026)Wang, Wen, Ji, Zhang, Qiao, Liu, Sun, and Lin]{wang2026omnievie}
Zifei Wang, Wei Wen, Qiang Ji, Qian-Wen Zhang, Ruizhi Qiao, He~Liu, Xing Sun, and Qiang Lin.
\newblock {OmniEVIE}: Evidence-vector-informed embedding for multi-modal retrieval.
\newblock \emph{arXiv preprint arXiv:2611.32203}, 2026.
\newblock URL \url{https://arxiv.org/abs/2611.32203}.

\bibitem[Warden(2018)]{speechcommands}
Pete Warden.
\newblock Speech commands: A dataset for limited-vocabulary speech recognition.
\newblock \emph{arXiv preprint arXiv:1804.03209}, 2018.
\newblock URL \url{https://arxiv.org/abs/1804.03209}.

\bibitem[Weller et~al.(2025{\natexlab{a}})Weller, Chang, MacAvaney, Lo, Cohan, Van~Durme, Lawrie, and Soldaini]{followir}
Orion Weller, Benjamin Chang, Sean MacAvaney, Kyle Lo, Arman Cohan, Benjamin Van~Durme, Dawn Lawrie, and Luca Soldaini.
\newblock {FollowIR}: Evaluating and teaching information retrieval models to follow instructions.
\newblock In \emph{Proceedings of the 2025 Conference of the Nations of the Americas Chapter of the Association for Computational Linguistics: Human Language Technologies (Volume 1: Long Papers)}, pages 11926--11942, 2025{\natexlab{a}}.
\newblock URL \url{https://arxiv.org/abs/2403.15246}.

\bibitem[Weller et~al.(2025{\natexlab{b}})Weller, {Van Durme}, Lawrie, Paranjape, Zhang, and Hessel]{promptriever}
Orion Weller, Benjamin {Van Durme}, Dawn Lawrie, Ashwin Paranjape, Yuhao Zhang, and Jack Hessel.
\newblock {Promptriever}: Instruction-trained retrievers can be prompted like language models.
\newblock In \emph{International Conference on Learning Representations}, 2025{\natexlab{b}}.
\newblock URL \url{https://proceedings.iclr.cc/paper_files/paper/2025/hash/2cefdb2c4c3274b78cd450bac35228df-Abstract-Conference.html}.

\bibitem[Xiao et~al.(2026)Xiao, Chan, Zhang, Xu, Aljunied, and Rong]{xiao2025scaling}
Chenghao Xiao, Hou Pong~Ken Chan, Hao Zhang, Weiwen Xu, Mahani Aljunied, and Yu~Rong.
\newblock Scaling language-centric omnimodal representation learning.
\newblock \emph{Advances in Neural Information Processing Systems}, 38:\penalty0 158370--158401, 2026.

\bibitem[Xu et~al.(2026)Xu, Thom{\'e}, Horak, Xie, and Zisserman]{aurola}
Jilan Xu, Carl Thom{\'e}, Danijela Horak, Weidi Xie, and Andrew Zisserman.
\newblock Scaling audio-text retrieval with multimodal large language models.
\newblock \emph{arXiv preprint arXiv:2602.18010}, 2026.
\newblock URL \url{https://arxiv.org/abs/2602.18010}.

\bibitem[Xu et~al.(2025{\natexlab{a}})]{qwen25omni}
Jin Xu et~al.
\newblock {Qwen2.5-Omni} technical report.
\newblock \emph{arXiv preprint arXiv:2503.20215}, 2025{\natexlab{a}}.
\newblock URL \url{https://arxiv.org/abs/2503.20215}.

\bibitem[Xu et~al.(2016)Xu, Mei, Yao, and Rui]{msrvtt}
Jun Xu, Tao Mei, Ting Yao, and Yong Rui.
\newblock {MSR-VTT}: A large video description dataset for bridging video and language.
\newblock In \emph{Proceedings of the IEEE Conference on Computer Vision and Pattern Recognition}, pages 5288--5296, 2016.
\newblock URL \url{https://www.cv-foundation.org/openaccess/content_cvpr_2016/html/Xu_MSR-VTT_A_Large_CVPR_2016_paper.html}.

\bibitem[Xu et~al.(2025{\natexlab{b}})Xu, Zhou, Babakhin, Moreira, Ak, Osmulski, Liu, Oldridge, and Schifferer]{nemotron}
Mengyao Xu, Wenfei Zhou, Yauhen Babakhin, Gabriel Moreira, Ronay Ak, Radek Osmulski, Bo~Liu, Even Oldridge, and Benedikt Schifferer.
\newblock Omni-embed-nemotron: A unified multimodal retrieval model for text, image, audio, and video.
\newblock \emph{arXiv preprint arXiv:2510.03458}, 2025{\natexlab{b}}.
\newblock URL \url{https://arxiv.org/abs/2510.03458}.

\bibitem[Yang et~al.(2025)Yang, Patel, Deitke, Gupta, Weihs, Head, Yatskar, Callison-Burch, Krishna, Kembhavi, and Clark]{cosyn}
Yue Yang, Ajay Patel, Matt Deitke, Tanmay Gupta, Luca Weihs, Andrew Head, Mark Yatskar, Chris Callison-Burch, Ranjay Krishna, Aniruddha Kembhavi, and Christopher Clark.
\newblock Scaling text-rich image understanding via code-guided synthetic multimodal data generation.
\newblock In \emph{Proceedings of the 63rd Annual Meeting of the Association for Computational Linguistics (Volume 1: Long Papers)}, pages 17486--17505, 2025.
\newblock \doi{10.18653/v1/2025.acl-long.855}.
\newblock URL \url{https://aclanthology.org/2025.acl-long.855/}.

\bibitem[Yu et~al.(2025)Yu, Tang, Xu, Cui, Ran, Yan, Liu, Wang, Han, Liu, and Sun]{visrag}
Shi Yu, Chaoyue Tang, Bokai Xu, Junbo Cui, Junhao Ran, Yukun Yan, Zhenghao Liu, Shuo Wang, Xu~Han, Zhiyuan Liu, and Maosong Sun.
\newblock Visrag: Vision-based retrieval-augmented generation on multi-modality documents.
\newblock In \emph{The Thirteenth International Conference on Learning Representations, {ICLR} 2025, Singapore, April 24-28, 2025}. OpenReview.net, 2025.
\newblock URL \url{https://openreview.net/forum?id=zG459X3Xge}.

\bibitem[Zhang et~al.(2024{\natexlab{a}})Zhang, Gui, Sun, Feng, Xu, Zhang, Fu, Li, Hauptmann, Bisk, and Yang]{llavahound}
Ruohong Zhang, Liangke Gui, Zhiqing Sun, Yihao Feng, Keyang Xu, Yuanhan Zhang, Di~Fu, Chunyuan Li, Alexander Hauptmann, Yonatan Bisk, and Yiming Yang.
\newblock Direct preference optimization of video large multimodal models from language model reward.
\newblock \emph{arXiv preprint arXiv:2404.01258}, 2024{\natexlab{a}}.
\newblock URL \url{https://arxiv.org/abs/2404.01258}.

\bibitem[Zhang et~al.(2024{\natexlab{b}})Zhang, Zhang, Xie, Li, Dai, Long, Xie, Zhang, Li, and Zhang]{gme}
Xin Zhang, Yanzhao Zhang, Wen Xie, Mingxin Li, Ziqi Dai, Dingkun Long, Pengjun Xie, Meishan Zhang, Wenjie Li, and Min Zhang.
\newblock {GME}: Improving universal multimodal retrieval by multimodal {LLMs}.
\newblock \emph{arXiv preprint arXiv:2412.16855}, 2024{\natexlab{b}}.
\newblock URL \url{https://arxiv.org/abs/2412.16855}.

\bibitem[Zhang et~al.(2025)Zhang, Jiang, Meng, Leng, Xiao, Wang, Shang, and Kong]{guiret}
Xuan Zhang, Ziyan Jiang, Rui Meng, Yifei Leng, Zhenbang Xiao, Zora~Zhiruo Wang, Yanyi Shang, and Dehan Kong.
\newblock Universal retrieval for multimodal trajectory modeling.
\newblock In \emph{ICML 2025 Workshop on Computer Use Agents}, 2025.

\bibitem[Zhou et~al.(2025)Zhou, Zheng, Chen, Zheng, Shang, Zhang, Meng, and Shen]{zhou2025beyond}
Jianqun Zhou, Yuanlei Zheng, Wei Chen, Qianqian Zheng, Zeyuan Shang, Wei Zhang, Rui Meng, and Xiaoyu Shen.
\newblock Beyond content relevance: Evaluating instruction following in retrieval models.
\newblock In \emph{International Conference on Learning Representations (ICLR)}, 2025.
\newblock URL \url{https://openreview.net/forum?id=OlRjxSuSwl}.

\bibitem[Zhou et~al.(2026)Zhou, Mei, Li, Wang, Rao, and Lyu]{wemm}
Junjie Zhou, Ke~Mei, Lei Li, Tianyi Wang, Fengyun Rao, and Jing Lyu.
\newblock Wemm-embedding: Wechat multi-modal embedding technical report, 2026.
\newblock URL \url{https://arxiv.org/abs/2608.24053}.

\bibitem[Zhou et~al.(2024)Zhou, Xu, Zhu, Zhou, Lo, Sridhar, Cheng, Ou, Bisk, Fried, Alon, and Neubig]{webarena}
Shuyan Zhou, Frank~F. Xu, Hao Zhu, Xuhui Zhou, Robert Lo, Abishek Sridhar, Xianyi Cheng, Tianyue Ou, Yonatan Bisk, Daniel Fried, Uri Alon, and Graham Neubig.
\newblock {WebArena}: A realistic web environment for building autonomous agents.
\newblock In \emph{International Conference on Learning Representations}, 2024.
\newblock URL \url{https://proceedings.iclr.cc/paper_files/paper/2024/hash/4410c0711e9154a7a2d26f9b3816d1ef-Abstract-Conference.html}.

\bibitem[Zhuang et~al.(2025)Zhuang, Trinh, Qiang, Sun, Zhang, Dai, and Dai]{infir}
Yuchen Zhuang, Aaron Trinh, Rushi Qiang, Haotian Sun, Chao Zhang, Hanjun Dai, and Bo~Dai.
\newblock Towards better instruction following retrieval models.
\newblock \emph{arXiv preprint arXiv:2505.21439}, 2025.
\newblock URL \url{https://arxiv.org/abs/2505.21439}.

\end{thebibliography}
